\let\smKernelLabel\label
\documentclass[aps,prl,reprint,10pt,notitlepage,nofootinbib,nobibnotes,superscriptaddress,secnumarabic,longbibliography]{revtex4-2}
\let\label\smKernelLabel
\usepackage{amsmath,amssymb,amsthm,mathtools,mathrsfs}
\usepackage{bm,graphicx,booktabs,needspace,xcolor,enumitem,tikz,comment,capt-of}
\usepackage{physics}
\usepackage[hypertexnames=false,colorlinks=true,linkcolor=blue!60!black,citecolor=green!40!black,urlcolor=blue!60!black]{hyperref}
\setcitestyle{numbers,sort&compress}
\newcommand{\bb}{\begin{equation}\begin{aligned}\hspace{0pt}}
\newcommand{\ee}{\end{aligned}\end{equation}}
\newcommand{\bbb}{\begin{equation*}\begin{aligned}\hspace{0pt}}
\newcommand{\eee}{\end{aligned}\end{equation*}}

\newtheoremstyle{statement}{\topsep}{\topsep}{\itshape}{}{\bfseries}{.}{.5em}{\thmname{#1}\thmnumber{ #2}\thmnote{ \normalfont#3}}
\newtheoremstyle{observation}{\topsep}{\topsep}{\normalfont}{}{\itshape}{.}{.5em}{\thmname{#1}\thmnumber{ #2}\thmnote{ \normalfont#3}}
\theoremstyle{statement}
\newtheorem{theorem}{Theorem}[section]

\newtheorem{lemma}[theorem]{Lemma}
\newtheorem{corollary}[theorem]{Corollary}
\newtheorem*{restatedtheorem}{Theorem \manualtheoremnumber}

\theoremstyle{observation}
\newtheorem{remark}[theorem]{Remark}
\newtheorem{example}[theorem]{Example}

\newcommand{\supp}{\operatorname{supp}}
\newcommand{\Id}{\mathbb{I}}
\newcommand{\proj}[1]{\ketbra{#1}{#1}}
\newcommand{\Hil}{\mathcal{H}}
\newcommand{\Lin}{\mathcal{L}}
\newcommand{\Pos}{\mathcal{P}}
\newcommand{\Herm}{\operatorname{Herm}}
\newcommand{\Dens}{\mathcal{D}}
\newcommand{\Subdens}{\Dens^{\leq}}
\newcommand{\Acal}{\mathcal{A}}
\newcommand{\Ccal}{\mathcal{C}}
\newcommand{\Mcal}{\mathcal{M}}
                 
\newcommand{\lmin}{\lambda_{\min}^{+}}
\newcommand{\hb}{h_2}                         
\newcommand{\Dmax}{D_{\max}}
\newcommand{\PD}{\mathscr{P}}                 
\newcommand{\SN}{\operatorname{SN}}           

\newcommand{\BallSym}{\mathcal{B}}
\newcommand{\Ball}[1]{\BallSym_{#1}}          
\newcommand{\Beps}{\Ball{\varepsilon}}        
\newcommand{\BallP}[2]{\eval{\Ball{#1}}_{#2}} 
\newcommand{\BepsP}[1]{\BallP{\varepsilon}{#1}} 
\newcommand{\Bc}{\mathcal{B}}
\newcommand{\LOCC}{\mathrm{LOCC}}
\newcommand{\SEP}{\mathrm{SEP}}
\newcommand{\PPT}{\mathrm{PPT}}
\newcommand{\PPTp}{\PPT_{\mathrm{p}}}         
\newcommand{\NE}{\mathrm{NE}}                 
\newcommand{\DNE}{\mathrm{DNE}}               
\newcommand{\Ocal}{\mathcal{O}}               
\newcommand{\Fcomp}{\mathfrak{F}_{\otimes}}    
\newcommand{\Fpres}{\mathfrak{F}_{\mathrm{p}}} 
\newcommand{\exact}{\mathrm{exact}}           
\newcommand{\EC}[1]{E_{C,#1}}                 
\newcommand{\ECc}[1]{E_{C,#1,c}}              
\newcommand{\ECm}[1]{E_{C,#1,\mathrm{m}}}     
\newcommand{\ECsc}[1]{\widetilde{E}_{C,#1}}   
\newcommand{\ECcsc}[1]{\widetilde{E}_{C,#1,c}}
\newcommand{\ESN}{E_{\mathrm{SN}}}            
\newcommand{\ocLOCC}{(-.72,.62) ellipse [x radius=.84,y radius=.30]}
\newcommand{\ocSEP}{(-.16,.64) ellipse [x radius=1.62,y radius=.64]}
\newcommand{\ocPPT}{(0,.22) ellipse [x radius=2.40,y radius=1.25]}
\newcommand{\ocR}{(1.02,.05) ellipse [x radius=3.74,y radius=1.75]}
\newcommand{\ocDPPT}{(-1.02,.05) ellipse [x radius=3.74,y radius=1.75]}
\newcommand{\ocPPTp}{(0,-.10) ellipse [x radius=5.30,y radius=2.38]}
\newcommand{\ocDNE}{(-.25,1.40) ellipse [x radius=2.15,y radius=1.80]}
\newcommand{\ocNE}{(-.25,1.80) ellipse [x radius=2.95,y radius=2.32]}
\tikzset{
  oc/.style={line width=.6pt},
  ocNEline/.style={line width=.6pt,dash pattern=on 3pt off 2pt},
  ocDNEline/.style={line width=.8pt,line cap=round,dash pattern=on 0pt off 1.7pt},
  qmark/.style={circle,fill=white,draw=#1,text=#1,line width=.4pt,inner sep=.3pt,
    font=\scriptsize\bfseries},
  qmark/.default=black}
\newcommand{\infb}{\infty,b}
\newcommand{\reg}[1]{#1^{\infty}}             
\newcommand{\breg}[1]{#1^{\infb}}             
\newcommand{\usreg}[1]{#1^{\infty,\bullet}}   
\newcommand{\lsreg}[1]{\usreg{\widetilde#1}}  
\DeclareMathOperator{\cl}{cl}                 

\newcommand{\papertitle}{All about entanglement cost}
\usepackage{etoolbox}
\makeatletter
\patchcmd{\@bibdataout@aps}{author="08"}{author="48"}{}{}
\makeatother

\newif\ifshownotes
\shownotestrue

\hypersetup{pdftitle={\papertitle},pdfauthor={Marco Parentin, Ray Ganardi}}
\renewcommand{\thetheorem}{\arabic{theorem}}
\begin{document}
\title{\papertitle}
\author{Marco Parentin}
\email{marco.parentin@sns.it}
\affiliation{Scuola Normale Superiore, Piazza dei Cavalieri 7, 56126 Pisa, Italy}
\author{Ray Ganardi}
\email{ray@ganardi.xyz}
\affiliation{Scuola Normale Superiore, Piazza dei Cavalieri 7, 56126 Pisa, Italy}
\begin{abstract}
The entanglement cost of a bipartite state is the minimum rate of Bell pairs per copy needed to prepare many copies of it under a set of allowed operations. Considering local operations and classical communication (LOCC) and operations that completely preserve states with positive partial transpose (PPT), we prove that a correlated catalyst of arbitrary dimension can never improve the cost in the standard setting of asymptotically vanishing error. However, catalysis can help in the zero-error setting, for which we give a formula based on the concept of broadcast regularization. Surprisingly, for any full rank state, catalysis allows us to achieve the standard rate at zero error. Moreover, we prove an exponential strong converse for entanglement dilution. In particular, under LOCC, the fidelity vanishes exponentially below the regularized entanglement of formation. The effect of correlated catalysis is then to remove the strong converse, reducing the cost of achieving squared fidelity $0<f<1$ to a fraction $f$ of the ordinary cost. The results follow from a surprising connection between smoothed and broadcast regularizations of entanglement measures. 
\end{abstract}
\maketitle
\begingroup
\linespread{0.965}\selectfont
\setlength{\abovedisplayskip}{3pt plus 1pt minus 1pt}
\setlength{\belowdisplayskip}{3pt plus 1pt minus 1pt}
\setlength{\abovedisplayshortskip}{0pt plus 1pt}
\setlength{\belowdisplayshortskip}{3pt plus 1pt minus 1pt}
\setlength{\topsep}{4pt plus 1pt minus 1pt}
\textbf{\em Introduction.}--- Quantum entanglement~\cite{Schrodinger1935,Einstein1935} is a fundamental property of quantum states that plays a key role in information-processing tasks without any classical analog, such as teleportation~\cite{Bennett1993}, superdense coding~\cite{Bennett1992} and quantum key distribution~\cite{Ekert1991}. 
A key goal of entanglement theory~\cite{Gour2025,Horodecki_2009} is to quantify the amount of entanglement in noisy quantum states. A standard approach is to adopt an operational perspective and ask for the minimal rate of Bell pairs per copy needed to prepare many copies of a given state $\rho$ by local operations and classical communication (LOCC), a task known as \textit{entanglement dilution}~\cite{Bennett1996,Hayden2001}. This optimal rate is the \textit{entanglement cost} of $\rho$. Beyond pure states~\cite{BennettPure1996}, it is known only through a regularized formula~\cite{Hayden2001}, and despite enormous progress since the seminal work of Bennett \textit{et al.}~\cite{Bennett1996}, the complexity of LOCC~\cite{Chitambar2014} has prevented a more explicit characterization. This has motivated several variations of the original problem, including:
\begin{enumerate}
    \item Relaxing the LOCC set, to a larger family of free operations that is more amenable to analysis.
    One example is the class of positive-partial-transpose (PPT) operations~\cite{Rains1999,Rains2001SDP}, i.e., bipartite operations which preserve the set of PPT states (states with positive partial transpose), even when acting on subsystems. The origin lies in the fundamental connection between entanglement and partial transposition discovered by~\cite{Peres1996,Horodecki1996,Horodecki1997}. Indeed, every PPT state is undistillable under LOCC~\cite{Horodecki1998Distillability}, hence every entangled PPT state is bound entangled.
    \item Varying the accuracy required on the output.
    In the standard Shannon-theoretic setting, the two parties prepare many copies of the target state at an optimal rate with a global error that vanishes as the number of copies grows.
    The \textit{strong converse} rate is the optimal rate when we only require that the error does not go to one.
    In contrast, we can also consider the setting where the entire output is exactly equal to the desired product state (\textit{zero error}), or where each output pair approximates the target with vanishing error, allowing correlations among the pairs (\textit{marginal-error} setting).
    \item Allowing the two parties to use an additional shared state, called a catalyst, that is returned unchanged at the end of the process, allowing correlations with it (\textit{correlated catalysis}).
\end{enumerate}
Different combinations of the above generate a `zoo' of entanglement measures, related by simple operational inequalities.
For example, the zero error cost is lower bounded by the vanishing error cost, which in turn is lower bounded by the vanishing error catalytic cost.

\textbf{\em This work.}---%
We characterize the entanglement cost in these scenarios and under various sets of free operations (denoted $\Ocal$). Our results are summarized in Table~\ref{letter_entanglement_cost_table} of the End Matter. Specifically, building on the partial results in Refs.~\cite{Ganardi2026Exact,GanardiKondraStreltsov2024}, we solve the problem of zero error cost with correlated catalysis under PPT and LOCC operations, equating it to the broadcast regularization~\cite{Piani2009} of the $\kappa$-entanglement~\cite{WangWilde2020} and of the logarithmic Schmidt number, respectively (Theorem~\ref{letter_zero_error_catalysis_thm}). 
This gives an operational meaning to broadcast regularization in entanglement theory, as it connects the zero error cost in the non-catalytic setting to the catalytic setting.

In the asymptotically vanishing error setting, we extend the results of~\cite{GanardiKondraStreltsov2024} and prove that for many classes of free operations $\mathcal{O}$, correlated catalysis \textit{cannot} lower the cost, i.e., $\EC{\Ocal} = \ECc{\Ocal}$ (Theorem~\ref{letter_correlated_catalysis_thm}), in analogy with distillation~\cite{GanardiKondraStreltsov2024,LamiRegulaStreltsov2024,AoPhilipStreltsov2026Equivalence}.
Furthermore, we establish that the catalytic zero error cost is equal to the ordinary vanishing error cost for full-rank states, by building on a general connection between broadcast regularization and smoothed regularization of entanglement measures. Thus, in this case the advantage of using catalysts lies in the accuracy of the transformation. For every class in Table~\ref{letter_entanglement_cost_table} we prove a strong converse for ordinary dilution (Theorems~\ref{letter_strong_converse_thm} and~\ref{endmatter_costs_thm}). In particular, under LOCC the fidelity decays exponentially at every rate strictly below the regularized entanglement of formation~\eqref{letter_entanglement_of_formation}. In contrast, correlated catalysis reduces the strong converse rate to zero, as in LOCC distillation~\cite{MasajadaPhilipStreltsov2026}, and we determine the full rate--fidelity tradeoff in Theorem~\ref{letter_catalytic_fidelity_thm}.

\textbf{\em The zoo of entanglement costs.}---%
We start by defining the sets of free operations. We consider bipartite quantum channels $\Lambda_n\in\mathrm{CPTP}(A'B'\to A^nB^n)$, i.e., completely positive and trace-preserving maps. A natural relaxation of $\LOCC$~\cite{Chitambar2014} is given by separable operations ($\SEP$)~\cite{Rains1997}, whose Choi state~\cite{Choi1975} is separable across $A'A^n:B'B^n$. Relaxing the requirement of separability of the Choi state to positivity under partial transposition gives the class of PPT operations~\cite{Rains1999,Rains2001SDP}. One may relax these requirements further and only ask that the channel preserve separability or PPT-ness of the input, leading to the larger classes of SEP-preserving (known in the literature as non-entangling, $\NE$) and PPT-preserving ($\PPTp$) operations, respectively~\cite{BrandaoDatta2011,ChitambarBeyondLOCC,LamiRegula2023}. To streamline the presentation, in the main text we restrict to $\LOCC$, $\SEP$, and $\PPT$ operations; $\NE$ and $\PPTp$ operations, channels preserving the Rains set~\cite{Rains2001SDP} or its generalizations~\cite{WangJingZhu2023,Brinster2026}, and the corresponding subchannels are treated in the End Matter, and all results are collected in Table~\ref{letter_entanglement_cost_table}. Since all the costs considered here coincide for $\LOCC$ and $\SEP$~\cite{Gheorghiu_2008}, from now on we only distinguish between $\LOCC$ and $\PPT$.

We now formally introduce the information-theoretic task of entanglement dilution. Alice and Bob share a maximally entangled state $\Phi_M \equiv \proj{\Phi_M}$ in $A'B'$, with $d_{A'} = d_{B'} = M$, and wish to prepare $n$ copies of the state $\rho$ in $AB$, using an operation $\Lambda_n \in \Ocal(A'B' \to A^nB^n)$. We denote the joint output as $\xi_n \equiv \Lambda_n(\Phi_M)$ and we measure the error between $\xi_n$ and $\rho^{\otimes n}$ by purified distance. With $F$ denoting the root fidelity~\cite{Uhlmann1976}, we define the purified distance by
\bb
F(\omega,\tau) &\coloneqq \norm{\sqrt{\omega}\sqrt{\tau}}_1,\\
\PD(\omega,\tau) &\coloneqq \sqrt{1-F(\omega,\tau)^2},
\label{letter_fidelity_and_purified_distance}
\ee
which is essentially equivalent to trace distance by the Fuchs--van de Graaf inequalities~\cite{Fuchs1999}. The ordinary and zero error costs are obtained by minimizing the number of ebits per copy needed to prepare the target to the required accuracy~\cite{AudenaertPlenioEisert2003}. Formally, for $\varepsilon \in [0,1)$, we define the \textit{one-shot} $\varepsilon$-error cost as
\bb
\EC{\Ocal}^{\varepsilon}(\rho) \coloneqq \inf_{M\in\mathbb{N},\,\Lambda_1\in\Ocal} \left\{\log M : \PD(\Lambda_1(\Phi_M),\rho) \le \varepsilon\right\},
\label{letter_one_shot_cost}
\ee
and the corresponding asymptotic costs are
\begin{align}
\EC{\Ocal}(\rho) &= \lim_{\varepsilon \to 0^+} \limsup_{n \to \infty} \frac{1}{n} \EC{\Ocal}^{\varepsilon}(\rho^{\otimes n}),\label{letter_vanishing_error_cost}\\
\EC{\Ocal}^{\exact}(\rho) &= \limsup_{n \to \infty} \frac{1}{n} \EC{\Ocal}^{0}(\rho^{\otimes n}).\label{letter_zero_error_cost}
\end{align}
We use a $\limsup$ because the limit need not exist a priori; this worst-case choice requires the rate to suffice for all but finitely many $n$. The threshold below which the error tends to one is the \textit{strong converse} entanglement cost, defined as
\bb
\ECsc{\Ocal}(\rho) = \lim_{\varepsilon \to 1^-} \liminf_{n \to \infty} \frac{1}{n} \EC{\Ocal}^{\varepsilon}(\rho^{\otimes n}),
\label{letter_strong_converse_rate}
\ee
and we have the obvious relation
\bb
\ECsc{\Ocal} \le \EC{\Ocal} \le \EC{\Ocal}^{\exact}.
\label{letter_cost_ordering}
\ee
In the correlated-catalytic setting, Alice and Bob may also borrow a bipartite state $\tau_C$. Writing $C$ for the catalyst and $S$ for the $n$ output pairs, we require
\bb
\omega_{SC} &= \Lambda_n(\Phi_M \otimes \tau_C),\\
\omega_S &= \xi_n, \qquad \omega_C = \tau_C,
\label{letter_catalytic_protocol}
\ee
where $\Lambda_n$ now acts also on $C$, and $\omega_S$ and $\omega_C$ are the respective marginals. Thus, the catalyst is returned exactly and may remain correlated with the output. The one-shot $\varepsilon$-error cost with correlated catalysis, denoted by $\ECc{\Ocal}^\varepsilon(\rho)$, is defined as in~\eqref{letter_one_shot_cost}, with $\Lambda_1(\Phi_M)$ replaced by $\omega_S$ and a further optimization over the choice of catalyst, whose dimension is arbitrary but finite. The asymptotic vanishing error~\cite{GanardiKondraStreltsov2024,LamiRegulaStreltsov2024}, zero error~\cite{Ganardi2026Exact} and strong converse variants are then defined analogously to the above, and are bounded above by their respective non-catalytic counterparts. The main question is when the inequality can be strict, i.e., when catalysis can help improve dilution rates.

Several of these costs are already known (see the Supplemental Material (SM)~\cite{SupplementCost} for definitions). For example, the vanishing error LOCC cost is given by the regularized entanglement of formation~\cite{Hayden2001,YamasakiKuroiwaHaydenLami2025Cost},
\bb
 \EC{\LOCC}(\rho)=E_F^\infty(\rho)\coloneqq\lim_{n\to\infty}\frac1n E_F(\rho^{\otimes n})\, ,
 \label{letter_entanglement_of_formation}
\ee
where $E_F$ denotes the entanglement of formation \cite{Bennett1996}. Formulas like~\eqref{letter_entanglement_of_formation} are called \textit{regularized}, and arise throughout the i.i.d.\ setting of quantum Shannon theory, where they characterize optimal rates in communication~\cite{Holevo2002,Schumacher1997,Schumacher1996,Lloyd1997,Shor2002,Devetak2005,cai2004quantum} and in entanglement theory~\cite{Hayden2001,BrandaoPlenio2010Reversible,Lami2025Stein,HayashiYamasakiStein}. Since the single-copy quantities are generally non-additive~\cite{Shor2004Additivity,Hastings2009}, the limit cannot be dropped, and evaluating it requires optimizing over states whose dimension grows exponentially with $n$. Note that in \eqref{letter_entanglement_of_formation}, already the single-copy $E_F$ is NP-hard to compute~\cite{Huang2014}. Regularization is also needed at zero error~\cite{YueChitambar2019}, where for LOCC we have
\bb
\EC{\LOCC}^{\exact}(\rho)=\reg{\ESN}(\rho), \qquad \ESN(\rho)\coloneqq\log\SN(\rho)\, ,
 \label{letter_schmidt_number}
\ee
where $\ESN$ is the logarithmic Schmidt number~\cite{TerhalHorodecki2000,Gheorghiu_2008,YueChitambar2019}. On the other hand, the zero error entanglement cost under PPT operations can be expressed as~\cite{WangWilde2020}\bb
 \label{letter_kappa_entanglement}
\EC{\PPT}^{\exact}=\reg{E_\kappa}\, ,\qquad E_\kappa(\rho)\coloneqq\log\kappa(\rho)\, ,
\ee
where $\kappa(\rho)$ is given by a semidefinite program (SDP)~\cite{VandenbergheBoyd1996}. Reference~\cite{WangWilde2020} also claimed that $E_\kappa$ is additive, but the proof was found to contain a gap and additivity was disproved~\cite{wang2024errata,LamiMeleRegula2024}, so the regularization in~\eqref{letter_kappa_entanglement} is necessary. In this special case, however, the curse can be lifted: $\reg{E_\kappa}$ is efficiently computable~\cite{LamiMeleRegula2024} and even admits a single-letter formula~\cite{MeleSenLami2026SingleLetter}. Moreover, under PPT operations correlated catalysis can strictly lower the zero error cost, i.e., $\ECc{\PPT}^{\exact}(\rho)<\EC{\PPT}^{\exact}(\rho)$ for some $\rho$~\cite{Ganardi2026Exact}. 

We thus consider
\bb
(\Ocal,E)\in\big\{(\LOCC,\ESN),\ (\PPT,E_\kappa)\big\}\, .
\label{letter_operation_measure_pairs}
\ee
The entanglement measures are essentially equivalent to the zero error cost under the corresponding operations, in the sense that, by~\eqref{eq:cost-gauge-gap} of the SM,
\bb
 \big|\EC{\Ocal}^0(\rho)-E(\rho)\big|\leq 2\, \Longrightarrow \EC{\Ocal}^{\exact}(\rho)=\reg{E}(\rho)\,.
 \label{letter_one_shot_cost_bound}
\ee

\textbf{\em Broadcast regularization.}---%
In the asymptotic setting with vanishing marginal error~\cite{GanardiKondraStreltsov2024,Ferrari_2022}, a different type of regularization plays an important role, the \textit{broadcast regularization}~\cite{Piani2009}. Given a state $\rho$, an $m$-pair broadcast extension $\Omega$ is permutation-invariant across the $m$ copies and its single-pair marginal equals $\rho$, and we denote
\bb
\Bc_m(\rho) \coloneqq \{\Omega\in\Dens(A^mB^m):\mathcal{S}_m(\Omega)=\Omega,\ \Omega_{A_1B_1}=\rho\},
\label{letter_broadcast_extensions}
\ee
where $\mathcal{S}_m$ denotes the symmetrizer channel, which randomly permutes the $m$ pairs.
Then, we define the broadcast regularization of a tensor-subadditive LOCC monotone $E$ as
\bb
\breg{E}(\rho) \coloneqq \lim_{m\to\infty}\inf_{\Omega\in\Bc_m(\rho)}\frac{E(\Omega)}{m},
\label{letter_broadcast_regularization}
\ee
where the superscript $\infty,b$ is used to distinguish it from standard regularization. Several properties of the broadcast regularization, such as convexity, are proved in the SM (see Lemma~\ref{basic_prop} and Theorem \ref{convexity_thm}).

This setting was shown to be closely related to the standard asymptotic setting with catalysis~\cite{GanardiKondraStreltsov2024}.
In fact, the cost under marginal asymptotics was recently shown to be equal to the catalytic cost in the standard setting~\cite{AoPhilipStreltsov2026Equivalence}, when we allow for vanishing error.
This equivalence will be our main tool to characterize the catalytic cost under different settings.

\textbf{\em Zero error and catalysis.}---%
We show that this equivalence survives in the more stringent zero error setting: the zero error marginal cost equals the zero error catalytic cost.
\begin{theorem}\label{letter_zero_error_catalysis_thm}
For every bipartite state $\rho$ and every pair $(\Ocal,E)$ in~\eqref{letter_operation_measure_pairs},
\bb
\ECc{\Ocal}^{\exact}(\rho)
= \breg{\pqty{\EC{\Ocal}^{\exact}} }(\rho)
= \breg{E}(\rho).
\label{letter_exact_catalytic_cost}
\ee
\end{theorem}
\begin{proof}[Proof sketch]
To show the $\geq$ direction (see also~\cite{GanardiKondraStreltsov2024} and \cite[Eq.~(21)]{Ganardi2026Exact}), repeat the exact $n$-shot protocol in~\eqref{letter_catalytic_protocol} $s$ times with the same catalyst $\tau_C$. Each of the $sn$ output pairs has marginal $\rho$. Permuting the pairs at random gives $\Omega_{sn}\in\Bc_{sn}(\rho)$, and thus
\bb
\EC{\Ocal}^0(\Omega_{sn}) \leq s\log M + \EC{\Ocal}^0(\tau_C).
\label{letter_catalyst_reuse}
\ee
Since the cost of supplying the catalyst once is finite (e.g., by teleportation~\cite{Bennett1993}), dividing by $sn$, taking $s\to\infty$ and then taking the infimum over all $n$-shot catalytic protocols proves the converse.

For the $\leq$ direction, we generalize the catalytic protocol of~\cite{Ganardi2026Exact} from $\Omega\in\Bc_2(\rho)$ to $\Bc_m(\rho)$. To turn any zero error dilution protocol for $\Omega\in\Bc_m(\rho)$ into a catalytic protocol for $\rho^{\otimes m}$, we denote by $\Omega^{(k)}$ the $k$-pair marginal, and define the catalyst
$
\tau_C = \bigotimes_{k=1}^{m-1}\Omega^{(k)}.
$
Up to relabeling, every protocol such that $\Lambda(\Phi_M)=\Omega^{\otimes n}$ becomes a catalytic protocol for $\rho^{\otimes nm}$ by using $\tau_C^{\otimes n}$ as catalyst. From each independent factor $\Omega^{(1)},\ldots,\Omega^{(m)}$ we take one pair. These pairs have joint state $\rho^{\otimes m}$, and the remaining factors have joint marginal $\tau_C$ (Fig.~\ref{fig:exact-catalytic-protocol} of the SM). By~\eqref{letter_zero_error_cost}, for any $\delta>0$ and all sufficiently large $n$, we can thus achieve a rate
\bb
\frac{\log M}{mn} \leq \frac{1}{m}\EC{\Ocal}^{\exact}(\Omega)+\frac{\delta}{m}.
\label{letter_broadcast_achievable_rate}
\ee
The result follows by minimizing over $\Omega\in\Bc_m(\rho)$ and taking $m\to\infty$.
The second equality follows by broadcast-regularizing \eqref{letter_one_shot_cost_bound}.

For the detailed proof, we refer readers to Theorem~\ref{exact_cc_thm} in the Supplemental Material.
\end{proof}

This generalizes the catalytic advantage found in Ref.~\cite{Ganardi2026Exact} for $m=2$: correlated catalysis can reduce the zero error PPT cost by an \textit{arbitrarily large factor}, even for two-qubit Werner states. Specifically, for the states $\rho_m$ of Lemma~\ref{lem:symmetric-window} in the SM, which approach the separable boundary as $m$ grows,
\bb
\ECc{\PPT}^{\exact}(\rho_m)=\EC{\PPT}(\rho_m)\leq\frac1m \EC{\PPT}^{\exact}(\rho_m)\, .
\ee
\textbf{\em Vanishing error.}---%
We now show that the advantage disappears as soon as we allow the error to vanish asymptotically. The key tool of the proof is the following lemma which relates the asymptotic cost to a broadcast measure.
\begin{lemma}\label{lemma:broadcast}
For every pair $(\Ocal,E)$ in~\eqref{letter_operation_measure_pairs}, every $m\geq1$ and every $\Omega\in\Bc_m(\rho)$,
\bb
 \EC{\Ocal}(\rho)\leq \frac1m E(\Omega)\, .
 \label{letter_broadcast_cost_bound}
\ee
\end{lemma}
\begin{proof}[Proof sketch]
    One can append one copy of $\Omega$ to $s$ copies of $\rho$ and permute the $s+m$ pairs uniformly at random. The resulting state has marginal $\rho$ on every pair, and its specific almost-i.i.d. structure \cite{MSRalmostIID} implies the following bound (Lemma~\ref{almost_iid_distance_lemma} of the SM),
\bb
 \PD\big(\mathcal S_{s+m}(\rho^{\otimes s}\otimes\Omega),\rho^{\otimes(s+m)}\big)
 \leq\frac{c_\Omega}{s+m}\, ,
 \label{letter_single_extension_error}
\ee
where $c_\Omega$ is independent of $s$. Now let $\xi_s$ be the output of an asymptotically optimal ordinary dilution protocol for $\rho^{\otimes s}$.
Let $\widetilde\rho_n\coloneqq\mathcal S_n(\xi_s\otimes\Omega^{\otimes k})$ be the state obtained by taking $\xi_s$, appending $k=\lfloor\delta s\rfloor$ copies of $\Omega$, and symmetrizing the $n=s+k m$ pairs.
Using triangle inequality and Eq.~\eqref{letter_single_extension_error}, we find
\bb
 \eta_n&\coloneqq\PD(\widetilde\rho_n,\rho^{\otimes n})\leq c_\Omega\delta+o(1)\, .
 \label{letter_iterated_extension_error}
\ee
Thus, replacing $\rho^{\otimes \lfloor \delta s \rfloor m}$ with $\Omega^{\otimes \lfloor \delta s \rfloor}$ 
introduces an error at most \textit{linear} in $\delta$.

In Corollary~\ref{standard_ppt_exponential_cor} of the SM we prove a finite-block bound: any state $\eta$-close to $\rho^{\otimes n}$ gives an upper bound on $\EC{\Ocal}(\rho)$ with corrections of order only $\eta^2$.
Since $\widetilde\rho_n$ is close to $\rho^{\otimes n}$, we can apply this bound to $\widetilde\rho_n$, and using standard properties of $E$ (LOCC monotonicity and subadditivity), we obtain
\bb
 \EC{\Ocal}(\rho)\leq \frac{1}{n}E(\xi_s)+ \frac{k}{n} E(\Omega)+O\left(\eta_n^2+\frac{1}{n}\right)\, .
 \label{letter_appended_state_cost}
\ee
By asymptotic optimality of the original protocol and~\eqref{letter_one_shot_cost_bound}, multiplying by $n/s$ and taking the limit $s\to\infty$ at fixed $\delta$, we are left with
\bb
 \delta m \EC{\Ocal}(\rho)\leq\delta E(\Omega)+O(\delta^2)\, ,
 \label{letter_incremental_cost}
\ee where the error is \textit{quadratic} in $\delta$. Dividing by $\delta$ and letting $\delta\to0^+$ proves~\eqref{letter_broadcast_cost_bound}.

For the detailed proof, we refer readers to Theorem~\ref{broadcast_block_cost_thm} in the Supplemental Material.
\end{proof}

A simple consequence of Lemma~\ref{lemma:broadcast} (Remark~\ref{weak_ppt_superadditivity_rem} of the SM) is that\bb
 \EC{\Ocal}(\Omega)\geq m\EC{\Ocal}(\rho)\, ,
 \label{letter_identical_marginals_bound}
\ee
and more generally, if $\rho_i=\Omega_{A_iB_i}$, then \bb
 \EC{\Ocal}(\Omega)\geq \EC{\Ocal}\left(\bigotimes_{i=1}^m\rho_i\right).
 \label{letter_product_marginals_bound}
\ee In particular, this shows that $E_F^\infty$ is strongly superadditive on states with identical marginals, and hence $E_F^{\infty} = \breg{E_{F}}$.

In what follows, $\cl$ denotes the lower semicontinuous envelope,
\bb
 (\cl E)(\rho)\coloneqq\lim_{\delta\to0^+}\inf_{\PD(\sigma,\rho)\leq\delta}E(\sigma)\, ,
 \label{letter_lower_semicontinuous_envelope}
\ee  and $\ECm{\Ocal}$ is the marginal cost, in which instead of requiring the \textit{whole} output to approach $\rho^{\otimes n}$ as in \eqref{letter_vanishing_error_cost}, we only require the average one-pair marginal to approach $\rho$.
\begin{theorem}\label{letter_correlated_catalysis_thm}
For every bipartite state $\rho$ and every pair $(\Ocal,E)$ in~\eqref{letter_operation_measure_pairs},
\bb
\EC{\Ocal}(\rho)=(\cl\breg{E})(\rho)\, .
 \label{letter_ordinary_cost_envelope}
\ee
Moreover,
\bb
 \ECc{\Ocal}(\rho)=\EC{\Ocal}(\rho)=(\cl \ECc{\Ocal}^{\exact})(\rho)\, .
 \label{letter_catalytic_cost_envelope}
\ee
\end{theorem}
\begin{proof}[Proof sketch]
The inequality $\ECc{\Ocal}(\rho)\leq \EC{\Ocal}(\rho)$ is trivial, so we will focus on the other direction.

We use Lemma~\ref{lemma:broadcast}, minimize \eqref{letter_broadcast_cost_bound} over $\Omega$, take $m\to\infty$ and use continuity of the ordinary cost~\cite{Winter2016continuity,SchmittSutter2026continuity} (Lemma~\ref{standard_ppt_continuity_lemma} of the SM), to obtain
\bbb
 \EC{\Ocal}(\rho)\leq(\cl\breg{E})(\rho)\, .
\eee

Conversely, consider an $\varepsilon$-error catalytic dilution protocol from $\Phi_M$ to $\rho^{\otimes n}$ with catalyst $\tau_C$. Then, we take $\Phi_M^{\otimes s}$ and perform the catalytic dilution protocol, reusing the same catalyst $s$ times. This gives $s$ possibly correlated blocks which after symmetrization give a state $\Omega_{sn}\in\Bc_{sn}(\sigma_n)$, where $\sigma_n$ is the average one-pair marginal of $\xi_n\in \Beps(\rho^{\otimes n})$. Thus by monotonicity and subadditivity of $E$, we have
\bb
 \breg{E}(\sigma_n)\leq\frac{E(\Omega_{sn})}{sn}
 \leq\frac{\log M}{n}+\frac{E(\tau_C)}{sn}\, .
 \label{letter_catalyst_reuse_bound}
\ee
Taking $s\to\infty$ at fixed $n$ removes the last term, and optimizing over all catalytic dilution protocols, taking $n\to\infty$ and then $\varepsilon\to0$, we obtain $(\cl\breg{E})(\rho) \leq \ECc{\Ocal}(\rho)$.
Combining the two bounds, we obtain $\EC{\Ocal}(\rho)\leq(\cl\breg{E})(\rho)\leq \ECc{\Ocal}(\rho)$, showing that all these quantities must be equal.
Finally, we use Theorem~\ref{letter_zero_error_catalysis_thm} to obtain Eq.~\eqref{letter_catalytic_cost_envelope}.
\end{proof}

Theorem \ref{letter_correlated_catalysis_thm} strengthens the recent result \cite[Cor.~2]{AoPhilipStreltsov2026Equivalence},
which showed
\bb
 \ECm{\Ocal}(\rho)=\ECc{\Ocal}(\rho)\, .
 \ee Our result shows that under both $\LOCC$ and $\PPT$ all three costs coincide, i.e.
\bb
 \ECm{\Ocal}(\rho)= \EC{\Ocal}(\rho)= \ECc{\Ocal}(\rho)
 \, .
 \label{letter_marginal_cost}
\ee  A priori, this equality is not obvious, since the marginal condition is far weaker, e.g., it is compatible with a global error tending to one.

We also show that the broadcast regularization of every finite, nonnegative, tensor-subadditive LOCC monotone is convex (Theorem~\ref{convexity_thm} of the SM), hence continuous on full-rank states. This gives a surprising equivalence between the vanishing error cost and the \textit{zero error} catalytic cost:
\begin{corollary}
For all $\Ocal\in\{\LOCC,\PPT\}$ and any full-rank state $\rho$, we have
\bb
 \ECc{\Ocal}^{\exact}(\rho)=\EC{\Ocal}(\rho)\,.
 \label{letter_full_rank_catalytic_cost}
\ee
\end{corollary}
This implies, for instance, that under LOCC we can prepare a full-rank state $\rho$ \textit{exactly} at asymptotic rate $E_F^\infty(\rho)$ if we have access to correlated catalysts. Moreover, this gives a converging sequence of SDP upper bounds to $\EC{\PPT}$, which significantly improves on the previously known ones (see Figure \ref{fig:qutrits}). 

\textbf{\em Strong converse.}---%
Let us denote the $\varepsilon$-smoothed version of $E$ by $E^\varepsilon(\tau)\coloneqq\min_{\PD(\omega,\tau)\leq\varepsilon}E(\omega)$. By~\eqref{eq:cost-gauge-gap} of the SM, it differs from $\EC{\Ocal}^{\varepsilon}$ by at most two ebits for both pairs in~\eqref{letter_operation_measure_pairs}, so we can replace $\EC{\Ocal}^{\varepsilon}$ by $E^\varepsilon$ in~\eqref{letter_vanishing_error_cost} and~\eqref{letter_strong_converse_rate}; we denote the resulting smoothed regularizations by $\usreg{E}$ and $\lsreg{E}$. We now show that they coincide for both pairs, and hence that the strong converse property holds.

\begin{theorem}\label{letter_strong_converse_thm}
For every bipartite state $\rho$, every pair $(\Ocal,E)$ in~\eqref{letter_operation_measure_pairs} and $0<\varepsilon<1$,
\bb
 \lim_{n\to\infty}\frac1n \EC{\Ocal}^\varepsilon(\rho^{\otimes n})
=\lim_{n\to\infty}\frac1n E^\varepsilon(\rho^{\otimes n})=\EC{\Ocal}(\rho)\, .
 \label{letter_fixed_error_cost}
\ee
\end{theorem}

\begin{proof}[Proof sketch]
Let $\xi_n$ be an output with $\PD(\xi_n,\rho^{\otimes n})\leq\varepsilon$, i.e., with squared fidelity at least $f\coloneqq1-\varepsilon^2>0$. Following the local tomography technique of Ref.~\cite[Corollary~II.2]{BrandaoPlenio2010}, Alice and Bob randomly permute the pairs and measure $\ell=\lfloor\sqrt n\rfloor$ of them with a local informationally complete measurement. They keep the remaining pairs if the outcome type is within $\ell^{-1/4}$ of the distribution for $\rho$. The probability $s_n$ of passing the test is at least $f-o(1)$, and conditioned on passing, the remaining pairs have a common single marginal $\sigma_n \xrightarrow{n \to \infty}\rho$ but can still be correlated, which is why we need the broadcast bound from Lemma~\ref{lemma:broadcast}. The properties of the measure $E$ under selective protocols shown in Lemmas \ref{lem:tomographic-branch} and \ref{lem:conditioned-broadcast} give
\bb
 E(\xi_n) \geq (n-\ell)\EC{\Ocal}(\sigma_n)+\log s_n\, .
\label{letter_postselection_cost}
\ee
Since $\ell=o(n)$ and $\log s_n \geq \log [f - o(1)] = O(1)$, dividing by $n$ and using continuity of the ordinary cost proves the lower bound in~\eqref{letter_fixed_error_cost}. The reverse inequality follows by taking a vanishing error protocol. 

For a detailed proof, we refer interested readers to Corollary~\ref{cor:strong-converse-cost} in the Supplemental Material.
\end{proof}
In the SM, we also prove that at every rate below $\EC{\Ocal}(\rho)$ the optimal fidelity vanishes exponentially (Corollary~\ref{cor:strong-converse-cost}), while at every rate above it the error can be made exponentially small (Corollary~\ref{standard_ppt_exponential_cor}). Specialized to LOCC, Theorem \ref{letter_strong_converse_thm} shows that the strong converse threshold is $E_F^\infty(\rho)$.

The results of Theorems \ref{letter_correlated_catalysis_thm} and \ref{letter_strong_converse_thm} are summarized in the non-catalytic part of Table~\ref{letter_entanglement_cost_table} of the End Matter and both step from a general relation between smoothing and broadcast regularization of entanglement measures. Specifically, we prove that for every $E$ in \eqref{letter_operation_measure_pairs}, \bb
 \lim_{n\to\infty}\frac1n E^{\varepsilon}(\rho^{\otimes n})
 = (\cl\breg{E})(\rho), \qquad \forall \varepsilon \in (0,1). 
 \label{letter_support_restricted_smoothing}
\ee Without $\cl$, the right-hand side equals the same limit with smoothing restricted to states supported in $\supp(\rho^{\otimes n})$ (Theorem~\ref{thm:broadcast-smoothing}); hence $\cl$ can be dropped wherever $\breg{E}$ is lower semicontinuous, e.g., at every full-rank state, but not in general (e.g., for pure states). The two optimizations in~\eqref{letter_support_restricted_smoothing} are very different in nature: the former varies the entire state in an $\varepsilon$-neighborhood of $\rho^{\otimes n}$, while the latter fixes the one-pair marginals and allows arbitrary correlations.

Finally, we determine the optimal dilution rate at every fixed squared fidelity $f\in(0,1)$ with a correlated catalyst.
\begin{theorem}\label{letter_catalytic_fidelity_thm}
For every $\rho$, $\Ocal\in\{\LOCC,\PPT\}$ and $0<f<1$,
\bb
 \lim_{n\to\infty}\frac1n \ECc{\Ocal}^{\sqrt{1-f}}(\rho^{\otimes n})
 = f\EC{\Ocal}(\rho)\, .
 \label{letter_fixed_fidelity_cost}
\ee
If $\EC{\Ocal}(\rho)>0$ and $(\log M_n)/n\to R$, the optimal squared fidelity tends to
\bb
 \min\left\{1,\frac{R}{\EC{\Ocal}(\rho)}\right\}\, .
 \label{letter_catalytic_fidelity_tradeoff}
\ee In particular, for every $\Ocal$ in Table~\ref{letter_entanglement_cost_table}, since $\LOCC\subseteq\Ocal$, we have $\ECcsc{\Ocal}(\rho)=0$.
\end{theorem}
\begin{proof}[Proof sketch]
Achievability follows by adapting the distillation protocol of Masajada, Philip and Streltsov~\cite[Lemma~11 and Proposition~12]{MasajadaPhilipStreltsov2026}. For the converse, we adapt the tomographic technique in the proof of Theorem \ref{letter_strong_converse_thm}.
For a detailed proof, see Section~\ref{sec:cat-strong-converse} of the SM.
\end{proof}

\textbf{\em Conclusion.}--- We characterize the cost of entanglement dilution under various classes of operations and accuracy requirements, as summarized in Table~\ref{letter_entanglement_cost_table} of the End Matter. For every class considered, preparing the correct marginals costs as much asymptotically as preparing the entire tensor product with vanishing error, and a strong converse property holds. Underlying both results is an equivalence between broadcast and smoothed regularization, two seemingly different ways of relaxing the preparation of a tensor-power state.

We further show that for several classes of operations, catalysts leave the vanishing error cost unchanged but allow us to eliminate the error entirely at the same asymptotic rate for every full-rank state, characterizing the optimal rate in terms of a broadcast-regularized quantity. Finally, below the ordinary cost, catalysts remove the strong converse and allow us to attain any fixed squared fidelity $0<f<1$ at precisely a fraction $f$ of the ordinary cost. Combined with other results on catalysis in asymptotic settings~\cite{GanardiKondraStreltsov2024,AoPhilipStreltsov2026,LamiRegulaStreltsov2024,Ganardi2026Exact}, this suggests the advantage of catalysis in asymptotic protocols is to allow for smaller errors, not to lower the asymptotic rates.

\textbf{\em Acknowledgements.}--- The authors are grateful to Ludovico Lami for discussions and suggestions. M.P. is particularly grateful to Ludovico for introducing him to the notion of broadcast regularization during an invited visit in November 2025, which marked the beginning of this project. We acknowledge financial support from the European Union (ERC StG ETQO, Grant Agreement no.~101165230).
Views and opinions expressed are however those of the author(s) only and do not necessarily reflect those of the European Union or the European Research Council. Neither the European Union nor the granting authority can be held responsible for them.

\textbf{\em AI statement.}--- We used Claude (Opus $\geq$ 4.6) and ChatGPT (Astra $\geq$ 6) to help derive some of the results and their proofs, carry out the numerical calculations and prepare a first version of the manuscript, including tikz figures. The authors take full responsibility for the content of this work.

\textbf{\em Note added.}--- While we were completing this work, Mazzola, Renner and Sutter~\cite[Theorem~2.2]{MazzolaRennerSutter2026Replica} and Schmitt~\cite[Theorem~1.1]{Schmitt2026Marginal} independently obtained~\eqref{letter_product_marginals_bound} for LOCC. Concurrently with the first version of this manuscript, Wyderka \textit{et al.}~\cite{Wyderka2026} and Lami \textit{et al.}~\cite{LamiLiRegulaWangZhu2026Independence} obtained the same bound using argument similar to ours. Schmitt and Wyderka \textit{et al.} also obtained $\ECc{\LOCC}=\EC{\LOCC}$ and the exponential strong converse~\cite{Schmitt2026Marginal,Wyderka2026}. The connection between smoothed and broadcast regularization allows us to go beyond LOCC and to prove the optimal catalytic tradeoff~\eqref{letter_fixed_fidelity_cost}.

\par\endgroup
\clearpage
\bibliography{references}
\clearpage
\onecolumngrid
\begin{center}
  \large\bfseries End Matter
\end{center}
\onecolumngrid
\definecolor{tomato}{HTML}{C63C29}
\begingroup
\centering
\begin{minipage}{\textwidth}
\centering
\begingroup
\hypersetup{citecolor=black,linkcolor=black}
\newcommand{\costnew}[1]{{\hypersetup{linkcolor=tomato,citecolor=tomato}\color{tomato}#1}}
\newcommand{\costcell}[2]{\begin{tabular}[c]{@{}c@{}}$\displaystyle #1$\\[-1pt]{\scriptsize #2}\end{tabular}}
\newcommand{\costeq}[1]{\mathrel{\underset{\text{\scriptsize #1}}{=}}}
\newcommand{\costthm}[1]{\hyperref[#1]{[Thm.~\ref*{#1}]}}
\newcommand{\costnewcell}[2]{\costnew{\costcell{#1}{#2}}}
\newcommand{\costzero}{\costnewcell{0}{\costthm{letter_catalytic_fidelity_thm}}}
\newcommand{\costmarginal}{\costcell{\ECm{\Ocal}\costnew{\,=\,{\EC{\Ocal}}}}{\cite[Cor.~2]{AoPhilipStreltsov2026Equivalence}\quad\costnew{\costthm{letter_correlated_catalysis_thm}}}}
\setlength{\tabcolsep}{2pt}
\small
\begin{tabular*}{\linewidth}{@{\extracolsep{\fill}}cccccc@{}}
\toprule[1.2pt]
& \multicolumn{2}{c}{Non-catalytic} & \multicolumn{3}{c}{Catalytic}\\
\cmidrule(lr){2-3}\cmidrule(l){4-6}
$\Ocal$ & $\EC{\Ocal}^{\exact}$
& $\ECm{\Ocal}\mathrel{\costnew{\costeq{\costthm{endmatter_costs_thm}}}}\EC{\Ocal}\mathrel{\costnew{\costeq{\costthm{endmatter_costs_thm}}}}\ECsc{\Ocal}$
& $\ECc{\Ocal}^{\exact}$ & $\ECc{\Ocal}$ & $\ECcsc{\Ocal}$\\[3pt]
\midrule[0.7pt]
\addlinespace[2pt]
$\LOCC\costeq{\cite{Gheorghiu_2008}}\SEP$
& \costcell{\reg{\ESN}}{\cite{YueChitambar2019}}
& \costcell{\reg{E_F}\costnew{=}\breg{E_F}\costnew{\,=\,\cl\breg{\ESN}}}{\cite{Hayden2001}\quad\costnew{\costthm{letter_correlated_catalysis_thm}}}
& \costnewcell{\breg{\ESN}}{\costthm{letter_zero_error_catalysis_thm}}
& \costmarginal
& \costzero\\
\midrule[0.25pt]
$\NE$
& \costcell{\reg{(E_s^{\SEP})}}{\cite{BrandaoDatta2011,LamiRegula2023}}
& \costcell{\usreg{(E_s^{\SEP})}\costnew{\,=\,\cl\breg{(E_s^{\SEP})}}}{\cite[Eq.~(S136)]{LamiRegula2023}\quad\costnew{\costthm{endmatter_costs_thm}}}
& \textemdash
& \textemdash
& \costzero\\
\midrule[0.25pt]
$\mathcal{R}^{\leq}_k$
& \costnewcell{E_{\chi,k-1}}{\costthm{letter_cost_subchannels_thm}}
& \costnewcell{\usreg{E_{\chi,k-1}}=\cl\breg{E_{\chi,k-1}}}{\costthm{letter_cost_subchannels_thm}\quad\costthm{endmatter_costs_thm}}
& \costnewcell{\breg{E_{\chi,k-1}}}{\costthm{endmatter_costs_thm}}
& \costnewcell{\ECm{\Ocal}={\EC{\Ocal}}}{[Lemma~\ref{ppt_catalytic_marginal_prop}]\quad\costthm{endmatter_costs_thm}}
& \costzero\\
\midrule[0.25pt]
$\PPT$
& \costcell{\reg{E_\kappa}}{\cite[Eq.~(S12)]{LamiMeleRegula2024}}
& \costcell{\usreg{E_\kappa}\costnew{\,=\,\cl\breg{E_\kappa}}}{\cite[Eq.~(13.427)]{Gour2025}\quad\costnew{\costthm{letter_correlated_catalysis_thm}}}
& \costnewcell{\breg{E_\kappa}}{\costthm{letter_zero_error_catalysis_thm}}
& \costmarginal
& \costzero\\
\midrule[0.25pt]
$\PPTp$
& \costcell{\reg{(E_s^{\PPT})}\costnew{\,=\,\EC{\PPT}^{\exact}}}
{\cite[Eq.~(S135)]{LamiRegula2023}\quad\costnew{\costthm{letter_ppt_cost_comparison_thm}}}
& \costcell{\usreg{(E_s^{\PPT})}\costnew{\,=\,\cl\breg{(E_s^{\PPT})}=\EC{\PPT}}}
{\cite[Eq.~(S136)]{LamiRegula2023}\quad\costnew{\costthm{endmatter_costs_thm}\quad\costthm{letter_ppt_cost_comparison_thm}}}
& \textemdash
& \textemdash
& \costzero\\
\addlinespace[2pt]
\bottomrule[1.2pt]
\end{tabular*}
\endgroup
\captionof{table}{\label{letter_entanglement_cost_table}Entanglement costs of a bipartite state $\rho$. Equalities under $\Ocal$ refer to non-catalytic costs. For $\EC{\Ocal}$ see also Corollary~\ref{catalytic_standard_marginal_cor} and~\eqref{eq:ppt-fixed-error-limit} of the SM. The LOCC protocol suffices for the last column since $\LOCC\subseteq\Ocal$ for all rows. A dash indicates that no formula is known. The superscripts $\reg{E}$, $\breg{E}$ and $\usreg{E}$ denote the ordinary, broadcast and smoothed regularization of measure $E$, respectively, and $\cl E$ denotes the lower semicontinuous envelope. Entries proved in this work are in \textcolor{tomato}{red}.}
\end{minipage}
\par\endgroup
\par\medskip
\twocolumngrid
\twocolumngrid
\textbf{\em A Single PPT Measure for Cost.}---%
Motivated by resource-theoretic considerations \cite{Gour2025}, one is also interested in larger sets of operations where the only requirement is to preserve the corresponding resource. More precisely, given a family $\Ccal$ of sets of positive semidefinite operators, we denote by $\Ccal_{\mathrm p}$ the channels mapping $\Ccal$ on the input into $\Ccal$ on the output. Following the standard literature, we denote $\NE\equiv\SEP_{\mathrm p}$. The entanglement measure governing the zero error cost under these operations, playing the role of $E$ in~\eqref{letter_operation_measure_pairs} is the logarithmic \textit{standard robustness}~\cite{VidalTarrach1999,BrandaoDatta2011,LamiRegula2023}, \bb
 E_s^{\Ccal}(\rho)\coloneqq\log\big(1+2R_s^{\Ccal}(\rho)\big)\, ,
 \label{letter_standard_robustness}
\ee since the one-shot zero error cost under $\Ccal_{\mathrm p}$ is $\log\lceil 1+R_s^{\Ccal}(\rho)\rceil$ [Eq.~\eqref{robust_integer} of the SM], within one ebit of~\eqref{letter_standard_robustness}.

The Rains set~\cite{Rains2001SDP} and its generalizations~\cite{WangJingZhu2023,Brinster2026} are sets of subnormalized states given by
\bb
 \mathcal R&\coloneqq\{G\geq0:\|G^\Gamma\|_1\leq1\}\, ,\\
 \mathcal R_k&\coloneqq\{G\geq0:\chi_{k-1}(G)\leq1\}\, ,\\
 \widetilde{\mathcal R}_k&\coloneqq\{G\geq0:\kappa_k(G)\leq1\}\, ,
 \label{endmatter_rains_sets}
\ee
where $k\geq1$, $\mathcal R_1\equiv\mathcal R$ and $\chi_{k-1}$ and $\kappa_k$ are defined for $k \in \mathbb{N}$ by the SDPs in~\eqref{hierarchy_terminal_conditions} of the SM~\cite{LamiMeleRegula2024} (the indexes follow their convention). All sets in \eqref{endmatter_rains_sets} extend $\PPT$ in the sense that for all of them, the normalized elements are precisely the PPT states. We have the relations (see e.g. \cite{Regula2019})
\bb
 \LOCC\subseteq\SEP&\subseteq\NE\, ,\\
 \SEP&\subseteq\PPT\subseteq\mathcal R_{k,\mathrm p}\subseteq\PPTp\, .
 \label{letter_operation_inclusions}
\ee
Note that the inclusions in~\eqref{letter_operation_inclusions} can be strict. For instance, the SWAP operation belongs to both $\PPTp$ and $\NE$, but \textit{not} to $\PPT$~\cite[Sec.~3.1]{Regula2019}. These differences can have significant operational consequences, e.g., in entanglement distillation, where the asymptotic rates under $\PPT$, $\mathcal{R}_{\mathrm p}$ and $\PPTp$ can strictly differ~\cite{Regula2019,WangDuan2017Irreversibility,lami2026}. We now show that, for entanglement dilution, all these PPT-type operations give rise to the same asymptotic cost, both at zero and vanishing error.
\begin{theorem}\label{letter_ppt_cost_comparison_thm}
For every bipartite state $\rho$ and every $\varepsilon\in[0,1)$, we have
\bb
0\leq \EC{\PPT}^{\varepsilon}(\rho)-\EC{\PPTp}^{\varepsilon}(\rho)\leq 1.
\label{letter_ppt_one_shot_gap}
\ee
Thus the asymptotic costs under $\PPT$ and $\PPTp$ are equal, both at zero and at vanishing error, i.e.
\bb
\EC{\PPT}^{\exact}(\rho)&=\EC{\PPTp}^{\exact}(\rho),\\
\EC{\PPT}(\rho)&=\EC{\PPTp}(\rho).
\ee
\end{theorem}
\begin{proof}[Proof sketch]
    Following Ref.~\cite{WangWilde2020}, exploiting the symmetry of a maximally entangled state, we can twirl any dilution protocol and characterize its feasibility through semidefinite constraints for a fixed input Schmidt rank. A simple modification of a feasible $\PPTp$ protocol yields a feasible $\PPT$ protocol with at most twice the input Schmidt rank. This, together with the inclusion $\PPT \subseteq \PPTp$, establishes the first claim. The equality of the asymptotic costs follows by regularization of \eqref{letter_ppt_one_shot_gap}
\end{proof}
By~\eqref{letter_operation_inclusions}, the same asymptotic costs are obtained under $\mathcal R_{k,\mathrm p}$, which marks a striking difference with respect to distillation. In particular, all lower bounds on the asymptotic PPT entanglement cost, e.g., the logarithmic fidelity of binegativity~\cite{WangJingZhu2023}, immediately extend to $\PPTp$ operations. This is rather surprising, since even the logarithmic negativity can increase under $\PPTp$ operations~\cite{Chitambar2020}.

\textbf{\em Subchannels and operational interpretation to $\chi$-hierarchy.}---%
Having established that the cost under channels that preserve the sets in \eqref{endmatter_rains_sets} are all equal, we now ask whether dilution rates can improve by relaxing the set to trace-non-increasing maps. The next Theorem shows that this can lower the cost even when we require complete preservation of $\mathcal R_k$, i.e. preservation of $\mathcal{R}_k$ also when acting on a part of the system. Denoting these \textit{sub}channels by $\mathcal R_k^{\leq}$, we have the following Theorem, which provides to our knowledge the first operational interpretation of the $\chi$-hierarchy of~\cite{LamiMeleRegula2024}.
\begin{theorem}
\label{letter_cost_subchannels_thm}
    For every bipartite state $\rho$ and every $k \in \mathbb{N}$, we have\bb
\label{letter_rains_subchannel_cost}
 \EC{\mathcal{R}^{\leq}_k}^{\exact}(\rho)= E_{\chi, k-1}(\rho).
\ee
\end{theorem}
\begin{proof}[Proof sketch]
Achievability follows from the additivity of $E_{\chi,k-1}$ and the observation that the measure-and-prepare subchannel $\Lambda(X)\coloneqq\Tr[\Phi_M X]\rho$ completely preserves $\mathcal R_k$ whenever $M\geq\chi_{k-1}(\rho)$.
Conversely, since $\Phi_M/M\in\mathcal R_k$, any allowed subchannel mapping $\Phi_M$ to $\rho$ must satisfy $\rho/M\in\mathcal R_k$, i.e. $M\geq\chi_{k-1}(\rho)$.
For details, we refer the reader to the proof of Theorem~\ref{hierarchy_subchannel_costs_thm} of the SM.
\end{proof} For $k=1$, this identifies the zero error cost under completely Rains-preserving subchannels~\cite{Rains2001SDP} with the logarithmic negativity $E_N(\rho)=\log\|\rho^\Gamma\|_1$, which previously was only known to have a partial operational interpretation as zero error PPT cost for a specific class of states~\cite{AudenaertPlenioEisert2003}. By~\cite[Theorem~8]{Brinster2026}, in general the zero error cost can increase strictly with $k$ for arbitrarily many consecutive levels, eventually reaching the PPT cost $\EC{\PPT}^{\exact}(\rho)=\reg{E_\kappa}(\rho)$~\cite{LamiMeleRegula2024,MeleSenLami2026SingleLetter}. On the other hand, for the set $\widetilde{\mathcal R}^{\leq}_k$, since all the measures $E_{\kappa,k}\coloneqq\log\kappa_k$ coincide upon regularization, we get for every $k \in \mathbb{N}$\bb
 \EC{\widetilde{\mathcal{R}}^{\leq}_k}^{\exact}(\rho)= \reg{E}_{\kappa, k}(\rho) = \EC{\PPT}^{\exact}(\rho).
\ee
\textbf{\em A complete picture for all operations.}---
The sets of operations and corresponding measure considered in this paper (and more in general in any quantum resource theory \cite{Gour2025}) can be grouped into two families, denoted $\Fcomp$ and $\Fpres$ in~\eqref{eq:catalytic-classes} and~\eqref{eq:preserving-classes} of the SM. The first is composed by \textit{completely-resource non-generating maps}, such as those in~\eqref{letter_operation_measure_pairs}, which have the key property that if they are tensored with an identity, the overall map remains in the set (this is key when we need to sequentially reuse a catalyst while keeping the outputs of the previous runs). The second consists of \textit{resource non-generating maps}, and contains e.g. $(\NE,E_s^{\SEP})$, $(\PPTp,E_s^{\PPT})$, and for elements of this class the property can fail (a counterexample is again the swap operation). While for the latter the proofs of Theorems \ref{letter_zero_error_catalysis_thm} and \ref{letter_correlated_catalysis_thm}  cannot be applied for this reason, all other results, such as the strong converse property and the equivalence with the marginal variant can be extended also to these classes, because crucially the equivalence in \eqref{letter_support_restricted_smoothing} applies also here. Note that this result closes a major open problem in entanglement theory, as to our knowledge the strong converse for cost was only known for asymptotically resource non-generating operations (by the GQSL \cite{BrandaoPlenio2010, Lami2025Stein, HayashiYamasakiStein}) and for specific classes of states \cite{Kondra2026VeryStrong}. This Theorem 
\begin{theorem}\label{endmatter_costs_thm}
For every pair $(\Ocal,E)\in\Fcomp\cup\Fpres$,
\bb
 \EC{\Ocal}^{\exact}&=\reg{E}\, ,\\
\EC{\Ocal}=\usreg{E} &=\ECsc{\Ocal}= \cl\breg{E}= \ECm{\Ocal}\, .
 \label{endmatter_ordinary_costs}
\ee
\end{theorem}
\begin{proof}[Proof sketch]
The one-shot bound~\eqref{letter_one_shot_cost_bound} holds also for the other families (see ~\eqref{eq:cost-gauge-gap} of the SM). Regularizing and smooth-regularizing gives first equalities in \eqref{endmatter_ordinary_costs}. To see the last equality, symmetrizing the output of a protocol using $\log M$ ebits gives $\Omega_n\in\Bc_n(\sigma_n)$ with $\sigma_n$ approaching $\rho$. Thus
\bbb
 \breg{E}(\sigma_n)\leq\frac{E(\Omega_n)}{n}\leq\frac{\log M+2}{n}\, ,
\eee
and taking the lower semicontinuous envelope gives $\leq$; the reverse inequality is trivial, as every ordinary protocol is also a marginal one. The two central equalities in the second line of \eqref{endmatter_ordinary_costs} follow from \eqref{letter_support_restricted_smoothing}, which also proves the strong converse property. A detailed proof is provided in Theorem \ref{thm:broadcast-smoothing} of the SM.
\end{proof}
Clearly, for $(\Ocal,E)\in\Fcomp$, the equivalences in \eqref{endmatter_ordinary_costs} can be combined with the results for catalysis (see ~\eqref{letter_exact_catalytic_cost}, \eqref{letter_catalytic_cost_envelope} and~\eqref{letter_fixed_fidelity_cost} in the main text). Table~\ref{letter_entanglement_cost_table} summarizes all the main results of our paper in a tabular form.

\onecolumngrid
\clearpage
\begin{center}
  \large\bfseries Supplemental Material
\end{center}

\setcounter{section}{0}
\setcounter{subsection}{0}
\setcounter{subsubsection}{0}
\setcounter{theorem}{0}
\setcounter{equation}{0}
\setcounter{figure}{0}
\setcounter{table}{0}
\renewcommand{\thetheorem}{\thesection.\arabic{theorem}}
\makeatletter
\let\p@subsection\@empty
\let\p@subsubsection\@emptysymmetry
\makeatother
\renewcommand{\theequation}{S\arabic{equation}}
\renewcommand{\thesection}{S\arabic{section}}
\renewcommand{\thesubsection}{\thesection.\arabic{subsection}}
\renewcommand{\thesubsubsection}{\thesubsection.\arabic{subsubsection}}
\renewcommand{\thefigure}{S\arabic{figure}}
\renewcommand{\thetable}{S\arabic{table}}
\setcounter{secnumdepth}{3}

Section~\ref{notation_sec} introduces the notation and recalls the known results on entanglement dilution. In Sec.~\ref{app_qaep}, we study the broadcast regularization of entanglement measures and its relation to smoothing. We apply these results to the entanglement cost in Sec.~\ref{preserving_costs_sec}. Section~\ref{sec:broadcast-smoothing} deals with the strong converse and the optimal fidelity attainable with a correlated catalyst. In Sec.~\ref{main_sec}, we present numerical results for Werner and isotropic states.

\section{Preliminaries}\label{notation_sec}

\subsection{General notation and entanglement measures}\label{sec_notation}

We work on finite-dimensional bipartite systems and take logarithms to base two. We write $\Dens$, $\Subdens$, $\Pos$, $\Herm$ and $\Lin$ for states, subnormalized states, positive semidefinite (PSD) operators, Hermitian operators and linear operators, respectively. Quantum channels $\mathcal{N}\in\mathrm{CPTP}(A\to B)$ are completely positive and trace-preserving maps from $\Lin(A)$ to $\Lin(B)$. Subchannels need only be trace-non-increasing and will be denoted by $\mathcal{N}\in\mathrm{CPTNI}(A\to B)$. In the following, Alice and Bob hold systems $A$ and $B$, respectively, and $\Gamma$ denotes partial transposition on all of Bob's systems. For a bipartite state $\rho$ on $AB$, we put
\bb
d_* \coloneqq \min\{d_A,d_B\},\qquad P \coloneqq \supp\rho,\qquad P_n \coloneqq P^{\otimes n},\qquad \ket{\Phi_M} \coloneqq M^{-1/2}\sum_{j=1}^M\ket{jj}\, .
\label{preliminary_notation}
\ee
The sets of separable states~\cite{Werner1989} and of states with positive partial transpose (PPT)~\cite{Peres1996,Horodecki1996} are, respectively,
\bb
\SEP(A:B) &\coloneqq \operatorname{conv}\{\alpha\otimes\beta:\alpha\in\Dens(A),\ \beta\in\Dens(B)\}\, ,\\
\PPT(A:B) &\coloneqq \{\sigma\in\Dens(AB):\sigma^\Gamma\geq0\}\, .
\label{ppt_states}
\ee States that are not separable are called \textit{entangled}, and states that are not PPT are abbreviated as NPT. Given a pure state $\ket{\psi}$, we use the symbol $\psi$ for its rank-one projector. Our convention for the fidelity is the root fidelity. For normalized states we use
\bb
F(\rho,\sigma) &\coloneqq \norm{\sqrt\rho\sqrt\sigma}_1,\qquad T(\rho,\sigma) \coloneqq \tfrac12\norm{\rho - \sigma}_1,\qquad \PD(\rho,\sigma) \coloneqq \sqrt{1 - F(\rho,\sigma)^2}\, ,\\
\Beps(\rho) &\coloneqq \{\sigma\in\Dens:\PD(\sigma,\rho) \leq \varepsilon\}\, ,
\label{ball}
\ee
where $T$ is the trace distance and $\PD$ is the purified distance. Both satisfy the data-processing inequality under quantum channels and are related by the Fuchs--van de Graaf inequalities~\cite{Fuchs1999} $T \leq \PD \leq \sqrt{2T}$.
Given a set of PSD operators $\Ccal$ and a projector $P$, we denote by $\eval{\Ccal}_{P}$ the restriction of $\Ccal$ to the support of $P$. On $n$ copies we write $P_n$ for the corresponding projector. In particular,
\bb
\eval{\Ccal}_{P} \coloneqq \{X\in\Ccal:PXP=X\},\qquad \BepsP{P_n}(\rho^{\otimes n}) \coloneqq \{\sigma\in\Beps(\rho^{\otimes n}):P_n\sigma P_n=\sigma\}\, .
\label{projection_restriction}
\ee We will use a local positive operator-valued measure (POVM) with elements $M_x=A_a\otimes B_b$, where $x=(a,b)$. A POVM with $J$ elements is said to be \textit{informationally complete} if
\bb
\sum_{x=1}^J M_x = \Id,\qquad \operatorname{span}_{\mathbb{R}}\{M_x:1 \leq x \leq J\} = \Herm(AB)\, .
\label{informationally_complete_povm}
\ee

We denote the von Neumann entropy by $H(\rho)=-\Tr[\rho\log\rho]$ and the smallest positive eigenvalue of $\rho$ by $\lmin(\rho)$. For $t,u\in[0,1]$, the binary entropy and binary relative entropy are
\bb
\hb(t) \coloneqq -t\log t - (1 - t)\log(1 - t),\qquad d_2(t\Vert u) \coloneqq t\log(t/u) + (1 - t)\log[(1 - t)/(1 - u)]\, .
\label{binary_entropies}
\ee For a state $\rho$ and a PSD operator $G$ with $\supp\rho\subseteq\supp G$, we use the Umegaki relative entropy~\cite{umegaki1962conditional} and the max-relative entropy~\cite{Datta2009}
\bb
D(\rho\Vert G) &\coloneqq \Tr[\rho(\log\rho - \log G)]\, ,\\
\Dmax(\rho\Vert G) &\coloneqq \log\inf\{\lambda:\rho \leq \lambda G\}\, .
\label{relative_entropies}
\ee
Both quantities are $+\infty$ when the support condition fails, and $D \leq \Dmax$~\cite{Datta2009}. $D$ is jointly convex~\cite{lieb1973convex,lindblad1974expectations} and $\Dmax$ is jointly quasi-convex~\cite{Datta2009}.  We can extend the definition of the max-relative entropy in~\eqref{relative_entropies} to Hermitian $X$ in the first argument~\cite{WangWilde2019Alpha},
\bb
\Dmax(X\Vert G) \coloneqq \log\inf\{\lambda \geq 0:-\lambda G \leq X \leq \lambda G\}\, ,
\label{dmax}
\ee
which agrees with~\eqref{relative_entropies} for $X\geq0$. When the second argument is a set $\Ccal$ of PSD operators we mean
\bb
D(\rho\Vert\Ccal) \coloneqq \inf_{G\in\Ccal}D(\rho\Vert G),\qquad \Dmax(X\Vert\Ccal) \coloneqq \inf_{G\in\Ccal}\Dmax(X\Vert G)\, .
\label{set_divergences}
\ee
For convex $\Ccal$ the latter problem can be solved by testing feasibility of $-\lambda G\leq X\leq\lambda G$ for fixed $\lambda\geq0$ and variable $G\in\Ccal$, and when $\Ccal$ is specified by affine and PSD constraints, this becomes a semidefinite program (SDP). For a family $\{\Ccal_n\}_{n\in\mathbb N}$ closed under tensor products, additivity of the divergences in~\eqref{relative_entropies} and Fekete's lemma~\cite{Fekete1923} give
\bb
\reg{D}(\rho\Vert\Ccal) \coloneqq \lim_{n\to\infty}\frac1nD(\rho^{\otimes n}\Vert\Ccal_n) = \inf_{n\geq1}\frac1nD(\rho^{\otimes n}\Vert\Ccal_n)\, ,
\label{regularized_relative_entropy}
\ee
and similarly for $\Dmax$. We also consider the corresponding smoothed quantity with respect to the first argument and write
\bb
\Dmax^\varepsilon(\rho^{\otimes n}\Vert\Ccal_n)&\coloneqq\inf_{\xi\in\Beps(\rho^{\otimes n})}\Dmax(\xi\Vert\Ccal_n)\, ,\qquad \eval{\Dmax^\varepsilon}_{P_n}(\rho^{\otimes n}\Vert\Ccal_n)&\coloneqq\inf_{\xi\in\BepsP{P_n}(\rho^{\otimes n})}\Dmax(\xi\Vert\Ccal_n)\, ,
\label{smoothed_set_divergence}
\ee
and likewise for $D$. In the following, an entanglement measure is a functional
\bb
E:\Dens(AB)\to\mathbb{R}_+\, ,
\label{entanglement_functional}
\ee
satisfying some basic properties (see, e.g., Ref.~\cite[Chapter~9]{khatriPrinciplesQuantumCommunication}). For all $\varepsilon\in[0,1)$, we consider as in \eqref{smoothed_set_divergence} both the usual smoothing and the smoothing restricted to the support of the target,
\bb
E^\varepsilon(\rho^{\otimes n}) \coloneqq \inf_{\omega\in\Beps(\rho^{\otimes n})}E(\omega),\qquad \eval{E^\varepsilon}_{P_n}(\rho^{\otimes n}) \coloneqq \inf_{\omega\in\BepsP{P_n}(\rho^{\otimes n})}E(\omega)\, .
\label{support_restricted_smoothing}
\ee
We say $E$ is \textit{lower semicontinuous} (l.s.c.) at $\rho$ if
\bb
 E(\rho)=\lim_{\varepsilon\to0^+} \inf_{\sigma\in\Beps(\rho)}E(\sigma)\, . \label{lower_semicontinuity}
\ee
If $E$ is l.s.c. everywhere, the infima are minima, since the two balls are compact, and both quantities in \eqref{support_restricted_smoothing} converge to $E(\rho^{\otimes n})$ as $\varepsilon\to0$ for fixed $n$. If $E$ is not l.s.c., we consider its l.s.c. envelope
\bb
 (\cl E)(\rho)\coloneqq \lim_{\varepsilon\to0^+}\inf_{\sigma\in\Beps(\rho)}E(\sigma)=\lim_{\varepsilon\to0^+}E^\varepsilon(\rho)\, .
 \label{eq:lsc-definition}
\ee
We use the notation $\cl$ since the epigraph of $\cl E$ is the closure of the epigraph of $E$. Equivalently, $\cl E$ is the largest l.s.c. function bounded above by $E$.

Following Ref.~\cite[Eq.~(10)]{Regula2023}, we write
\begin{align}
\usreg{E}(\rho) &\coloneqq \lim_{\varepsilon\to0}\limsup_{n\to\infty}\frac1n E^\varepsilon(\rho^{\otimes n})\, ,
\label{smooth_regularization}\\
\lsreg{E}(\rho)& \coloneqq \lim_{\varepsilon\to1^-}\liminf_{n\to\infty}\frac1n E^\varepsilon(\rho^{\otimes n})\, .
\label{strong_converse_regularization}
\end{align}
The corresponding support-restricted regularizations, i.e., when $E^\varepsilon$ is replaced by $\eval{E^\varepsilon}_{P_n}$, are denoted by $\eval{\usreg{E}}_P$ and $\eval{\lsreg{E}}_P$, respectively. When $E$ is subadditive under tensor products (which will always be the case in this work), Fekete's lemma~\cite{Fekete1923} gives
\bb
\reg{E}(\rho)\coloneqq\lim_{n\to\infty}\frac1n E(\rho^{\otimes n})=\inf_{n\geq1}\frac1n E(\rho^{\otimes n})\, .
\ee A measure  $E$ is \textit{faithful} on separable (resp. PPT) states if $E(\sigma) = 0 \iff \sigma \in \mathrm{SEP}(A:B)$ (resp. $\in \PPT(A:B)$). We have $\SEP\subseteq\PPT$, with equality for two qubits and for a qubit and a qutrit~\cite{Horodecki1996}. Taking $\Ccal=\SEP$ and $\Ccal=\PPT$ in~\eqref{set_divergences} gives the relative entropy of entanglement~\cite{Vedral1997,VedralPlenio1998} and the relative entropy of PPT entanglement~\cite{Rains1999}, respectively, where the infimum is actually a minimum by lower semicontinuity. We will also use the Rains set~\cite{Rains1999,Rains2001SDP}
\bb
\mathcal{R}\coloneqq \{G\geq0:\|G^\Gamma\|_1\leq1\},\label{rains_set}
\ee and the corresponding entanglement measures in \eqref{set_divergences}, called respectively the Rains bound $R(\rho) \coloneqq D(\rho\Vert\mathcal{R})$~\cite{Rains2001SDP} and the max-Rains bound $R_{\max}(\rho)\coloneqq\Dmax(\rho\Vert\mathcal R)$~\cite{WangDuan2016,WangFangDuan2019}. The latter admits an SDP formulation:
\bb
2^{R_{\max}(\rho)}
&=\min\{\Tr S_0:G\geq\rho,\ -S_0\leq G^\Gamma\leq S_0\}\\
&=\max\{\Tr[\rho W]:W\geq0,\ -\Id\leq W^\Gamma\leq\Id\}\, .
\label{max_rains_sdp}
\ee Notice that $\mathcal{R}\subseteq\Subdens$ consists of subnormalized states and $\mathcal{R}\cap\Dens=\PPT$.
For a convex set $\Ccal$ of states, e.g., $\Ccal \in \{\SEP,\PPT\}$, the \textit{standard robustness} with respect to $\Ccal$ is defined as~\cite{VidalTarrach1999}
\bb
R_s^{\Ccal}(\rho) &\coloneqq \inf\left\{t\geq0:\frac{\rho+t\sigma}{1+t}\in\Ccal,\ \sigma\in\Ccal\right\}\,.
\label{standard_robustness}
\ee We will also consider the corresponding base norm on Hermitian operators; writing $X\leq_{\Ccal}Y$ if $Y-X\in\operatorname{cone}(\Ccal)$, as in Ref.~\cite[Eq.~(4)]{Regula2022Probabilistic}, we let
\bb
g_s^{\Ccal}(X)&\coloneqq\min\{\Tr[A+B]:X=A-B,\ A,B\in\operatorname{cone}(\Ccal)\}\\
&=\min\{\Tr S:-S\leq_{\Ccal}X\leq_{\Ccal} S\}\, .
\label{eq:base-norm}
\ee For a state $\rho$, we have
\bb
g_s^{\Ccal}(\rho) =1+2R_s^{\Ccal}(\rho).
\label{eq:base-robustness}
\ee We will mostly focus on the cases where $\Ccal$ is the set of separable or PPT states and write
\bb
\label{eq:log-standard-robustness}
E_s^{\SEP}(\rho)\coloneqq\log g_s^{\SEP}(\rho),\qquad
E_s^{\PPT}(\rho)\coloneqq\log g_s^{\PPT}(\rho).
\ee
It is easy to see using \eqref{standard_robustness} that the measures in \eqref{eq:log-standard-robustness} are faithful on separable (respectively PPT) states, subadditive, l.s.c. and normalized, in the sense that
\bb
E_s^{\SEP}(\Phi_M)=E_s^{\PPT}(\Phi_M)=\log(2M-1).
\label{eq:base-mes}
\ee
Moreover, $E_s^{\Ccal}$ is monotone under operations $\Lambda$ preserving the $\Ccal$ cone (called non-entangling, or NE, operations for $\Ccal=\SEP$ in~\eqref{eq:ne-pptp}), namely
\bb
E_s^{\Ccal}(\Lambda(\rho))\leq E_s^{\Ccal}(\rho)\, .
\label{eq:base-contraction}
\ee Given a pure state $\psi$ on $AB$, its Schmidt rank is $\operatorname{SR}(\psi)\coloneqq\operatorname{rank}\psi_A=\operatorname{rank}\psi_B$. Minimizing the largest Schmidt rank in a pure-state decomposition gives the \textit{Schmidt number}~\cite{TerhalHorodecki2000}, while minimizing the average entropy of entanglement gives the \textit{entanglement of formation}~\cite{Bennett1996}. Explicitly,
\bb
\SN(\rho) &\coloneqq \min_{\rho=\sum_j p_j\psi_j}\max_{j:p_j>0}\operatorname{SR}(\psi_j),\qquad \ESN(\rho)\coloneqq\log\SN(\rho)\, ,\\
E_F(\rho) &\coloneqq \min_{\rho=\sum_j p_j\psi_j}\sum_j p_j H((\psi_j)_A)\, ,
\label{schmidt_formation}
\ee
where both minima run over finite pure-state ensembles. Clearly, $E_F\leq\ESN$. Both measures are subadditive under tensor products, and subadditivity can be strict~\cite{TerhalHorodecki2000, Shor2004Additivity, Hastings2009}. The Schmidt number is l.s.c., since the convex hull of pure states of Schmidt rank at most $r$ is compact for all $r$.

We now recall the logarithmic negativity~\cite{VidalWerner2002, Plenio_2005} and the $\kappa$-entanglement~\cite{WangWilde2020},
\bb
E_N(\rho)&\coloneqq\log\|\rho^\Gamma\|_1 = \log\min\{\Tr S:-S\leq\rho^\Gamma\leq S\}\ ,\\
E_\kappa(\rho)&\coloneqq\log\min\{\Tr S:S\geq0,\ -S^\Gamma\leq\rho^\Gamma\leq S^\Gamma\}\, .
\label{EN}
\ee
Comparing the SDPs, one immediately has $R_{\max} \leq E_N\leq E_\kappa$, and the last two coincide whenever $|\rho^\Gamma|^\Gamma\geq0$, a condition called \textit{positive binegativity}~\cite{AudenaertPlenioEisert2003,WangWilde2020}. By~\eqref{dmax} and the primal SDPs in~\eqref{EN}, we have the correspondence
\bb
E_N(\rho)=\Dmax(\rho^\Gamma\Vert\Subdens),\qquad E_\kappa(\rho)=\Dmax(\rho^\Gamma\Vert\PPT)\, .
\label{en_kappa_dmax}
\ee
While $R_{\max}$ and $E_N$ are additive, $E_\kappa$ can be strictly subadditive~\cite{LamiMeleRegula2024,wang2024errata}. Two hierarchies of entanglement measures~\cite{LamiMeleRegula2024} were introduced to approximate the entanglement cost, which we now recall. For $p\geq0$ and $q\geq1$ let
\bb
E_{\chi,p}(\rho)\coloneqq\log\chi_p(\rho),\qquad E_{\kappa,q}(\rho)\coloneqq\log\kappa_q(\rho)\, .
\label{hierarchy_measures}
\ee
Putting $S_{-1}=\rho$, their primal SDPs are~\cite[Eqs.~(S30) and~(S36)]{LamiMeleRegula2024}
\bb
\chi_p(\rho)&=\min\{\Tr S_p:-S_i\leq S_{i-1}^\Gamma\leq S_i,\ 0\leq i\leq p\}\, ,\\
\kappa_q(\rho)&=\min\{\Tr S_{q-1}:-S_i\leq S_{i-1}^\Gamma\leq S_i,\ 0\leq i\leq q-1,\ S_{q-1}^\Gamma\geq0\}\, .
\label{hierarchy_terminal_conditions}
\ee Note that $E_{\chi,0}\equiv E_N$ and $E_{\kappa,1}\equiv E_\kappa$. The two hierarchies satisfy the order relation~\cite{LamiMeleRegula2024}
\bb
\label{hierarchy_order}
E_N\leq E_{\chi,p}\leq E_{\chi,p+1}\leq E_{\kappa,q+1}\leq E_{\kappa,q}\leq E_\kappa\, .
\ee The corresponding dual SDPs are~\cite[Propositions~S15 and~S17]{LamiMeleRegula2024}
\bb
\chi_p(\rho)&=\max\left\{\Tr[\rho(V_0-W_0)^\Gamma]:
\begin{aligned}
&V_i,W_i\geq0,\quad 0\leq i\leq p,\\
&V_i+W_i=(V_{i+1}-W_{i+1})^\Gamma,\quad 0\leq i<p,\\
&V_p+W_p=\Id
\end{aligned}
\right\}\, ,\\
\kappa_q(\rho)&=\max\left\{\Tr[\rho(V_0-W_0)^\Gamma]:
\begin{aligned}
&V_i,W_i\geq0,\quad 0\leq i\leq q-1,\\
&V_i+W_i=(V_{i+1}-W_{i+1})^\Gamma,\quad 0\leq i<q-1,\\
&(V_{q-1}+W_{q-1})^\Gamma\leq\Id
\end{aligned}
\right\}\, ,
\label{hierarchy_dual_sdps}
\ee
where both SDPs satisfy strong duality~\cite[Propositions~S15 and~S17]{LamiMeleRegula2024}. Tensoring feasible primal solutions proves subadditivity of $E_{\chi,p}$ and $E_{\kappa,q}$~\cite[Propositions~S20 and~S21]{LamiMeleRegula2024}; for the lower hierarchy one can also tensor dual solutions, which proves full additivity~\cite[Proposition~S20]{LamiMeleRegula2024}. All these quantities are continuous~\cite[Proposition~S23]{LamiMeleRegula2024}, in particular l.s.c.

Since $\mathcal R=\{G\geq0:\chi_0(G)\leq1\}$, it is natural to consider the two hierarchies of sets~\cite{WangJingZhu2023,Brinster2026} defined for $k\geq1$ by taking the hierarchies \eqref{hierarchy_terminal_conditions} as gauges (Minkowski functionals), i.e.,\footnote{\hsize=\textwidth\relax We write $\mathcal R_k$ instead of $\PPT_k$ since these sets generalize the Rains set~\eqref{rains_set} and admit \textit{sub}normalized operators.}
\bb
\mathcal{R}_k &\coloneqq \{G \geq 0: \chi_{k-1}(G) \leq 1\}\, ,\\
\widetilde{\mathcal{R}}_k &\coloneqq \{G \geq 0: \kappa_k(G) \leq 1\}\, .
\ee
Equivalently, $G_0\geq0$ belongs to $\mathcal R_k$ if and only if there exist $G_1,\ldots,G_k\geq0$ such that
\bb
-G_{j+1}\leq G_j^\Gamma\leq G_{j+1}\quad(0\leq j<k),\qquad \Tr G_k\leq1\, .
\label{R_p_hierarchy}
\ee
For $\widetilde{\mathcal R}_k$ we require in addition that $G_k^\Gamma\geq0$. We put
\bb
\mathcal R_0\coloneqq\Subdens,\qquad \widetilde{\mathcal R}_0\coloneqq\{G\in\Subdens:G^\Gamma\geq0\},\qquad \mathcal R_1\equiv\mathcal R,\qquad \mathcal R_\infty\coloneqq\bigcap_{k\geq1}\mathcal R_k\, .
\label{rains_initial_levels}
\ee
For every $k\geq1$ and $q\geq0$, we have
\bb
\widetilde{\mathcal{R}}_q\subseteq\widetilde{\mathcal{R}}_{q + 1}\subseteq\mathcal{R}_{k + 1}\subseteq\mathcal{R}_k,\qquad \mathcal{R}_k\cap\Dens = \PPT\, .
\label{reference_set_inclusions}
\ee The inclusions follow from~\eqref{hierarchy_order}, observing that for $q=0$ we may take $G_1=G_0^\Gamma$. Every normalized element of $\mathcal R_k$ is PPT since it belongs to $\mathcal R$, and every PPT state admits the alternating chain at every level. As a generalization of~\eqref{en_kappa_dmax}, we obtain
\bb
E_{\chi,p}(\rho)=\Dmax(\rho^\Gamma\Vert\mathcal{R}_p),\qquad E_{\kappa,q}(\rho)=\Dmax(\rho^\Gamma\Vert\widetilde{\mathcal{R}}_{q-1})\, .
\label{hierarchy_gauges}
\ee
For comparison, on taking $\rho$ itself as the first argument, we have
\bb
\Dmax(\rho\Vert\mathcal R_k)&=\log\min_{G\geq\rho}\chi_{k-1}(G)\, ,\\
\Dmax(\rho\Vert\widetilde{\mathcal R}_k)&=\log\min_{G\geq\rho}\kappa_k(G)\, .
\label{rmax}
\ee
Thus the hierarchy constraints apply to a positive majorant $G$ of $\rho$. For $k=1$ the first line is precisely~\eqref{max_rains_sdp}. By~\eqref{reference_set_inclusions}, \eqref{hierarchy_gauges} and~\eqref{rmax},
\bb
R(\rho)\leq R_{\max}(\rho)\leq \Dmax(\rho\Vert\mathcal R_k)&\leq E_{\chi,k-1}(\rho)\leq E_{\kappa,q}(\rho)\leq E_\kappa(\rho)\, .
\label{lmr_chain}
\ee  Considering the regularized relative entropies with respect to the various sets, we have for every $k\geq1$ the relations \cite{FangFawziFawziAEP, FangFawziFawziEfficient, AoPhilipStreltsov2026, Brinster2026}:
\bb
\reg{R}(\rho)\leq\reg{D}(\rho\Vert\mathcal R_k)
\leq\sup_{j\geq1}\reg{D}(\rho\Vert\mathcal R_j)
=\reg{D}(\rho\Vert\widetilde{\mathcal R}_k)=\reg{D}(\rho\Vert\PPT) \leq \reg{D}(\rho\Vert\SEP) \, .
\label{r_depth_limit}
\ee

For $E\in\{E_{\chi,p},E_{\kappa,q},\ESN,E_s^{\SEP},E_s^{\PPT}\}$ we let $E=\log g$ and write
\bb
g^\varepsilon(\rho) \coloneqq \min_{\sigma\in\Beps(\rho)}g(\sigma),\qquad E^\varepsilon(\rho) = \log g^\varepsilon(\rho)\, .
\label{unlogged_smoothing}
\ee
We use the same convention for support-restricted smoothing and we use $\min$ because all quantities are l.s.c.

For pure states the values of these measures are well known~\cite{Bennett1996,VidalWerner2002,WangWilde2020}. Let $\ket{\psi}=\sum_{j=1}^r\sqrt{\lambda_j}\ket{jj}$ in the Schmidt basis, with $\lambda_j>0$. We have
\bb
E_F(\psi)&=H(\psi_A)=H(\boldsymbol\lambda)=-\sum_{j=1}^r\lambda_j\log\lambda_j,\qquad \ESN(\psi)=\log r\, ,\\
\Dmax(\psi\Vert\mathcal R_k)&=E_{\chi,p}(\psi)=E_{\kappa,q}(\psi)=H_{1/2}(\boldsymbol\lambda)\coloneqq2\log\sum_{j=1}^r\sqrt{\lambda_j}\, .
\label{pure_schmidt_entropy}
\ee
By strict concavity of the logarithm, $H(\boldsymbol\lambda)<H_{1/2}(\boldsymbol\lambda)$ unless the nonzero Schmidt probabilities are all equal. In particular, all the measures in~\eqref{pure_schmidt_entropy} equal $\log M$ on $\Phi_M$.

\subsection{Entanglement dilution}\label{sec_hierarchies}

In entanglement dilution, Alice and Bob share a maximally entangled state $\Phi_M$ of Schmidt rank $M$ and wish to prepare a state $\rho$ on $AB$. Let $\Ocal$ be the class of channels they are allowed to implement. With the notation of the main text, let $\Lambda(\Phi_M) = \xi$, so the one-shot cost at error $0 \leq \varepsilon < 1$ is
\bb
\EC{\Ocal}^\varepsilon(\rho) &\coloneqq \inf_{M\in\mathbb{N},\,\Lambda\in\Ocal}\{\log M:\PD(\xi,\rho) \leq \varepsilon\}\, ,\\
\EC{\Ocal}^0(\rho) &= \inf_{M\in\mathbb{N},\,\Lambda\in\Ocal}\{\log M:\xi = \rho\}\, .
\label{cost_def}
\ee
For $n$ copies, the target in this definition is $\rho^{\otimes n}$, and we denote the state prepared on the $n$ output pairs $S = A^nB^n$ by
\bb
\xi_n \equiv \Lambda_n(\Phi_M)\, .
\label{dilution_output}
\ee
Thus, in~\eqref{cost_def} we require the \textit{global} state $\xi_n$ to be $\varepsilon$-close to $\rho^{\otimes n}$. In the task of \textit{marginal} dilution~\cite{GanardiKondraStreltsov2024}, we only ask that each of the $n$ pairs be $\varepsilon$-close to $\rho$, i.e.,
\bb
\ECm{\Ocal}^{\varepsilon,(n)}(\rho) \coloneqq \inf_{M\in\mathbb{N},\,\Lambda_n\in\Ocal}\left\{\log M:\max_{1\leq i\leq n}\PD((\xi_n)_{A_iB_i},\rho) \leq \varepsilon\right\}\, .
\label{marginal_one_shot}
\ee
Equivalently, we may require that the average one-pair marginal $\bar\xi_n\coloneqq n^{-1}\sum_{i=1}^n(\xi_n)_{A_iB_i}$ satisfy $\PD(\bar\xi_n,\rho)\leq\varepsilon$. One direction follows from concavity of the fidelity, while the other follows by uniformly permuting the output pairs. The two definitions clearly coincide for $n = 1$; for arbitrary $n$, by monotonicity of the purified distance under partial trace,
\bb
\ECm{\Ocal}^{\varepsilon,(n)}(\rho) \leq \EC{\Ocal}^\varepsilon(\rho^{\otimes n})\, .
\label{marginal_vs_global}
\ee
Note that, whenever $\Ocal$ allows independent protocols in parallel, the marginal cost is subadditive even at nonzero error. Indeed, marginal errors do not accumulate, so that
\bb
\ECm{\Ocal}^{\varepsilon,(n + \ell)}(\rho) \leq \ECm{\Ocal}^{\varepsilon,(n)}(\rho) + \ECm{\Ocal}^{\varepsilon,(\ell)}(\rho)\, .
\label{marginal_subadditivity}
\ee
The same argument clearly applies to ordinary dilution at zero error. We define the asymptotic cost and its exact and marginal variants as
\begin{align}
\EC{\Ocal}(\rho) &\coloneqq \lim_{\varepsilon\to0^+}\limsup_{n\to\infty}\frac{\EC{\Ocal}^\varepsilon(\rho^{\otimes n})}{n} = \sup_{\varepsilon\in(0,1)}\limsup_{n\to\infty}\frac{\EC{\Ocal}^\varepsilon(\rho^{\otimes n})}{n}\, , \label{asymptotic_cost_def}\\
\EC{\Ocal}^{\exact}(\rho) &\coloneqq \lim_{n\to\infty}\frac{\EC{\Ocal}^0(\rho^{\otimes n})}{n} = \inf_{n\in\mathbb{N}}\frac{\EC{\Ocal}^0(\rho^{\otimes n})}{n}\, , \label{exact_cost_def}\\
\ECm{\Ocal}(\rho) &\coloneqq \sup_{\varepsilon\in(0,1)}\inf_{n\in\mathbb{N}}\frac{\ECm{\Ocal}^{\varepsilon,(n)}(\rho)}{n}\, , \label{marginal_cost_def}
\end{align}
where we have used Fekete's lemma~\cite{Fekete1923} in~\eqref{exact_cost_def} and~\eqref{marginal_cost_def}, under the above assumption. When parallel composition is not available, we take a $\limsup_{n\to\infty}$ in both definitions. Notice that we reserve $\EC{\Ocal}^0$ for the one-shot zero error cost and $\EC{\Ocal}^{\exact}$ for its asymptotic variant. By~\eqref{marginal_vs_global},
\bb
\ECm{\Ocal}(\rho) \leq \EC{\Ocal}(\rho) \leq \EC{\Ocal}^{\exact}(\rho)\, .
\label{cost_ordering}
\ee
The reason for the $\limsup_{n\to\infty}$ in~\eqref{asymptotic_cost_def} is that $\xi_n\otimes\xi_\ell$ need not belong to $\Beps(\rho^{\otimes(n+\ell)})$ even if both protocols achieve error $\varepsilon$, and we want to prepare the desired number of copies for all sufficiently large $n$. We call $R \coloneqq (\log M)/n$ the \textit{dilution rate}. We say that a rate $R$ is \textit{achievable} if
\bb
\inf_{\Lambda_n\in\Ocal}\PD(\rho^{\otimes n},\Lambda_n(\Phi_{\lfloor 2^{n(R+\delta)}\rfloor}))\xrightarrow{n\to\infty}0,\qquad \forall\delta > 0\, .
\label{achievable_dilution_rate}
\ee
The entanglement cost~\eqref{asymptotic_cost_def} is then equivalently defined as the infimum over all achievable rates for entanglement dilution.
Thus, every rate $R < \EC{\Ocal}(\rho)$ is unachievable, and
\bb
\limsup_{n\to\infty}\inf_{\Lambda_n\in\Ocal}\PD(\rho^{\otimes n},\Lambda_n(\Phi_{\lfloor 2^{nR}\rfloor})) > 0\, .
\label{weak_converse_rate}
\ee
This property is known as the \textit{weak converse}. If we require the asymptotic error to go to $1$ instead, we say that $R$ is a \textit{strong converse} rate, and we write
\bb
\inf_{\Lambda_n\in\Ocal}\PD(\rho^{\otimes n},\Lambda_n(\Phi_{\lfloor 2^{nR}\rfloor}))\xrightarrow{n\to\infty}1\, .
\label{strong_converse_rate}
\ee
The supremum over all strong converse rates is called the \textit{strong converse entanglement cost} (under operations in $\Ocal$), and can equivalently be written using~\eqref{cost_def} as
\bb
\ECsc{\Ocal}(\rho) \coloneqq \lim_{\varepsilon\to1^-}\liminf_{n\to\infty}\frac{\EC{\Ocal}^\varepsilon(\rho^{\otimes n})}{n} = \inf_{\varepsilon\in(0,1)}\liminf_{n\to\infty}\frac{\EC{\Ocal}^\varepsilon(\rho^{\otimes n})}{n}\, .
\label{strong_converse_cost_def}
\ee
One clearly has $\ECsc{\Ocal}(\rho) \leq \EC{\Ocal}(\rho)$, and we say that the \textit{strong converse property} holds if equality is attained. In this case the cost marks a sharp transition between asymptotically reliable dilution and complete failure. Before this work, the strong converse property of the entanglement cost was known only for particular states. When the distillable entanglement equals the cost, as for pure states, it follows by composing dilution with distillation~\cite[Theorem~10]{Matsumoto2007Symmetric}. For the two-qutrit state $\omega_3$ of Ref.~\cite{LamiRegula2023} under $\NE$ and $\PPTp$ operations, it was proved in Ref.~\cite{Kondra2026VeryStrong}, settling~\cite[Conjecture~S19]{LamiRegula2023} (see also~\cite[Lemma~S20]{LamiRegula2023}). For recent results on strong converses in quantum communication see Refs.~\cite{ChengTomamichel2026Capacity,BeigiTomamichel2026BlowingUp}.

A transformation that is impossible by local operations and classical communication (LOCC) may become possible if Alice and Bob can borrow an entangled state and return it at the end of the protocol, a phenomenon known as catalysis~\cite{JonathanPlenio1999}. Let $\tau$ be the borrowed state on $C = C_AC_B$, with $C_A$ and $C_B$ of arbitrary finite dimensions. After applying their channel, the joint output and its marginals are
\bb
\omega_{SC} = \Lambda_n(\Phi_M\otimes\tau),\qquad \xi_n = \Tr_C\omega_{SC},\qquad \omega_C = \Tr_S\omega_{SC}\, .
\label{catalytic_marginals}
\ee
In \textit{correlated catalysis} we allow correlations between the output and the catalyst, whose marginal must be returned exactly even when the target is prepared with error. Thus
\bb
\ECc{\Ocal}^\varepsilon(\rho^{\otimes n}) \coloneqq \inf_{M,\,\Lambda_n,\,C,\,\tau}\left\{\log M:\PD(\xi_n,\rho^{\otimes n}) \leq \varepsilon,\quad\omega_C = \tau\right\} ,
\label{cc_approx}
\ee
where $M\in\mathbb{N}$, $\Lambda_n\in\Ocal$ and $\tau\in\Dens(C)$. At zero error the two output marginals are exactly $\rho^{\otimes n}$ and $\tau$. We define $\ECc{\Ocal}$, $\ECc{\Ocal}^{\exact}$ and $\ECcsc{\Ocal}$ as in~\eqref{asymptotic_cost_def}, \eqref{exact_cost_def} and~\eqref{strong_converse_cost_def}, respectively, with the additional subscript $c$. The dimension and the state of the catalyst may depend on $n$.

\subsection{Families of operations and corresponding costs}\label{family_ppt_operations}

Let $\mathrm{CPTP}$ denote the set of channels from $AB$ to $A'B'$. In a round of LOCC, one party applies a local instrument and communicates the outcome to the other, who applies a channel conditioned on this outcome. The choice of the acting party and of the instrument may depend on the previous outcomes. For two instruments $\mathcal{J}, \mathcal{J}'$, we follow Ref.~\cite{Chitambar2014} and write $\mathcal J\to\mathcal J'$ if $\mathcal J'$ is obtained from $\mathcal J$ by one such round and a possible coarse-graining of the outcomes. For $\mathcal J_\ell = (\mathcal J_{\ell,x})_x$, we have
\bb
\LOCC &\coloneqq \left\{\Lambda\in\mathrm{CPTP}:\ \Lambda = \lim_{\ell\to\infty}\sum_x\mathcal J_{\ell,x},\quad
(\mathrm{id})\to\mathcal J_1\to\mathcal J_2\to\cdots\right\}\, ,\\
\SEP &\coloneqq \left\{\Lambda\in\mathrm{CPTP}:\ \Lambda(X) = \sum_j(A_j\otimes B_j)X(A_j\otimes B_j)^\dagger\right\}\, ,\\
\PPT &\coloneqq \left\{\Lambda\in\mathrm{CPTP}:\ \Gamma_{\mathrm{out}}\circ\Lambda\circ\Gamma_{\mathrm{in}}\in\mathrm{CPTP}\right\}\, .
\label{eq:locc-sep-ppt}
\ee
Finite-round protocols are included by taking all subsequent rounds to be trivial. In the definition of separable operations, $A_j:A\to A'$ and $B_j:B\to B'$ are arbitrary linear maps. The third line defines the completely PPT-preserving operations of Rains~\cite{Rains1999}.

Given a family $\Ccal$ of sets of positive semidefinite operators, we write
\bb
 \Ccal_{\mathrm p}\coloneqq\{\Lambda\in\mathrm{CPTP}:\Lambda(\Ccal_{\mathrm{in}})\subseteq\Ccal_{\mathrm{out}}\}\, .
 \label{sm_preserving_operations}
\ee
For the sets of normalized states in~\eqref{ppt_states} this gives the non-entangling and PPT-preserving channels, respectively~\cite{BrandaoDatta2011,ChitambarBeyondLOCC,LamiRegula2023},
\bb
 \NE\equiv\SEP_{\mathrm p}&=\{\Lambda\in\mathrm{CPTP}:\Lambda(\SEP_{\mathrm{in}})\subseteq\SEP_{\mathrm{out}}\}\, ,\\
 \PPTp&=\{\Lambda\in\mathrm{CPTP}:\Lambda(\PPT_{\mathrm{in}})\subseteq\PPT_{\mathrm{out}}\}\, .
 \label{eq:ne-pptp}
\ee
Complete preservation requires $\Lambda\otimes\mathrm{id}_{A_0B_0}$ to preserve the same family for every bipartite reference system $A_0B_0$. For the sets of separable and PPT states, this gives precisely $\SEP$ and $\PPT$, respectively~\cite{ChitambarBeyondLOCC}. Indeed, applying the extended map to two locally prepared maximally entangled states gives the Choi state of $\Lambda$. Following Ref.~\cite[Supplementary Eqs.~(S49) and~(S52)]{LamiRegula2024DNE}, we further define
\bb
\DNE &\coloneqq \bigl\{\Lambda\in\NE:\ \Lambda^\dagger(\SEP_{\mathrm{out}})\subseteq\operatorname{cone}(\SEP_{\mathrm{in}})\bigr\}\, ,\\
\mathrm{DPPT} &\coloneqq \bigl\{\Lambda\in\PPTp:\ \Lambda^\dagger(\PPT_{\mathrm{out}})\subseteq\operatorname{cone}(\PPT_{\mathrm{in}})\bigr\}\, .
\label{dual_operations}
\ee
Thus, for dually non-entangling and dually PPT-preserving channels, pulling back a separable or PPT POVM, respectively, preserves the same property for every POVM element. Finally, consider the two hierarchies in~\eqref{R_p_hierarchy}. For $k\geq1$ let
\bb
\mathcal R_{k,\mathrm p} &\coloneqq \bigl\{\Lambda\in\mathrm{CPTP}:\ \Lambda(\mathcal R_{k,\mathrm{in}})\subseteq\mathcal R_{k,\mathrm{out}}\bigr\}\, ,\\
\mathcal R_{k,\mathrm p}^{\leq} &\coloneqq \bigl\{\Lambda\in\mathrm{CP}:\ \Lambda^\dagger(\Id)\leq\Id,\ \Lambda(\mathcal R_{k,\mathrm{in}})\subseteq\mathcal R_{k,\mathrm{out}}\bigr\}\, ,\\
\mathrm{c}\mathcal R_{k,\mathrm p} &\coloneqq \bigl\{\Lambda\in\mathrm{CPTP}:\ \Lambda\otimes\mathrm{id}_{A_0B_0}\in\mathcal R_{k,\mathrm p}\quad\forall\,A_0,B_0\bigr\}\, ,\\
\mathcal R_k^{\leq} &\coloneqq \bigl\{\Lambda\in\mathrm{CPTNI}:\ \Lambda\otimes\mathrm{id}_{A_0B_0}\in\mathcal R_{k,\mathrm p}^{\leq}\quad\forall\,A_0,B_0\bigr\}\, .
\label{eq:hierarchy-operations}
\ee
We omit $k$ for the Rains set, i.e., $\mathcal R_{\mathrm p}\equiv\mathcal R_{1,\mathrm p}$. We use the same notation for $\widetilde{\mathcal R}_q$, $q\geq0$, and write $\mathcal R_k^{\leq}$ and $\widetilde{\mathcal R}_q^{\leq}$ when complete preservation is required of a subchannel. Throughout, a dilution subchannel must succeed with probability one on the prescribed input, i.e., $\Phi_M$ in~\eqref{cost_def} and $\Phi_M\otimes\tau$ in~\eqref{cc_approx}.

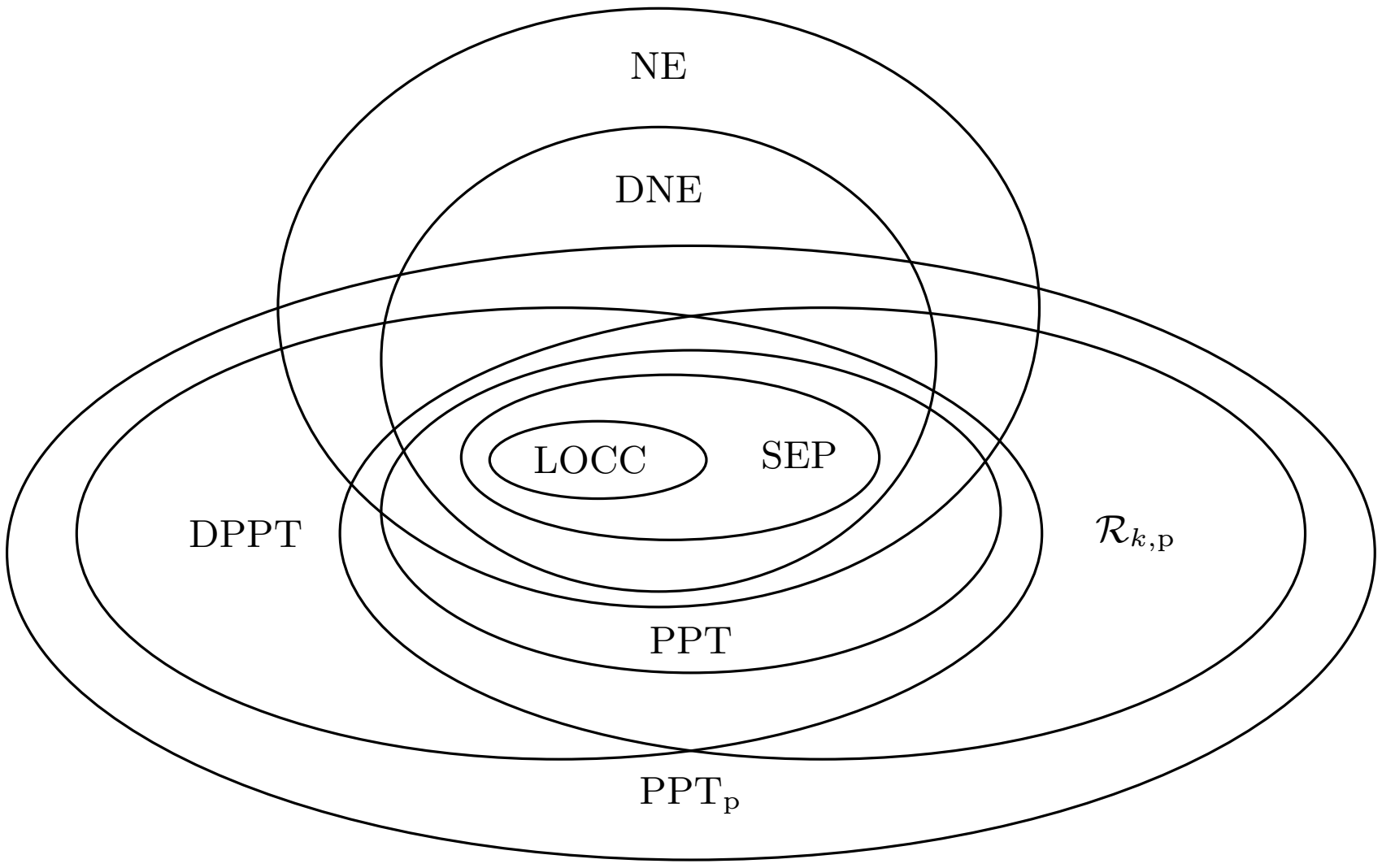
\begin{figure*}[tb]
\centering
\begin{tikzpicture}[x=1.05cm,y=1.05cm,font=\small]
  \draw[oc] \ocPPTp;
  \draw[oc] \ocR;
  \draw[oc] \ocDPPT;
  \draw[oc] \ocPPT;
  \draw[oc] \ocNE;
  \draw[oc] \ocDNE;
  \draw[oc] \ocSEP;
  \draw[oc] \ocLOCC;
  \node at (-.78,.62) {$\LOCC$};
  \node at (.84,.66) {$\SEP$};
  \node at (0,-.78) {$\PPT$};
  \node at (3.45,.05) {$\mathcal R_{k,\mathrm p}$};
  \node at (-3.45,.05) {$\mathrm{DPPT}$};
  \node at (0,-1.98) {$\PPTp$};
  \node at (-.25,2.72) {$\DNE$};
  \node at (-.25,3.68) {$\NE$};
\end{tikzpicture}
\caption{Inclusions between the classes of channels in~\eqref{eq:locc-sep-ppt}, \eqref{eq:ne-pptp}, \eqref{dual_operations} and~\eqref{eq:hierarchy-operations}.}
\label{fig:operation_classes_fig}
\end{figure*}

It is known that a channel, i.e., a trace-preserving map, completely preserves the Rains set if and only if it is a PPT operation~\cite[Theorem~12]{Regula2019}. This also generalizes to the sets $\mathcal{R}_{k}$. Indeed, any PPT operation must preserve the sets $\mathcal{R}_k$ completely, as for any feasible solution $G_i$ for $\rho$ (see Eq.~\eqref{R_p_hierarchy}), we can define a feasible solution for $(\Lambda\otimes\mathrm{id}_{A_0B_0})(\rho)$ by
\bb
G_{2j}' = \Lambda(G_{2j}),\qquad G_{2j + 1}' = (\Gamma_{\mathrm{out}}\circ\Lambda\circ\Gamma_{\mathrm{in}})(G_{2j + 1})\, .
\label{alternating_channels}
\ee
The converse follows by noting that $\mathcal R_k\cap\Dens=\PPT$.
Thus for $k\geq1$ and $q\geq0$,
\bb
\mathrm{c}\mathcal R_{k,\mathrm p}=\mathrm{c}\widetilde{\mathcal R}_{q,\mathrm p}=\PPT\, .
\label{operation_classes_lemma}
\ee
In particular, the following inclusions hold (see Fig.~\ref{fig:operation_classes_fig}).
\begin{align}
\LOCC\subseteq\SEP\subseteq\PPT\subseteq\mathcal R_{k,\mathrm p}\subseteq\PPTp\, ,\qquad
\PPT\subseteq\widetilde{\mathcal R}_{q,\mathrm p}\subseteq\PPTp\, ,\label{channel_cost_sandwich}\\
\LOCC\subseteq\SEP\subseteq\DNE\subseteq\NE\, ,\qquad
\PPT\subseteq\mathrm{DPPT}\subseteq\PPTp\, .
\label{dual_class_inclusions}
\end{align}
These relations are summarized in Figure \ref{fig:operation_classes_fig}.

For all $M >1$, using isotropic twirling, by the property of $\Phi_M$, the channel for dilution into $\rho$ can be restricted to be of the "measure-and-prepare" form
\bb
\Lambda(X)=\Tr[\Phi_M X]\,\rho+\Tr[(\Id-\Phi_M)X]\,\mu
\label{twirled_preparation}
\ee
for some state $\mu$. The conditions on $\Lambda$ can be then expressed as conditions on $\mu$, which significantly simplifies the study of the dilution task and allows to relate the costs in Sec.~\ref{sec_hierarchies} to the entanglement measures introduced above. First, observe that an $\varepsilon$-error protocol for $\rho$ is a zero error protocol for some $\omega\in\Beps(\rho)$, and vice versa. Hence~\cite[Sec.~13.6]{Gour2025}
\bb
\EC{\Ocal}^\varepsilon(\rho) = \inf_{\omega\in\Beps(\rho)} \EC{\Ocal}^0(\omega)\, .
\label{eq:cost-smoothing}
\ee For a pure input, LOCC and separable operations give rise to the same ensembles of pure states~\cite{Gheorghiu_2008}. In particular, starting from $\Phi_M$, Alice and Bob can prepare $\rho$ exactly if and only if $\SN(\rho)\leq M$~\cite{TerhalHorodecki2000,YueChitambar2019,TheurerFangGour2025}. Hence, for $\Ocal\in\{\LOCC,\SEP\}$ and all $0\leq\varepsilon<1$~\cite{BuscemiDatta2011,TheurerFangGour2025},
\bb
\EC{\Ocal}^0(\rho)=\log\SN(\rho)\, ,\qquad \EC{\Ocal}^\varepsilon(\rho)=\ESN^\varepsilon(\rho)\, .
\label{eq:sn-one-shot}
\ee
The exact cost is thus the regularized logarithm of the Schmidt number~\cite{YueChitambar2019}, whereas the vanishing error cost is the regularized entanglement of formation~\cite{Hayden2001,YamasakiKuroiwaHaydenLami2025Cost}, i.e.,
\bb
\EC{\Ocal}^{\exact}(\rho)=\lim_{n\to\infty}\frac1n\log\SN(\rho^{\otimes n})\, ,\qquad
\EC{\Ocal}(\rho)=\reg{E_F}(\rho)\, .
\label{eq:sn-asymptotic}
\ee
Thus, in the notation of~\eqref{smooth_regularization} and~\eqref{strong_converse_regularization},
\bb
\usreg{\ESN}(\rho)=\reg{E_F}(\rho)\, ,\qquad
\lsreg{E_{\rm SN}}(\rho)=\ECsc{\Ocal}(\rho)\, .
\label{eq:sn-smooth}
\ee As for PPT dilution, Wang and Wilde~\cite[Proposition~1]{WangWilde2020} showed that
\bb
\EC{\PPT}^0(\rho) = \min_{N\in\mathbb N,\,\sigma\in\Dens(AB)}\{\log N:\ -(N-1)\sigma^\Gamma\leq\rho^\Gamma\leq(N+1)\sigma^\Gamma\}\, .
\label{PPTcondition}
\ee
In particular~\cite{WangWilde2020,LamiMeleRegula2024},
\bb
\kappa(\rho)\leq 2^{\EC{\PPT}^0(\rho)} \leq \lceil\kappa(\rho)+1\rceil\, .
\label{relation_kappa_zero_error_cost}
\ee Taking logarithms and using~\eqref{eq:cost-smoothing} gives
\bb
0\leq \EC{\PPT}^{\varepsilon}(\rho)-E_\kappa^\varepsilon(\rho)\leq\log 3\,
\label{one_shot_kappa_gap}
\ee
Therefore, the PPT entanglement cost can be written as smoothed regularization of $E_\kappa$ \cite[Theorem 13.26]{Gour2025}:
\bb
\EC{\PPT}(\rho)=\usreg{E_\kappa}(\rho)\, ,\qquad
\ECsc{\PPT}(\rho)=\lsreg{E_\kappa}(\rho)\, .
\label{eq:sm-82}
\ee
At zero error, Wang and Wilde used relation \eqref{relation_kappa_zero_error_cost} to obtain a regularized expression for the cost
\bb
\EC{\PPT}^{\exact}(\rho) =\lim_{n\to\infty}\frac{E_\kappa(\rho^{\otimes n})}{n} =\inf_{n\ge1}\frac{E_\kappa(\rho^{\otimes n})}{n},
\label{all_channel_exact_costs}
\ee and since $E_\kappa$ is in general not additive, the limit in \eqref{all_channel_exact_costs} is necessary \cite{LamiMeleRegula2024, wang2024errata}. The two hierarchies introduced in~\cite{LamiMeleRegula2024}  approximate this rate with a uniform error exponentially small in their level. Specifically, for all $p\ge1$ and $d_*\ge2$, by ~\cite[Theorem~1]{LamiMeleRegula2024}: 
\bb
E_{\chi,p}(\rho)\le \EC{\PPT}^{\exact}(\rho)\le E_{\kappa,p}(\rho) \le E_{\chi,p}(\rho)-\log\!\left[1-\left(1-\frac{2}{d_*}\right)^p\right].\label{computable_entanglement_cost_relation}
\ee
The last inequality is the key relation that allowed them to prove efficient computability of $\EC{\PPT}^{\exact}(\rho) = \lim_{p \to \infty} E_{\chi,p}(\rho)$. Moreover, while Brinster \textit{et al.}\cite{Brinster2026} showed that no fixed finite level $p$ suffices for all states across all dimensions, recent work~\cite{MeleSenLami2026SingleLetter} (see also \cite{song2026secondlevelterminationpptentanglementcost}) showed that for fixed dimension the hierarchy stops and attains the exact cost, namely
\bb
p_*\coloneqq\left\lfloor\frac{d_A d_B}{2}\right\rfloor,\qquad \EC{\PPT}^{\exact}(\rho)=E_{\chi,p_*}(\rho)\, .
\label{eq:finite-depth-exact-cost}
\ee For $\Ccal\in\{\SEP,\PPT\}$ let $\Ocal\equiv\Ccal_{\mathrm p}$. In this case the zero error cost is given by the standard robustness in~\eqref{standard_robustness}~\cite{BrandaoDatta2011,LamiRegula2023},
\bb
\EC{\Ocal}^0(\rho) =\log\left\lceil 1+R_s^{\Ccal}(\rho)\right\rceil\, .
\label{robust_integer}
\ee
Using \eqref{twirled_preparation} and imposing the conditions that $\mu$ and $(\rho+(M-1)\mu)/M$ both belong to $\Ccal$, e.g., for $\PPTp$ we immediately obtain:
\bb
\EC{\PPTp}^0(\rho) =\min_{M\in\mathbb N,\,\mu\in\Dens(AB)}\{\log M:\ \mu^\Gamma\geq0,\ \rho^\Gamma+(M-1)\mu^\Gamma\geq0\}\, .
\label{pptp_exact_rank}
\ee
Applying~\eqref{robust_integer} to tensor powers and using~\eqref{eq:cost-smoothing} gives~\cite{LamiRegula2023}
\bb
 \EC{\Ccal_{\mathrm p}}^{\exact}(\rho)&=\lim_{n \to \infty} \frac{E_s^{\Ccal}(\rho^{\otimes n})}{n} =\inf_{n \in \mathbb{N}} \frac{E_s^{\Ccal}(\rho^{\otimes n})}{n},
 \label{eq:robust-costs} 
\ee
and similarly, the same comparison gives
\bb
  \EC{\Ccal_{\mathrm p}}(\rho)=\usreg{(E_s^{\Ccal})}(\rho), \qquad \ECsc{\Ccal_{\mathrm p}}(\rho)=(\widetilde E_s^{\Ccal})^{\infty,\bullet}(\rho)\, .
 \label{eq:ne-smooth}
\ee  Moving to correlated catalysis, Ref.~\cite{GanardiKondraStreltsov2024} related correlated catalytic transformations to marginal asymptotic transformations under LOCC. More recently, Ref.~\cite{AoPhilipStreltsov2026Equivalence} established this equivalence for general resource theories satisfying a set of axioms, extending the result to $\SEP$ and $\PPT$, and obtaining~\cite[Cor.~2]{AoPhilipStreltsov2026Equivalence}\footnote{\hsize=\textwidth\relax
\parbox[t]{\dimexpr\textwidth-2em\relax}{%
The PPT-preserving operations in Ref.~\cite[Table~1]{AoPhilipStreltsov2026Equivalence} are Rains' completely PPT-preserving operations~\cite{Rains2001SDP}, denoted here by $\PPT$. Tensor-product closure, assumed before (A1)--(A5), ensures that $\Lambda\otimes\mathrm{id}$ is free whenever $\Lambda$ is free, allowing the catalyst in their construction to be reused while retaining earlier outputs. This property fails for $\PPTp$~\cite[Sec.~3.1]{Regula2019}; as noted by the authors there, the notational clash between $\PPT$ and $\PPTp$ is quite common in the literature.}}\bb
\ECc{\Ocal}(\rho)=\ECm{\Ocal}(\rho).
\ee For PPT operations, they also showed that $\reg{D}(\rho\Vert\mathcal R_k)$ is monotone under correlated catalysis at every finite level $k\geq1$~\cite[Theorem~1]{AoPhilipStreltsov2026}. At zero error, Ref.~\cite{Ganardi2026Exact} showed that correlated catalysis can strictly lower the asymptotic cost for PPT and LOCC operations, and for the reverse task of entanglement distillation, Ref.~\cite{MasajadaPhilipStreltsov2026} showed that it removes the strong converse for LOCC distillation.

\subsection{Strong typicality and the binomial distribution}\label{app:typicality}

In this subsection we fix the notation for typicality and binomial distributions, which will be used extensively in Section \ref{sec:broadcast-smoothing}. Let $\mathbf q$ be a fixed probability vector on a finite alphabet $\mathcal X$. For a string $\mathbf i\in\mathcal X^n$ and $x\in\mathcal X$, let $\mu_x(\mathbf i)$ be the number of occurrences of $x$ in $\mathbf i$. The empirical distribution, or \textit{type}, of $\mathbf i$ is defined as
\bb
 t(\mathbf i)\coloneqq\frac{\mu(\mathbf i)}{n}\, ,
 \label{eq:empirical-type}
\ee
where $\mu(\mathbf i)\coloneqq(\mu_x(\mathbf i))_{x\in\mathcal X}$ is the occupation vector. We define the (strongly) $\delta$-typical set by
\bb
 \mathcal T_n^\delta\coloneqq\{\mathbf i\in(\supp\mathbf q)^n:\|t(\mathbf i)-\mathbf q\|_\infty\le\delta\}.
 \label{eq:typical_space}
\ee
For a real random variable $X$ of finite variance, Chebyshev's inequality gives
\bbb
 \mathbb P[|X-\mathbb E[X]|\ge u]\le\frac{\operatorname{Var}(X)}{u^2},\qquad u>0.
\eee
If $\mathbf i$ is an independent and identically distributed (i.i.d.) sample from $\mathbf{q}^{\otimes n}$, each occupation number $\mu_x (\mathbf{i})$ is a random variable with mean $nq_x$ and variance $nq_x(1-q_x)$. Applying the union bound and Chebyshev's inequality gives, for every $\delta>0$,
\bb
 \mathbb P[\mathbf i\notin\mathcal T_n^\delta]
 \le\sum_{x\in\mathcal X}\mathbb P\left[\left|\frac{\mu_x}{n}-q_x\right|>\delta\right]
 \le\frac{b^2(\mathbf q)}{n\delta^2},\qquad b^2(\mathbf q)\coloneqq\sum_{x\in\mathcal X}q_x(1-q_x).
 \label{eq:typ_cheb}
\ee
Writing $H(\mathbf q)=-\sum_{x\in\mathcal X}q_x\log q_x$ for the Shannon entropy, for every typical string $\mathbf i\in\mathcal T_n^\delta$ we have the following well-known inequality (see, e.g., Ref.~\cite{coverELEMENTSINFORMATIONTHEORY}):
\bb
 \big|\log\mathbb P(\mathbf i)+nH(\mathbf q)\big|
 &=\Big|\sum_{x:q_x>0}(\mu_x-nq_x)\big(\log q_x+H(\mathbf q)\big)\Big|\le nc\delta,\\
 c&\coloneqq\sum_{x:q_x>0}|\log q_x+H(\mathbf q)|,
 \label{eq:typical-information}
\ee which immediately gives the pair of bounds:
\bb
 \mathbb P[\mathcal T_n^\delta]\,2^{n(H(\mathbf q)-c\delta)}
 \le |\mathcal T_n^\delta|\le 2^{n(H(\mathbf q)+c\delta)}.
 \label{eq:typical_size}
\ee

Suppose now that $\mathbf q=(1-q,q)$ on $\{0,1\}$, with $q\in(0,1)$. Then the number of ones under $\mathbf q^{\otimes n}$ is binomially distributed, and a binary word $\mathbf x$ with $|\mathbf x|=k$ ones has occupation vector $\mu(\mathbf x)=(n-k,k)$. The binomial probability of this occupation is denoted as
\bb
 \beta_{n,k}(q)=\binom nk(1-q)^{n-k}q^k.
 \label{eq:binomial-probability}
\ee
A word $\mathbf x$ is strongly $\delta$-typical if $ \left|\frac{k}{n}-q\right|\le\delta$, and if $K$ denotes the number of ones in a word randomly drawn from $\mathbf q^{\otimes n}$, we have~\cite[Eq.~(2.1)]{Hoeffding1963},
\bb
 \mathbb P_{\mathbf q^{\otimes n}}\left[\frac Kn\ge t\right]\le2^{-nd_2(t\Vert q)},\qquad t\in(q,1).
 \label{eq:binary-occupation-tail}
\ee
This is a one-sided strengthening of Hoeffding's inequality~\cite[Eq.~(2.3)]{Hoeffding1963}
\bb
 \mathbb P_{\mathbf q^{\otimes n}}\left[\left|\frac Kn-q\right|>\delta\right]\le 2e^{-2n\delta^2}.
 \label{eq:hoeffding}
\ee
Finally, for every $t\in(0,1/2)$, the number of binary words with at most $nt$ ones satisfies
\bb
 \sum_{k: k \le nt}\binom nk\le 2^{n\hb(t)}.
 \label{eq:binary-occupation-count}
\ee
The probability of retaining a word under the cutoff $k\le nt$ is
\bb
 w_n=\sum_{k\le nt}\beta_{n,k}(q).
 \label{eq:retained-weight}
\ee
For $q<t$, the one-sided bound~\eqref{eq:binary-occupation-tail} gives $w_n\ge1-2^{-nd_2(t\Vert q)}$. Conditioned on retention, each word $\mathbf x$ with $|\mathbf x|=k\le nt$ has probability $a_{\mathbf x}^2$, where
\bb
 a_{\mathbf x}\coloneqq\sqrt{\frac{(1-q)^{n-k}q^k}{w_n}}=\sqrt{\frac{\beta_{n,k}(q)}{w_n\binom nk}}.
 \label{eq:binary-amplitude}
\ee
\section{Broadcast regularization of entanglement measures}\label{app_qaep}

\subsection{Broadcast extensions}\label{sec_broadcast_extension}
Broadcast regularization was introduced in Ref.~\cite{Piani2009} to study the ``quantumness'' of correlations in a state. A broadcast extension can be thought of as a generalization of the tensor product state $\rho^{\otimes m}$ in which correlations are allowed among the $m$ pairs. As in the main text, we take the extension to be permutation invariant (PI); let $U_\pi$ be the unitary operator that permutes the $AB$ pairs according to $\pi\in\mathfrak{S}_m$, where $\mathfrak{S}_m$ is the symmetric group, and define the symmetrizer channel\bb
\mathcal{S}_m(X) \coloneqq \frac1{m!}\sum_{\pi\in\mathfrak{S}_m}U_\pi X U_\pi^\dagger.
\ee Then, the set of \textit{$m$-pair broadcast extensions} of $\rho$ is the subset of $\mathcal{D}(A^mB^m)$ defined by:
\bb
\Bc_m(\rho) \coloneqq \{\Omega\in\Dens(A^mB^m):\mathcal{S}_m(\Omega) = \Omega,\quad\Omega_{A_1B_1} = \rho\}\, .
\label{broadcast_extensions}
\ee
For example, if $\rho = \sum_x p_x\rho_x$, then both $\rho^{\otimes m}$ and $\sum_xp_x\rho_x^{\otimes m}$ belong to this set. The second state is sometimes known as a \textit{de Finetti} state, and the same $x$ is chosen on every pair. More in general, $m$-pair broadcast extensions can be highly entangled across the $A$'s and $B$'s systems, but the marginal condition imposes the constraint\bb
\supp \Omega \subseteq \mathrm{supp} P_m. 
\ee
In particular, for a pure state $\psi$ the only valid broadcast extension is $\psi^{\otimes m}$.

Given a tensor-subadditive LOCC monotone $E$, we define its \textit{broadcast regularization} as
\bb
E^{(m)}(\rho) \coloneqq \frac1m\inf_{\Omega\in\Bc_m(\rho)}E(\Omega),\qquad \breg{E}(\rho) \coloneqq \lim_{m\to\infty}E^{(m)}(\rho),
\label{broadcast_regularization}
\ee whenever the limit exists. The set $\Bc_m(\rho)$ is compact, so the infimum over $\Omega$ is a minimum whenever $E$ is l.s.c., which is the case for all the entanglement measures considered in Section \ref{sec_notation} (e.g., $\ESN$, $E_F$, $E_s^{\SEP}$, $E_s^{\PPT}$, $E_{\chi,p}$ and $E_{\kappa,q}$). Moreover, by LOCC monotonicity, permutation invariance in $\Bc_m$ can be imposed for free as the minimum is always achieved by a PI broadcast extension (via $\mathcal{S}_m$-twirling, implementable with shared randomness). This is why we are restricting to 

For a family of sets $(\Mcal_n)_n$ we also write
\bb
\Dmax^{(m)}(\rho\Vert\Mcal)\coloneqq\frac1m\inf_{\Omega\in\Bc_m(\rho)}\Dmax(\Omega\Vert\Mcal_m)\, ,\qquad
\breg{\Dmax}(\rho\Vert\Mcal)\coloneqq\lim_{m\to\infty}\Dmax^{(m)}(\rho\Vert\Mcal)
\label{eq:dmax-broadcast}
\ee
whenever the limit exists, and likewise for $D$. Here and below $\cl$ acts on the first argument. For the mutual information, similar properties were obtained in Ref.~\cite[Theorem~2]{Piani2009}.

\begin{lemma}\label{basic_prop}
Let $E$ be nonnegative, finite, tensor subadditive and monotone under LOCC or PPT channels. Then the following hold.
\begin{enumerate}[label=\textup{(\roman*)},ref=\textup{(\roman*)},leftmargin=*,itemsep=1pt]
\item \label{it_existance} $\breg{E}$ is well defined and non-negative, $\breg{E}(\rho) = \inf_{m\geq1}E^{(m)}(\rho)$.
\item\label{it_mono} $\breg{E}$ is monotone under the same operations as $E$.
\item\label{it_bounds} $\breg{E}\le \reg{E}\le E$. On pure states the first inequality is an equality.
\item\label{it_add} $\breg{E}$ is tensor subadditive and weakly additive, i.e.,
\bb
\breg{E}(\rho\otimes\sigma)\le \breg{E}(\rho)+\breg{E}(\sigma),\qquad \breg{E}(\rho^{\otimes\ell})=\ell \breg{E}(\rho).\label{additivity_broadcast}
\ee
\item\label{it_zero} If $E$ vanishes on separable states, then so does $\breg{E}$. The same statement holds for PPT states.
\item\label{it_lower} If $E_1 \leq E_2$, then $\breg{E_1} \leq \breg{E_2}$. In particular, if $E\ge R$ and $E$ is faithful on PPT states, $\breg{E}$ is also faithful on PPT states.
\item\label{it_normalized} If $E(\Phi_M)=\log M$ for all $M$, then $\breg{E}(\Phi_M)=\log M$.
\item\label{it_commute} $(\reg{E})^{\infb}=\breg{E}$.
\item\label{it_SDP} Suppose that $E$ is an SDP quantity involving a minimization over a fixed number of operator variables and constraints affine in the input state, the operator variables, their partial transposes and their traces. Then, for fixed local dimensions, $E^{(m)}$ admits an SDP of size $\mathrm{poly}(m)$.
\end{enumerate}
\end{lemma}
\begin{proof}
For~\ref{it_existance}, tensoring two broadcast extensions of lengths $m$ and $\ell$ and symmetrizing gives an $(m+\ell)$-pair broadcast extension whose value of $E$ is at most the sum of the two values. Hence $mE^{(m)}(\rho)$ is subadditive and the claim follows from Fekete's lemma. 

For~\ref{it_mono}, apply the same channel independently to every pair of an $m$-pair broadcast extension. The result is an $m$-pair broadcast extension of the channel output, and $E$ is by assumption monotone under that channel.

For~\ref{it_bounds}, standard regularization corresponds to taking the product extension $\rho^{\otimes m}$, which for pure states is the only allowed one.

For~\ref{it_add}, grouping two independent $m$-pair broadcast extensions position by position gives $E^{(m)}(\rho\otimes\sigma)\le E^{(m)}(\rho)+E^{(m)}(\sigma)$. Taking the limit $m \to \infty$ proves subadditivity, which also shows one side of weak additivity. For the other side, note that for all $\ell$, each of the $m\ell$ pairs of an $m$-pair broadcast extension of $\rho^{\otimes\ell}$ has marginal $\rho$. Symmetrizing gives an $m\ell$-pair broadcast extension of $\rho$ and can only decrease $E$. This gives $E^{(m)}(\rho^{\otimes\ell})\ge\ell E^{(m\ell)}(\rho)$, and taking $m\to\infty$ proves the claim. 

For~\ref{it_zero}, both $\mathrm{SEP}$ and $\mathrm{PPT}$ are closed under tensor product, so we can take the product extension.

For~\ref{it_lower}, taking the infimum preserves pointwise inequalities. Moreover, by strong superadditivity of the regularized Rains bound~\cite[Lemma~1]{AoPhilipStreltsov2026}, for every $\Omega\in\Bc_m(\rho)$,
\bbb
 E(\Omega)\geq R(\Omega)\geq\reg{R}(\Omega)\geq m\reg{R}(\rho).
\eee
Hence $\breg{E}\geq\reg{R}$, which is strictly positive on every NPT state~\cite[Theorem~25]{FangFawziFawziAEP}.

For~\ref{it_normalized}, use~\ref{it_bounds} since $\Phi_M^{\otimes\ell}$ is maximally entangled of Schmidt rank $M^\ell$.

For~\ref{it_commute}, $\reg{E}\le E$ gives one direction. For the reverse, symmetrize $\ell$ independent copies of any $m$-pair broadcast extension $\Omega$ over all $m\ell$ pairs. Monotonicity under this symmetrization gives
\bb
\breg{E}(\rho)\le\frac{E(\Omega^{\otimes\ell})}{m\ell} \xrightarrow[\ell\to\infty]{}\frac{\reg{E}(\Omega)}{m}.\label{eq:sm-118}
\ee
Take the infimum over the extension and its length.

For~\ref{it_SDP}, include $\Omega\in\Bc_m(\rho)$ among the variables of the corresponding SDP. Since partial transposition commutes with simultaneous permutations of the pairs, we can symmetrize all auxiliary variables without affecting feasibility or the objective value. Moreover, the marginal constraint in $\Bc_m(\rho)$ is a linear constraint with PI coefficients, and positivity reduces to polynomially many semidefinite constraints of polynomial size~\cite{BerghParentin2026}.
\end{proof}
Part~\ref{it_SDP} applies to $E_s^{\PPT}$, $E_{\chi,p}$, $E_{\kappa,q}$, $\Dmax(\cdot\Vert\mathcal R_k)$ and $\Dmax(\cdot\Vert\widetilde{\mathcal R}_k)$ for fixed $p,q,k$, thus covering in particular $E_N$, $E_\kappa$ and $R_{\max}$; all these quantities can be efficiently computed in practice using Schur-Weyl duality, via the \texttt{permqit} package developed in \cite{BerghParentin2026}. This provides efficiently computable upper bounds to the corresponding broadcast-regularized quantity.

The $E$ quantities considered in Section \ref{notation_sec} can fail to be convex. For instance, consider the state
\bb
\rho_t = (1 - t)\proj{00} + t\Phi_2,\qquad 0 < t < 1\, .
\label{nonconvex_qubit_example}
\ee
In the product basis $|\rho_t^\Gamma|$ is diagonal, so it is feasible for $\kappa$ with trace $1 + t$. Conversely $2\Phi_2$ is a feasible max-Rains witness and its expectation in $\rho_t$ is $1 + t$. Consequently for any of these measures $E$
\bb
E(\rho_t) = \log(1 + t) > t = (1 - t)E(\proj{00}) + tE(\Phi_2).
\label{lack_convexity}
\ee The next Theorem shows that broadcast regularizing them makes the measures convex, and its proof is based on an adaptation of Vidal's asymptotic mixing procedure~\cite[Eqs.~(21)--(23)]{Vidal2002} to obtain an arbitrary mixture exactly.

\begin{theorem}\label{convexity_thm}
If $E$ is finite, nonnegative, tensor subadditive and LOCC monotone, then its broadcast regularization is convex, i.e., for all states $\rho,\sigma$ and all $t\in[0,1]$,
\bb
\breg{E}\bigl(t\rho+(1-t)\sigma\bigr)\le t\,\breg{E}(\rho)+(1-t)\,\breg{E}(\sigma)\, .
\ee
\end{theorem}
\begin{proof}
Fix two states $\rho,\sigma$, a mixing probability $0<t<1$ and $\varepsilon>0$. Up to repeating each extension and symmetrizing, we can find a common $m \in \mathbb{N}$ and $m$-pair broadcast extensions such that
\bb
\alpha\in\Bc_m(\rho),\qquad \beta\in\Bc_m(\sigma),\qquad \frac{E(\alpha)}m\le \breg{E}(\rho)+\varepsilon,\qquad \frac{E(\beta)}m\le \breg{E}(\sigma)+\varepsilon.\label{eq:sm-119}
\ee For any $\ell\ge1$, consider $k =\lfloor\ell t\rfloor$ and construct the mixture
\bb
\Xi=\alpha^{\otimes(k+1)}\otimes\beta^{\otimes(\ell-k)}.\label{eq:sm-120}
\ee
Let $u=\ell t-k \in [0,1)$ and, starting from $\Xi$, use shared randomness to discard one $\alpha$ block with probability $1-u$, or one $\beta$ block with probability $u$, and then permute the $m\ell$ remaining pairs uniformly. This trick (which is implementable by LOCC) allows to correct the marginals of \eqref{eq:sm-120} in the cases where $u \neq 0$, giving output marginal
\bb
(1-u)\frac{k\rho+(\ell-k)\sigma}{\ell} +u\frac{(k+1)\rho+(\ell-k-1)\sigma}{\ell} =t\rho+(1-t)\sigma.\label{eq:sm-121}
\ee
Writing $\Omega$ for the resulting $m\ell$-pair broadcast extension, LOCC monotonicity and tensor subadditivity give
\bb
\breg{E}\bigl(t\rho+(1-t)\sigma\bigr) \le \frac{E(\Omega)}{m\ell} \le \frac{(k+1)E(\alpha)+(\ell-k)E(\beta)}{m\ell}.\label{eq:sm-122}
\ee
First take $\ell\to\infty$ at fixed $m$, then $\varepsilon\to0$. This proves convexity even when the measure itself fails to be convex, as in~\eqref{lack_convexity}.
\end{proof}

Under the assumptions of Theorem~\ref{convexity_thm}, for every full-rank state $\tau$,
\bb
(\cl\breg{E})(\rho)=\lim_{t\to0^+}\breg{E}\big((1-t)\rho+t\tau\big)\, , \qquad \forall \tau > 0.
\label{eq:lsc-radial}
\ee
Indeed, the epigraph of $\cl\breg{E}$ is the closure of the epigraph of $\breg{E}$ and is therefore convex. Since a finite convex function is continuous in the relative interior of its domain, the two functions coincide on full-rank states. Convexity of $\cl\breg{E}$ along the segment bounds the $\limsup$ from above by $(\cl\breg{E})(\rho)$, and lower semicontinuity bounds the $\liminf$ from below by the same value.

The next corollary proves a local continuity bound that shows that indeed $\breg{E}$ is continuous in the relative interior of each face of the state space.
\begin{corollary}\label{face_continuity_prop}
Let $E$ be finite, nonnegative, tensor subadditive, LOCC monotone and normalized, so $\breg{E}(\rho)\le \log d_*$, and let $\rho,\sigma$ have the same support. Then, letting $\varepsilon=\|\rho-\sigma\|_\infty$ and $\lambda=\min\{\lmin(\rho),\lmin(\sigma)\}$, we have the bound
\bb
\left|\breg{E}(\rho)-\breg{E}(\sigma)\right| &\le \frac{\varepsilon}{\lambda+\varepsilon}\log d_*.
\label{face_continuity}
\ee
Moreover, for every $n\ge1$ and every $\delta\in(0,1)$,
\bb
\breg{E}(\rho)&\le\frac{1}{n} \eval{E^\delta}_{P_n}(\rho^{\otimes n})+\frac{\delta}{\lmin(\rho)+\delta}\log d_*,\\
\inf_{\sigma\in\Ball{\delta}(\rho)}\breg{E}(\sigma)&\le\frac{1}{n} E^\delta(\rho^{\otimes n}).
\label{eq:broadcast-symmetrisation}
\ee
\end{corollary}
\begin{proof}
Suppose first that $\supp\sigma\le P=\supp\rho$. Put $\lambda=\lmin(\rho)$ and $\varepsilon=\|\rho-\sigma\|_\infty$. We can assume that $\varepsilon>0$, otherwise there is nothing to prove. Then
\bb
\sigma\le\rho+\varepsilon P\leq \left(1+\frac{\varepsilon}{\lambda}\right)\rho.
\ee
Therefore, defining the state $\tau\equiv\frac{(\lambda+\varepsilon)\rho-\lambda\sigma}{\varepsilon}$, we can decompose $\rho$ as the convex combination\bb
\rho=\frac{\lambda}{\lambda+\varepsilon}\sigma+\frac{\varepsilon}{\lambda+\varepsilon}\tau,
\ee so applying Theorem \ref{convexity_thm} gives
\bb
\breg{E}(\rho)-\breg{E}(\sigma) &\le\frac{\varepsilon}{\lambda+\varepsilon}\left(\breg{E}(\tau)-\breg{E}(\sigma)\right) \le\frac{\varepsilon}{\lambda+\varepsilon}\log d_*.\label{eq:sm-125}
\ee
Since the supports coincide, we can exchange the role of $\rho$ and $\sigma$ and obtain~\eqref{face_continuity}.

To prove \eqref{eq:broadcast-symmetrisation}, take $\xi_n\in\Ball{\delta}(\rho^{\otimes n})$ and apply $\mathcal S_n$, so that the output state is a $n$-pair broadcast extension of some common marginal state $\sigma$, which by data processing under partial trace satisfies $\sigma \in \Ball{\delta}(\rho)$. Thus
\bb
\inf_{\omega\in\Ball{\delta}(\rho)}\breg{E}(\omega)\le \breg{E}(\sigma)\le\frac{E(\mathcal S_n(\xi_n))}{n}\le\frac{E(\xi_n)}{n}.
\label{eq:broadcast-common-marginal}
\ee
If, in addition, $\xi_n=P_n\xi_nP_n$, then $\sigma=P\sigma P$ and $\varepsilon\le T(\rho,\sigma)\le\delta$, so we can also apply~\eqref{eq:sm-125}. Taking the infimum over $\xi_n$ concludes the proof.
\end{proof}
Note that this is a weak continuity bound, as it depends on the condition $\supp \rho = \supp \sigma$ and this assumption cannot be dropped. Indeed, consider the pure state
\bbb
 \ket{\psi_t}\coloneqq\sqrt{1-t}\ket{00}+\sqrt{t}\ket{11}\, ,
 \qquad t\in[0,1).
\eee
Since the only broadcast extension of a pure state is its tensor power, $\breg{E_{\rm SN}}(\psi_t)=E_{\rm SN}(\psi_t)=1$ for every $t>0$, whereas $\breg{E_{\rm SN}}(\psi_0)=0$, although $\|\psi_t-\psi_0\|_\infty=\sqrt{t}\to0$. A conceptually more interesting case is also considered in Example \ref{ex:pure-max-broadcast}.

\subsection{Broadcast regularization of relative entropies}\label{sec:relative-entropy-broadcast}
A central theme of this work is that broadcast regularization~\eqref{broadcast_regularization} and smoothed regularization~\eqref{smooth_regularization} of an entanglement measure can give the same asymptotic value.
In Fig.~\ref{fig:smoothing-broadcast} we compare the two optimizations, which are very different in nature. On the left we vary the joint state in a ball around $\rho^{\otimes n}$, while on the right every one-pair marginal is fixed to be exactly $\rho$ and we leave all correlations among the pairs unrestricted.

We first consider the broadcast regularization of the relative entropy of resource, defined in terms of the Umegaki relative entropy. Our original motivation was to look for tighter upper bounds on distillable entanglement. Indeed, by strong superadditivity,
\bb
 E_{D,\LOCC}(\Omega)\geq m E_{D,\LOCC}(\rho)\qquad\forall\,\Omega\in\Bc_m(\rho)\, .
 \label{eq:distillable-broadcast}
\ee
Since $E_{D,\LOCC}$ is upper bounded by the Rains bound~\cite{Rains2001SDP}, we obtain
\bb
 E_{D,\LOCC}(\rho)\leq\breg{R}(\rho)\leq \reg{R}(\rho)\, .
 \label{eq:distillable_entanglement_bounds}
\ee

A strict second inequality in~\eqref{eq:distillable_entanglement_bounds} would therefore improve on the regularized Rains bound $\reg{R}$, among the tightest known bounds on distillable entanglement. Unfortunately, the results of Ref.~\cite{MSR2026,AoPhilipStreltsov2026} rule out such an improvement for all the sets $\Mcal\in\{\SEP,\PPT,\mathcal R_k,\widetilde{\mathcal R}_k\}$, $k\geq1$, considered here.

\begin{figure}[tb]
\centering
\begin{tikzpicture}[x=1cm,y=1cm,font=\small]
 \definecolor{smoothblue}{RGB}{14,105,145}
 \definecolor{broadcastorange}{RGB}{172,78,25}
 \definecolor{ink}{RGB}{23,52,75}
 \draw[draw=smoothblue,fill=smoothblue!9,line width=1pt] (0,0) circle[radius=1.57];
 \draw[smoothblue,->,line width=.8pt] (0,0)--(40:1.55);
 \node[smoothblue] at (.54,.72) {$\varepsilon$};
 \fill[ink] (0,0) circle[radius=2pt];
 \node[ink,anchor=east] at (-.07,0) {$\rho^{\otimes n}$};
 \fill[smoothblue] (.55,-.54) circle[radius=2pt];
 \node[smoothblue,anchor=west] at (.59,-.54) {$\xi_n$};
 \draw[smoothblue!65,thin] (13:1.57)--(1.82,.66)--(2.05,.66);
 \node[anchor=west,smoothblue] at (2.05,.66) {$\Beps(\rho^{\otimes n})$};
 \node[smoothblue] at (0,-1.96) {$\PD(\xi_n,\rho^{\otimes n})\le\varepsilon$};
 \draw[draw=broadcastorange,dashed,rounded corners=5pt,fill=orange!9,line width=.9pt]
    (4.28,-.48) rectangle (10.70,1.48);
 \node[broadcastorange] at (7.49,1.10) {$\Omega_{A_1B_1\cdots A_nB_n}$};
 \foreach \pos/\i in {5.26/1,6.99/2,9.69/n}{
   \node[draw=broadcastorange!55,fill=white,rounded corners=3pt,minimum width=1.32cm,
         minimum height=.66cm,text=ink] at (\pos,.22) {$A_{\i}B_{\i}$};
   \draw[->,broadcastorange,line width=.65pt] (\pos,-.13)--(\pos,-1.01);
   \node[broadcastorange] at (\pos,-1.23) {$\rho$};
 }
 \draw[broadcastorange] (5.92,.22) .. controls (6.08,.44) and (6.17,0) .. (6.33,.22);
 \node[broadcastorange] at (8.31,.22) {$\cdots$};
 \node[broadcastorange] at (7.49,-1.96) {$\Omega_{A_iB_i}=\rho\quad (1\le i\le n)$};
\end{tikzpicture}
\caption{Comparison between smoothing on $n$ pairs (left) and $n$-pair broadcast extensions (right).}
\label{fig:smoothing-broadcast}
\end{figure}
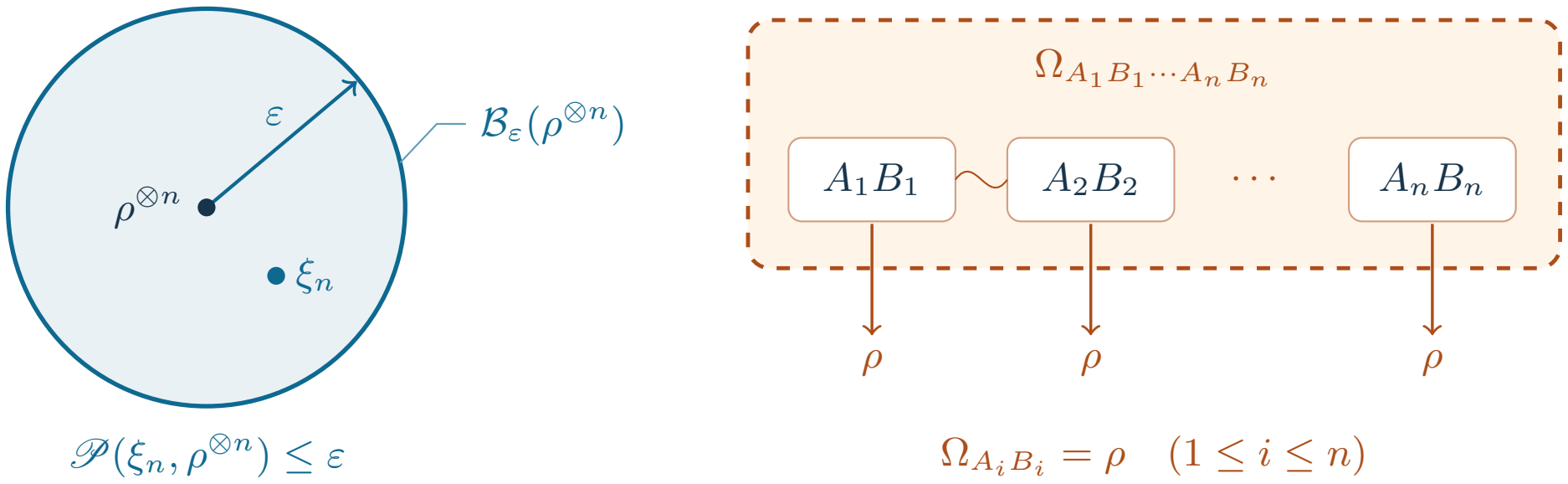
\begin{theorem}\label{msr_thm}\label{re_no_help_cor}\label{prop:relative-entropy-smoothing}
Let $\Mcal\in\{\SEP,\PPT,\mathcal R_k,\widetilde{\mathcal R}_k\}$, $k\geq1$. For every bipartite state $\rho$,
\bb
 \reg{D}(\rho\Vert\Mcal)=\breg{D}(\rho\Vert\Mcal)=\usreg{D}(\rho\Vert\Mcal)\, .
 \label{reg_broadcast_requivalence}
\ee
Moreover, for every fixed $\varepsilon\in(0,1)$,
\bb
 \lim_{n\to\infty}\frac1nD^\varepsilon(\rho^{\otimes n}\Vert\Mcal_n)
 =(1-\varepsilon^2)\reg{D}(\rho\Vert\Mcal)
 \qquad\Longrightarrow\qquad \lsreg{D}(\rho\Vert\Mcal)=0\, .
 \label{eq:relative-entropy-fixed}
\ee
\end{theorem}
\begin{proof}
Fix $m\geq1$ and $\Omega\in\Bc_m(\rho)$. For $\Mcal\in\{\SEP,\PPT\}$, the sets $\Mcal_n$ satisfy the Brand\~ao--Plenio axioms~\cite{BrandaoPlenio2010}. Applying Ref.~\cite[Proposition~5.1]{MSR2026} to $\Omega^{\otimes\ell}$, whose $m\ell$ one-pair marginals are all equal to $\rho$, and letting $\ell\to\infty$, we obtain by tensor closure
\bb
 \reg{D}(\rho\Vert\Mcal)\leq\frac1m\reg{D}(\Omega\Vert\Mcal)\leq\frac1m D(\Omega\Vert\Mcal_m)\, .
 \label{msr_lower_bound_broadcast}
\ee
For $\mathcal R_k$, which contains subnormalized operators, we can instead use strong superadditivity of the corresponding regularized relative entropy~\cite[Lemma~1]{AoPhilipStreltsov2026}, obtaining
\bb
 D(\Omega\Vert\mathcal R_{k,m})\geq\reg{D}(\Omega\Vert\mathcal R_k)
 \geq\sum_{i=1}^m\reg{D}(\Omega_{A_iB_i}\Vert\mathcal R_k)
 =m\reg{D}(\rho\Vert\mathcal R_k)\, .
 \label{rains_lower_bound_broadcast}
\ee
Taking the infimum over $\Omega$ and $m$ gives $\breg{D}(\rho\Vert\Mcal)\geq\reg{D}(\rho\Vert\Mcal)$ in these cases. The reverse inequality follows by Lemma~\ref{basic_prop}~\ref{it_bounds}. Finally, for $\widetilde{\mathcal R}_k$, the equality follows from $\PPT\subseteq\widetilde{\mathcal R}_k\subseteq\mathcal R_j$ for every $j\geq1$ and~\eqref{r_depth_limit}, concluding the proof of the first equality in~\eqref{reg_broadcast_requivalence}.

We now turn to the second equality, for which we rely on the connection with hypothesis testing. Suppose $\reg{D}(\rho\Vert\Mcal)>0$ and fix $0<r<\reg{D}(\rho\Vert\Mcal)$. By the achievability part of the GQSL~\cite{HayashiYamasakiStein,Lami2025Stein} (for $\SEP$ and $\PPT$) and by Ref.~\cite[Theorem~32]{FangFawziFawziAEP} (for $\mathcal R_k$, extended to $\widetilde{\mathcal R}_k$ using~\eqref{r_depth_limit}), there exist binary tests $0\leq Q_n\leq\Id$ such that
\bb
 \Tr[Q_n\rho^{\otimes n}]\xrightarrow{n \to \infty} 1,\qquad
 \sup_{\omega\in\Mcal_n}\Tr[Q_n\omega]\leq 2^{-nr}
 \label{eq:relative-entropy-stein-tests}
\ee
for all sufficiently large $n$. Consider a state $\xi_n\in\Beps(\rho^{\otimes n})$. By data processing under the POVM $(Q_n,\Id-Q_n)$,
\bb
 \sqrt{1-\varepsilon^2}\leq F(\xi_n,\rho^{\otimes n})
 \leq\sqrt{\Tr[Q_n\xi_n]}+\sqrt{1-\Tr[Q_n\rho^{\otimes n}]}\, .
 \label{eq:relative-entropy-test-fidelity}
\ee
Thus, rearranging~\eqref{eq:relative-entropy-test-fidelity}, the probability of passing the test satisfies
\bb
 \Tr[Q_n\xi_n]\geq\left(\sqrt{1-\varepsilon^2}-\sqrt{1-\Tr[Q_n\rho^{\otimes n}]}\right)^2
 \geq1-\varepsilon^2-o(1)\, ,
 \label{eq:relative-entropy-test-acceptance}
\ee
uniformly over the ball for all sufficiently large $n$, since the difference in parentheses is then positive. On the other hand, for every $\omega\in\Mcal_n$, the same test gives
\bb
 D(\xi_n\Vert\omega)\geq D_M(\xi_n\Vert\omega)\geq d_2\bigl(\Tr[Q_n\xi_n]\Vert\Tr[Q_n\omega]\bigr)
 \geq nr\,\Tr[Q_n\xi_n]-1\, ,
 \label{eq:relative-entropy-binary-bound}
\ee
where $D_M$ denotes the measured relative entropy. The bound also holds for subnormalized $\omega$ since $\Tr[(\Id-Q_n)\omega]\leq1-\Tr[Q_n\omega]$. Taking the infimum over $\xi_n$ and $\omega$, letting $n\to\infty$ and then $r\to\reg{D}(\rho\Vert\Mcal)$ gives
\bb
 \liminf_{n\to\infty}\frac1nD^\varepsilon(\rho^{\otimes n}\Vert\Mcal_n)
 \geq(1-\varepsilon^2)\reg{D}(\rho\Vert\Mcal)\, .
 \label{eq:relative-entropy-smoothing-lower}
\ee
If $\reg{D}(\rho\Vert\Mcal)=0$, this bound is immediate.

Conversely, let $\tau\in\Mcal_1$ be a normalized state and, following Ref.~\cite{MasajadaPhilipStreltsov2026}, consider the state
\bb
 \xi_n\coloneqq(1-\varepsilon^2)\rho^{\otimes n}+\varepsilon^2\tau^{\otimes n}\in\Beps(\rho^{\otimes n})\, .
 \label{eq:relative-entropy-mixture}
\ee
Indeed, by concavity of the squared fidelity in each argument, $F(\xi_n,\rho^{\otimes n})^2\geq1-\varepsilon^2$. By joint convexity of the relative entropy and by convexity and tensor closure of the sets $\Mcal_n$,
\bb
 D^\varepsilon(\rho^{\otimes n}\Vert\Mcal_n)\leq D(\xi_n\Vert\Mcal_n)
 \leq(1-\varepsilon^2)D(\rho^{\otimes n}\Vert\Mcal_n)\, .
 \label{eq:relative-entropy-smoothing-upper}
\ee
Dividing by $n$ and taking the limit, we get
\bb
 \limsup_{n\to\infty}\frac1nD^\varepsilon(\rho^{\otimes n}\Vert\Mcal_n)
 \leq(1-\varepsilon^2)\reg{D}(\rho\Vert\Mcal)\, ,
\ee
which, combined with~\eqref{eq:relative-entropy-smoothing-lower}, proves the fixed-error formula in~\eqref{eq:relative-entropy-fixed}. Letting $\varepsilon\to1^-$ gives the implication in~\eqref{eq:relative-entropy-fixed}, while letting $\varepsilon\to0^+$ proves~\eqref{reg_broadcast_requivalence}.

The lower bound~\eqref{eq:relative-entropy-smoothing-lower} also holds with support-restricted smoothing. Since $\rho^{\otimes n}$ itself is always admissible, we obtain
\bb
 \eval{\usreg{D}}_P(\rho\Vert\Mcal)=\usreg{D}(\rho\Vert\Mcal)\, .
 \label{eq:relative-entropy-vanishing}
\ee
If $\Mcal_1$ contains a normalized state $\tau$ supported on $P$, the state in~\eqref{eq:relative-entropy-mixture} is supported on $P_n$, so~\eqref{eq:relative-entropy-fixed} also holds with support-restricted smoothing.
\end{proof}

The trick of introducing a factor $1-\varepsilon^2$ in~\eqref{eq:relative-entropy-fixed} by mixing the state as in~\eqref{eq:relative-entropy-mixture} will also be used in the catalytic dilution protocol of Theorem~\ref{thm:cat-fixed-fidelity} to remove the strong converse property.

We now move to the max-relative entropy of resource. By the generalized quantum asymptotic equipartition property (QAEP)~\cite{Lami2025Stein,HayashiYamasakiStein,FangFawziFawziAEP,MSR2026}, it is known that for every fixed $\varepsilon\in(0,1)$ the smoothed max-relative entropy per copy converges to the regularized relative entropy of resource. We now prove that the broadcast regularization gives the \textit{same} value, up to taking its lower semicontinuous envelope.

\begin{theorem}\label{restricted_qaep_cor}
Let $\Mcal\in\{\SEP,\PPT,\mathcal R_k,\widetilde{\mathcal R}_k\}$, $k\geq1$. For every bipartite state $\rho$ and every fixed $\varepsilon\in(0,1)$,
\bb
\lim_{n\to\infty}\frac1n\Dmax^\varepsilon(\rho^{\otimes n}\Vert\Mcal_n)
=(\cl\breg{\Dmax})(\rho\Vert\Mcal)
=\breg{D}(\rho\Vert\Mcal)
=\reg{D}(\rho\Vert\Mcal)\, .
\label{broadcast_smoothing_main}
\ee
\end{theorem}
\begin{proof}
By Theorem~\ref{msr_thm}, we already have $\breg{D}(\rho\Vert\Mcal)=\reg{D}(\rho\Vert\Mcal)$. By \cite[Corollary~4.4]{MSR2026} (for $\SEP$ and $\PPT$), ~\cite[Theorem~25]{FangFawziFawziAEP} for $\widetilde{\mathcal R}_k$, extended to $\widetilde{\mathcal R}_k$ again using~\eqref{r_depth_limit}, we also obtain
\bb
\lim_{n\to\infty}\frac1n\Dmax^\varepsilon(\rho^{\otimes n}\Vert\Mcal_n)
=\reg{D}(\rho\Vert\Mcal)\, .
\label{eq:rains-broadcast-converse}
\ee

Finally, $\reg{D}(\cdot\Vert\Mcal)$ is l.s.c. by Ref.~\cite[Lemma~C.3]{BrandaoPlenio2010} for $\SEP$ and $\PPT$ and by the convergence estimate of \cite{FangFawziFawziAEP} for $\mathcal {R}_k$ and $\widetilde{\mathcal R}_k$. Thus $D\leq\Dmax$ and~\eqref{eq:broadcast-symmetrisation} give
\bb
\reg{D}(\rho\Vert\Mcal)
&\leq(\cl\breg{\Dmax})(\rho\Vert\Mcal)\\
&\leq\lim_{\delta\to0^+}\lim_{n\to\infty}\frac1n\Dmax^\delta(\rho^{\otimes n}\Vert\Mcal_n)
=\reg{D}(\rho\Vert\Mcal)\, .
\label{eq:rains-lsc-envelope}
\ee
\end{proof}

For full-rank states we can say more: the entire reduction in max-relative entropy afforded by smoothing can be achieved while keeping every one-pair marginal exactly equal to $\rho$ and introducing a vanishing amount of total correlation among the pairs. This is particularly striking for $\mathcal{R}_k$, since $\Dmax(\cdot\Vert\mathcal R_k)$ is additive under tensor products for every $k\geq1$~\cite{WangDuan2016,FangFawziFawziEfficient}, yet a vanishing amount of total correlation can reduce it by an amount linear in $n$.

\begin{corollary}\label{full_rank_cor}
Let $\Mcal\in\{\SEP,\PPT,\mathcal R_k,\widetilde{\mathcal R}_k\}$, $k\geq1$. For every full-rank bipartite state $\rho$,
\bb
 \breg{\Dmax}(\rho\Vert\Mcal)=\reg{D}(\rho\Vert\Mcal)\, .
 \label{eq:full-rank-max-broadcast}
\ee
More precisely, there exists a sequence $\Omega_n\in\Bc_n(\rho)$ such that
\bb
 \lim_{n\to\infty}D(\Omega_n\Vert\rho^{\otimes n})=0\, ,\qquad
 \lim_{n\to\infty}\frac1n\Dmax(\Omega_n\Vert\Mcal_n)=\reg{D}(\rho\Vert\Mcal)\, .
 \label{eq:vanishing-total-correlation}
\ee
\end{corollary}
\begin{proof}
We first show that the smoothing parameter in~\eqref{eq:rains-broadcast-converse} can be taken to vanish polynomially fast. More precisely, putting $\varepsilon_n\coloneqq n^{-4}$ for $n\geq2$, we claim that
\bb
 \lim_{n\to\infty}\frac1n\Dmax^{\varepsilon_n}(\rho^{\otimes n}\Vert\Mcal_n)=\reg{D}(\rho\Vert\Mcal)\, .
 \label{eq:polynomial-smoothing-max}
\ee
Fix $\ell\geq1$ and let $\omega_\ell\in\Mcal_\ell$ attain $D(\rho^{\otimes\ell}\Vert\Mcal_\ell)$. Such an optimizer exists by compactness and lower semicontinuity, and since $\rho$ has full rank, $\omega_\ell>0$.

Put $q\coloneqq\lceil n/\ell\rceil$, and apply the finite-block bound in Ref.~\cite{FangFawziFawziAEP} to the two singleton sets $\{(\rho^{\otimes\ell})^{\otimes q}\}$ and $\{\omega_\ell^{\otimes q}\}$. For these tensor powers the relative entropy is $qD(\rho^{\otimes\ell}\Vert\omega_\ell)$ by additivity, and since $\Dmax(\rho^{\otimes\ell}\Vert\omega_\ell)<\infty$ and $\Tr\omega_\ell\leq1$, the hypotheses of that bound hold with a constant depending only on the fixed block. Thus there exists $\xi_{n,\ell} \in \mathcal{B}_{\varepsilon_n} (\rho^{\otimes q\ell})$ such that, at fixed $\ell$:
\bb
 \Dmax(\xi_{n,\ell}\Vert\omega_\ell^{\otimes q})
 &\leq qD(\rho^{\otimes\ell}\Vert\omega_\ell)
 +C_\ell q^{2/3}\log q\left(\log\frac1{\varepsilon_n}\right)^{1/3}
 +\log\frac2{\varepsilon_n^2}\\
 &=qD(\rho^{\otimes\ell}\Vert\Mcal_\ell)+o(n)\, .
\ee  Tracing out the last $q\ell-n$ pairs leaves the normalized state within purified distance $\varepsilon_n$ of $\rho^{\otimes n}$ and maps $\omega_\ell^{\otimes q}$ to an element of $\Mcal_n$ by closure under tensor products and partial traces. Thus, by data processing,
\bbb
 \Dmax^{\varepsilon_n}(\rho^{\otimes n}\Vert\Mcal_n)
 \leq qD(\rho^{\otimes\ell}\Vert\Mcal_\ell)+o(n)\, .
\eee
Since $q/n\to1/\ell$, we obtain
\bbb
 \limsup_{n\to\infty}\frac1n\Dmax^{\varepsilon_n}(\rho^{\otimes n}\Vert\Mcal_n)
 \leq\inf_{\ell\geq1}\frac1\ell D(\rho^{\otimes\ell}\Vert\Mcal_\ell)=\reg{D}(\rho\Vert\Mcal)\, .
\eee
Conversely, for any fixed $\varepsilon\in(0,1)$ we have $\varepsilon_n\leq\varepsilon$ for all sufficiently large $n$, so that $\Dmax^{\varepsilon_n}\geq\Dmax^\varepsilon$. The lower bound thus follows from~\eqref{eq:rains-broadcast-converse}, proving~\eqref{eq:polynomial-smoothing-max}. 

Let $\xi_n$ be an optimizer for $\Dmax^{\varepsilon_n}(\rho^{\otimes n}\Vert\Mcal_n)$. Since $\Mcal_n$ is closed under permutations, by data processing we can take $\xi_n$ to be permutation invariant and denote its common one-pair marginal by $\sigma_n$. Then
\bbb
 \|\sigma_n-\rho\|_\infty\leq T(\sigma_n,\rho)\leq\PD(\xi_n,\rho^{\otimes n})\leq n^{-4}\, .
\eee
To correct the marginals, define;
\bbb
 \tau_n\coloneqq\sigma_n+n^3(\rho-\sigma_n)\,
\eee
which satisfies $\|\tau_n-\rho\|_\infty\leq(n^3-1)n^{-4}<1/n$, and since $\rho$ has full rank, it is a state for all sufficiently large $n$. To get a broadcast extension of $\rho$, we use a trick similar to the proof of Theorem \ref{convexity_thm}; with probability $1/n^2$ we replace one uniformly chosen pair of $\xi_n$ by $\tau_n$, leaving the state unchanged otherwise. This gives, for $n$ large enough:
\bb
 \Omega_n\coloneqq\left(1-\frac1{n^2}\right)\xi_n+
 \frac1{n^2}\mathcal S_n\bigl((\Tr_{A_nB_n}\xi_n)\otimes\tau_n\bigr)\,  \Longrightarrow  (\Omega_n)_{A_iB_i}=\sigma_n+\frac1{n^3}(\tau_n-\sigma_n)=\rho.
 \label{eq:correct-broadcast-marginals}
\ee For the finitely many remaining $n$ in the initial segment, we take $\Omega_n=\rho^{\otimes n}$.
Using Theorem~\ref{msr_thm} and~\eqref{eq:polynomial-smoothing-max}, we obtain
\bb
 \reg{D}(\rho\Vert\Mcal)=\breg{D}(\rho\Vert\Mcal)
 &\leq\breg{\Dmax}(\rho\Vert\Mcal)
 \leq\frac1n\Dmax(\Omega_n\Vert\Mcal_n)\\
 &\leq\frac1n\Dmax(\xi_n\Vert\Mcal_n)+\frac{\log d_A d_B}{n}
 \xrightarrow{n\to\infty}\reg{D}(\rho\Vert\Mcal)\, ,
\ee where we used that  $\Dmax(\tau_n\Vert\Mcal_1)\leq\log d_A d_B$ and that replacing one pair increases $\Dmax$ by at most $\log  d_A d_B$. Finally, by~\eqref{eq:correct-broadcast-marginals},
\bbb
 t_n\coloneqq T(\Omega_n,\rho^{\otimes n})\leq n^{-2}+n^{-4}\, .
\eee
Since every one-pair marginal is exactly $\rho$, the Fannes--Audenaert inequality~\cite[Lemma~1]{Winter2016continuity} gives
\bbb
 D(\Omega_n\Vert\rho^{\otimes n})=nS(\rho)-S(\Omega_n)
 \leq nt_n\log d+\hb(t_n)\xrightarrow{n\to\infty}0\, .
\eee
\end{proof}
\begin{example}\label{ex:pure-max-broadcast}
The l.s.c. envelope in Theorem~\ref{restricted_qaep_cor} is necessary even for pure states. Indeed, let $\ket{\psi}=\sum_i\sqrt{\lambda_i}\ket{ii}$ and suppose the nonzero Schmidt probabilities are not all equal. For each of the four families $\Mcal$ we have
\bb
\breg{\Dmax}(\psi\Vert\Mcal)=H_{1/2}(\boldsymbol\lambda)>H(\boldsymbol\lambda)=(\cl\breg{\Dmax})(\psi\Vert\Mcal)\, ,
\label{eq:pure-max-broadcast}
\ee
where the first equality follows from~\eqref{pure_schmidt_entropy}, while the last equality follows from Theorem \ref{restricted_qaep_cor} because~\cite{Rains2001SDP,BennettPure1996} \bb
H(\boldsymbol\lambda) \geq \reg{D}(\psi\Vert\SEP) \geq \reg{D}(\psi\Vert\Mcal) \geq \reg{R} \geq E_{D, \mathrm{LOCC}}(\psi) = H(\boldsymbol\lambda),
\ee where the first inequality follows from choosing the separable state $\sum_i\lambda_i\proj{ii}$ in the optimization.
\end{example}

This example clearly shows why the l.s.c. envelope cannot be eliminated from \eqref{eq:full-rank-max-broadcast}.  Nonetheless, for several families of states of deficient rank and sufficient symmetry we can still remove it. More precisely, given a compact group $\mathcal U$ of local unitaries, denote its commutant and the center of the commutant by
\bb
\mathcal U'&\coloneqq\{X\in\Lin(\Hil_{AB}):XU=UX\ \text{for all }U\in\mathcal U\}\, ,\\
Z(\mathcal U')&\coloneqq\{X\in\mathcal U':XY=YX\ \text{for all }Y\in\mathcal U'\}\, .
\label{eq:commutant-and-center}
\ee We say that a state $\rho$ is $\mathcal U$-invariant if $\rho\in\mathcal U'$.
\begin{corollary}\label{group_inv_cor}
Let $\Mcal$ be as in Theorem~\ref{restricted_qaep_cor}. If $\rho$ is $\mathcal U$-invariant and its support projection is central in $\mathcal U'$, i.e.,
\bb
P\in Z(\mathcal U')\, ,
\label{eq:central-support-condition}
\ee
then
\bb
\breg{\Dmax}(\rho\Vert\Mcal)=\reg{D}(\rho\Vert\Mcal)\, .
\label{eq:central-support-max-broadcast}
\ee
\end{corollary}

\begin{proof}
Fix $0<\varepsilon<1$ and let $\xi_n$ be the optimizer for $\Dmax^\varepsilon(\rho^{\otimes n}\Vert\Mcal_n)$. Since the $\mathcal{U}$-twirl leaves $\rho^{\otimes n}$ invariant by assumption and preserves $\Mcal_n$, the twirled state $\bar\xi$ is still optimal. By~\eqref{eq:central-support-condition}, $\bar\xi\in(\mathcal U')^{\otimes n}$ commutes with $P_n$, so considering the POVM $\{P_n,\Id-P_n\}$ gives, by data-processing: \bb
p\coloneqq\Tr[P_n\bar\xi]\geq F(\bar\xi,\rho^{\otimes n})^2\geq1-\varepsilon^2.
\ee
Hence
\bb
\widehat\xi\coloneqq\frac{P_n\bar\xi P_n}{p}\leq\frac{\bar\xi}{p}\, ,\qquad
F(\widehat\xi,\rho^{\otimes n})=\frac{F(\bar\xi,\rho^{\otimes n})}{\sqrt p}\, .
\label{eq:central-support-projection}
\ee
Thus $\widehat\xi\in\BepsP{P_n}(\rho^{\otimes n})$, whence
\bb
\eval{\Dmax^\varepsilon}_{P_n}(\rho^{\otimes n}\Vert\Mcal_n)\leq\Dmax^\varepsilon(\rho^{\otimes n}\Vert\Mcal_n)-\log(1-\varepsilon^2)\, .
\label{eq:central-support-smoothing}
\ee
Applying the first inequality in~\eqref{eq:broadcast-symmetrisation} and taking first $n\to\infty$ and then $\varepsilon\to0$ gives $\leq$ in~\eqref{eq:central-support-max-broadcast} by Theorem~\ref{restricted_qaep_cor}. The reverse inequality follows from the same theorem since $\cl\breg{\Dmax}\leq\breg{\Dmax}$.
\end{proof}
This Theorem applies for instance to Werner states~\cite{Werner1989} and isotropic states~\cite{TerhalVollbrecht2000Isotropic}, as the commutants of $U\otimes U$ and $U\otimes\bar U$ are commutative. This includes pure states maximally entangled on their Schmidt supports, which aligns with the result of Example \ref{ex:pure-max-broadcast}. Moreover, for states diagonal in the Weyl--Heisenberg Bell basis, averaging over $W\otimes\bar W$ for the Weyl operators $W$ amounts to dephasing in this basis~\cite[Theorem~1]{PoppHiesmayr2024}, thus ~\eqref{eq:central-support-condition} holds even when the state is not full-rank. More in general, one can consider states invariant under $U\otimes U$ or $U\otimes\bar U$ for diagonal unitaries $U$ only, called local diagonal unitary invariant (LDUI) and conjugate local diagonal unitary invariant (CLDUI) states, respectively~\cite[Proposition~6.4]{NechitaSingh2021}, whose commutant consists of full matrix blocks on the subspaces of equal phase. Hence, in the LDUI case, it suffices that each block on $\operatorname{span}\{\ket{ij},\ket{ji}\}$, $i<j$, have rank zero or two. In the CLDUI case, the only block of dimension larger than one is on $\operatorname{span}\{\ket{ii}\}_i$ and it suffices that this block be zero or invertible.
\

One important application of Corollaries \ref{full_rank_cor} and \ref{group_inv_cor} is that for this large families of states we obtain SDP computable upper bounds on $\reg{D}(\rho\Vert\mathcal R_k)$, in particular, on the regularized Rains bound! Indeed, by~\eqref{rmax},
\bb
\Dmax^{(m)}(\rho\Vert\mathcal R_k)
=\frac1m\log\min\{\chi_{k-1}(G):G\geq\Omega,\ \Omega\in\Bc_m(\rho)\}\, .
\label{eq:broadcast-rains-sdp}
\ee
These upper bounds converge to $\reg{D}(\rho\Vert\mathcal R_k)$ as $m\to\infty$ whenever $\rho$ has full rank or satisfies~\eqref{eq:central-support-condition}. While efficiently computable upper bounds via quantum-relative entropy programs are already available in~\cite{FangFawziFawziAEP,FangFawziFawziEfficient}, this avoids dealing with complicated matrix logarithms appearing there, allowing to increase the number of copies $n$ in practice and improving the bounds.

\subsection{Gaps between broadcast-regularized quantities}\label{ex:broadcast-separations}

Let us compare the broadcast regularizations of some entanglement measures for explicit states. For instance, by~\eqref{rmax} and~\eqref{hierarchy_order}, we have
\bb
 \Dmax(\rho\Vert\mathcal R)&\leq\Dmax(\rho\Vert\mathcal R_2)\leq E_\kappa(\rho)\, ,\\
 \Dmax(\rho\Vert\mathcal R)&\leq E_N(\rho)\leq E_\kappa(\rho)\, .
 \label{eq:broadcast-separation-order}
\ee
This ordering is preserved under broadcast regularization by Lemma~\ref{basic_prop}~\ref{it_lower}. We now show that $\breg{E_N}$ and $\Dmax^{\infb}(\cdot\Vert\mathcal R_2)$ are incomparable. In fact, all four broadcast regularizations can take different values on the same full-rank state. To see this, consider first the maximally correlated state of~\cite{LamiRegula2023},
\bb
 \omega_3\coloneqq\frac{Q-\Phi_3}{2}\, ,\qquad Q\coloneqq\sum_{i=1}^3\proj{ii}\, .
 \label{eq:LRstate}
\ee

\begin{lemma}\label{lem:lr-broadcast}
For the state $\omega_3$ in~\eqref{eq:LRstate},
\bb
 \Dmax^{\infb}(\omega_3\Vert\mathcal R)
 &=\Dmax^{\infb}(\omega_3\Vert\mathcal R_2)=\log(3/2) = E_{D, \NE}(\omega_3)\, ,\\
 \breg{E_N}(\omega_3)&=\breg{E_\kappa}(\omega_3)=1 = E_{C, \NE}(\omega_3) = E_{C, \PPTp}(\omega_3)\, .
 \label{eq:lr-broadcast-values}
\ee
The operational equalities follow from Ref.~\cite[Thm.~S9]{LamiRegula2023}.
\end{lemma}
\begin{proof}
We first prove the upper bounds. Since $Q/3$ is a separable state and $\omega_3\leq Q/2$, we have
\bbb
 \Dmax(\omega_3\Vert\mathcal R_2)\leq\Dmax(\omega_3\Vert\SEP)\leq\log(3/2)\, .
\eee
Moreover, $\omega_3$ is the uniform mixture of the three pure states $(\ket{ii}-\ket{jj})/\sqrt2$ for $1\leq i<j\leq3$. Hence Alice and Bob can prepare $\omega_3$ from $\Phi_2$ by LOCC, so that $E_\kappa(\omega_3)\leq E_\kappa(\Phi_2)=1$. Taking the product extension and recalling~\eqref{eq:broadcast-separation-order} gives all four upper bounds. For the converse we use the dual SDP of $R_{\max}$:\bb
\forall W \geq 0: \|W^\Gamma\|_\infty\leq1, \ \Dmax(\xi\Vert\mathcal R) \geq \log \Tr[W\xi].
\ee 
For $E_N$, the same bound holds for $W$ Hermitian only. Consider now the operators
\bb
 W\coloneqq\tfrac32(Q-\Phi_3)\, ,\qquad X\coloneqq2Q-3\Phi_3\, ,
 \label{eq:lr-broadcast-witnesses} \Longrightarrow \|H^\Gamma\|_\infty=\|X^\Gamma\|_\infty=1.
\ee
Notice that only $W \geq0$, so we use $W$ for the max-relative entropy and $X$ for the logarithmic negativity.

For any $m \in \mathbb{N}$, let now $\Omega\in\Bc_m(\omega_3)$ and put $P\coloneqq Q-\Phi_3$. Writing $P_i$ for $P$ acting on the $i$-th pair, we have
\bbb
 \Tr[(\Id-P_i)\Omega]=\Tr[(\Id-P)\omega_3]=0\qquad\forall i=1,\ldots,m\, .
\eee
On the range of $P$, the operators $W$ and $X$ act as $\tfrac32\Id$ and $2\Id$, respectively, and since the operator norm is multiplicative under tensor products, we can apply the above bounds to $W^{\otimes m}$ and $X^{\otimes m}$, obtaining
\bbb
 R_{\max}(\Omega)&\geq \log \Tr[W^{\otimes m}\Omega]=m \log (3/2)\, ,\\
 E_N(\Omega)&\geq\log\Tr[X^{\otimes m}\Omega]=m \, .
\eee Dividing by $m$ and minimizing over all broadcast extensions proves the two lower bounds. The remaining ones follow from~\eqref{eq:broadcast-separation-order}.
\end{proof}

\Needspace{13\baselineskip}
Thus $\Dmax^{\infb}(\omega_3\Vert\mathcal R_2)<\breg{E_N}(\omega_3)$. To obtain the opposite inequality, consider the two-qutrit state of Wang and Duan~\cite{WangDuan2017Irreversibility},
\bb
 \rho_v\coloneqq\frac{P_v}{2}\, ,\qquad P_v\coloneqq\sum_{j=1}^2\proj{v_j}\, ,\qquad
 \ket{v_j}\coloneqq\frac{\ket{0j}-\ket{j0}}{\sqrt2}\, .
 \label{eq:WDstate}
\ee

\begin{lemma}\label{lem:wd-broadcast}
For the state $\rho_v$ in~\eqref{eq:WDstate},
\bb
 \Dmax^{\infb}(\rho_v\Vert\mathcal R)&=\breg{E_N}(\rho_v)=\log\bigl(1+1/\sqrt2\bigr)=E_{D,\PPT}(\rho_v) = \reg{R}(\rho_v)\, ,\\
 \Dmax^{\infb}(\rho_v\Vert\mathcal R_2)&=\breg{E_\kappa}(\rho_v)=1=\EC{\PPT}(\rho_v)\, .
 \label{eq:wd-broadcast-values}
\ee
The operational equalities follow from
Ref.~\cite[Propositions~2 and~3]{WangDuan2017Irreversibility}.
\end{lemma}
\begin{proof}
We first prove the upper bounds. Since both $\ket{v_1}$ and $\ket{v_2}$ are maximally entangled states of Schmidt rank two, Alice and Bob can prepare $\rho_v$ from $\Phi_2$ by LOCC, so that $E_\kappa(\rho_v)\leq1$. To compute the logarithmic negativity, put
\bbb
 \ket{u_j}\coloneqq\frac{\ket{0j}+\ket{j0}}{\sqrt2}\, ,\qquad
 P_u\coloneqq\sum_{j=1}^2\proj{u_j}\, ,\qquad
 \ket{w}\coloneqq\frac{\ket{11}+\ket{22}}{\sqrt2}\, .
\eee
For $0\leq s\leq1$, consider the positive operator
\bb
 H_s&\coloneqq(1+s)P_v+(1-s)P_u\, ,\\
 H_s^\Gamma&=P_v+P_u-\sqrt2s\bigl(\ketbra{00}{w}+\ketbra{w}{00}\bigr)\, .
 \label{eq:separation-witnesses}
\ee
The ranges of $P_v$ and $P_u$ are orthogonal to the span of $\ket{00}$ and $\ket{w}$, on which $H_s^\Gamma$ has eigenvalues $\pm\sqrt2s$. Since $\rho_v=H_1/4$, we obtain
\bbb
 \|\rho_v^\Gamma\|_1=\tfrac14(4+2\sqrt2)=1+1/\sqrt2\, .
\eee
Taking the product extension and using~\eqref{eq:broadcast-separation-order} gives the four upper bounds.

For the first lower bound, note that $\|H_{1/\sqrt2}^\Gamma\|_\infty=1$. Moreover, $H_{1/\sqrt2}$ acts as $(1+1/\sqrt2)\Id$ on the support of $\rho_v$. Thus, as in the proof of Lemma~\ref{lem:lr-broadcast}, for every $\Omega\in\Bc_m(\rho_v)$,
\bbb
R_{\max}(\Omega)\geq \log \Tr[H_{1/\sqrt2}^{\otimes m}\Omega]=m \log (1+1/\sqrt2)\, .
\eee To prove the second lower bound we use the following observation. For Hermitian operators $W,Y$,
\bb
 -Y\leq W^\Gamma\leq Y\, ,\qquad \|Y^\Gamma\|_\infty\leq1
 \quad\Longrightarrow\quad \Tr[W\xi]\leq\chi_1(\xi)\, .
 \label{eq:chi-broadcast-witness}
\ee We now take $W=H_1=2P_v$ and
\bbb
 Y\coloneqq P_v+P_u+\proj{00}+2\proj{w}\, .
\eee
To see that $-Y\leq H_1^\Gamma\leq Y$, note that
\bbb
 Y\pm H_1^\Gamma=(1\pm1)(P_v+P_u)+
 \bigl(\ket{00}\mp\sqrt2\ket{w}\bigr)\bigl(\bra{00}\mp\sqrt2\bra{w}\bigr)\geq0\, .
\eee
Moreover, $2(\proj{w})^\Gamma$ is the swap on $\operatorname{span}\{\ket{1},\ket{2}\}^{\otimes2}$, so that $\|Y^\Gamma\|_\infty=1$. The conditions in~\eqref{eq:chi-broadcast-witness} are again preserved under tensor products, and for every $\Omega\in\Bc_m(\rho_v)$,
\bbb
 2^{\Dmax(\Omega\Vert\mathcal R_{2,m})}\geq\Tr[H_1^{\otimes m}\Omega]=2^m\, .
\eee
Taking logarithms and dividing by $m$ proves the claim by~\eqref{eq:broadcast-separation-order}.
\end{proof}

\Needspace{10\baselineskip}
Taking the tensor product of the two states, we can make all four inequalities in~\eqref{eq:broadcast-separation-order} strict simultaneously. In fact, each of the four broadcast regularizations is additive on this particular pair of states. One direction follows from tensor subadditivity. For the other, consider the four witnesses
\bb
 H\otimes H_{1/\sqrt2}\, ,\qquad H\otimes H_1\, ,\qquad
 X\otimes H_{1/\sqrt2}\, ,\qquad X\otimes H_1\, ,
 \label{eq:product-broadcast-witnesses}
\ee
in the order of the columns of Table~\ref{tab:broadcast-separations}, which on the support of $\omega_3\otimes\rho_v$ act as multiples of the identity, with eigenvalues
\bbb
 \tfrac32(1+1/\sqrt2)\, ,\qquad 3\, ,\qquad 2+\sqrt2\, ,\qquad 4\, ,
\eee
respectively. Taking tensor powers of the witnesses thus gives the matching lower bounds for every broadcast extension, using $\chi_1\leq\kappa$ for the last column. The results are summarized in Table~\ref{tab:broadcast-separations}.

\par\medskip\noindent
\begin{minipage}{\linewidth}
\centering
\captionof{table}{Broadcast regularizations for $\omega_3$, $\rho_v$ and their tensor product.}
\label{tab:broadcast-separations}
\smallskip
\renewcommand{\arraystretch}{1.35}
\begin{tabular*}{\linewidth}{@{\extracolsep{\fill}}lcccc@{}}
\toprule
$\rho$ & $\Dmax^{\infb}(\rho\Vert\mathcal R)$ & $\Dmax^{\infb}(\rho\Vert\mathcal R_2)$ & $E_N^{\infb}(\rho)$ & $E_\kappa^{\infb}(\rho)$\\
\midrule
$\omega_3$ & $\log(3/2)$ & $\log(3/2)$ & $1$ & $1$\\
$\rho_v$ & $\log(1+1/\sqrt2)$ & $1$ & $\log(1+1/\sqrt2)$ & $1$\\
$\omega_3\otimes\rho_v$ & $\log\!\big[\tfrac32(1+1/\sqrt2)\big]$ & $\log 3$ & $\log(2+\sqrt2)$ & $2$\\
\bottomrule
\end{tabular*}
\end{minipage}
\par\medskip

\section{Results on entanglement cost}\label{preserving_costs_sec}

\subsection{The cost under PPT and PPTp}\label{sec:ordinary_cost_relations}
Our inspiration is ~\cite[Corollary~S20]{LamiRegula2024DNE}, which showed that any state prepared from $\Phi_M$ by an $\NE$ channel can be prepared from $\Phi_{2M}$ by a $\DNE$ channel. More precisely, for every $0\leq\varepsilon<1$,
\bb
0\leq \EC{\DNE}^{\varepsilon}(\rho)-\EC{\NE}^{\varepsilon}(\rho)\leq1.\label{cost_NE_vs_DNE}
\ee
Applied to tensor powers, this gives
\bb
\EC{\DNE}^{\exact}(\rho)=\EC{\NE}^{\exact}(\rho),\qquad \EC{\DNE}(\rho)=\EC{\NE}(\rho),\label{cost_NE_vs_DNE_asympt}.
\ee The same argument~\cite[Lemma~S17(f) and Corollary~S20]{LamiRegula2024DNE}, with the set of separable states replaced by that of PPT states, establishes the analogous equivalence between $\mathrm{DPPT}$ and $\PPTp$. The next theorem adapts their construction to shows that the asymptotic costs under PPT operations and $\PPTp$ operations coincide.
\begin{theorem}\label{ppt_positive_cost_equality_thm}
For every bipartite state $\rho$ and every $\varepsilon\in[0,1)$,
\bb
0\leq \EC{\PPT}^{\varepsilon}(\rho)-\EC{\PPTp}^{\varepsilon}(\rho)\leq 1.
\label{ppt_positive_one_ebit}
\ee
Thus the classes $\PPT$, $\mathcal R_{k,\mathrm p}$ and $\PPTp$ give the same ordinary cost, both at zero and at vanishing error. In particular, for all $k\geq 1$,
\bb
\EC{\PPT}^{\exact}(\rho)&=\EC{\mathcal R_{k,\mathrm p}}^{\exact}(\rho)=\EC{\PPTp}^{\exact}(\rho),\\
\EC{\PPT}(\rho)&=\EC{\mathcal R_{k,\mathrm p}}(\rho)=\EC{\PPTp}(\rho).\label{equivalence_PPT_costs}
\ee
\end{theorem}
\begin{proof}
The first inequality follows from $\PPT\subseteq\PPTp$. To show the second inequality, let us recall the optimizations ~\eqref{pptp_exact_rank} and~\eqref{PPTcondition}:\bbb
\EC{\PPTp}^0(\rho)& =\min_{M\in\mathbb N,\,\mu\in\Dens(AB)}\{\log M:\ \mu^\Gamma\geq0,\ \rho^\Gamma+(M-1)\mu^\Gamma\geq0\}\, ,\\
\EC{\PPT}^0(\rho) &= \min_{N\in\mathbb N,\,\sigma\in\Dens(AB)}\{\log N:\ -(N-1)\sigma^\Gamma\leq\rho^\Gamma\leq(N+1)\sigma^\Gamma\}\, .
\eee Thus, given a pair $(M,\mu)$ feasible in the former, take
\bb
N=2M-1,\qquad \sigma=\frac{\rho+N\mu}{N+1}.\label{choice_N_PPT}
\ee
Then, in the latter we obtain,
\bb
(N+1)\sigma^\Gamma-\rho^\Gamma&=N\mu^\Gamma\geq0,\\
\rho^\Gamma+(N-1)\sigma^\Gamma&=\frac{N}{M}\big[\rho^\Gamma+(M-1)\mu^\Gamma\big]\geq0,\label{eq:sm-89}
\ee
i.e., $\rho$ can be prepared exactly from $\Phi_{2M-1}$ by a PPT operation. Minimizing over $\Beps (\rho)$ proves~\eqref{ppt_positive_one_ebit}, using $\log(2M-1)\leq\log M+1$. Furthermore, the additive constant vanishes after division by $n$ and taking the limit as $n \to \infty$. The inclusions~\eqref{channel_cost_sandwich} (see Fig.~\ref{fig:operation_classes_fig}) imply \eqref{equivalence_PPT_costs}.
\end{proof} Note that an equivalent proof can be also made by comparing the SDP measures in \eqref{EN} and \eqref{eq:base-norm} rather than the operational quantities; specifically, one can prove the one-shot relation:
\bb
\kappa(\rho)\leq 1+2R_s^{\PPT}(\rho)\leq 1+2\kappa(\rho)\, .
\label{kappa_standard_robustness_relation}
\ee 

\begin{figure*}[tb]
\centering
\definecolor{rateproved}{HTML}{C63C29}
\hypersetup{citecolor=black,linkcolor=black}
\tikzset{
  rateclass/.style={draw=black!60,fill=white,line width=.55pt,
    rounded corners=2.5pt,minimum width=1.12cm,minimum height=.58cm,
    inner sep=1.6pt,outer sep=1.1pt},
  rateedge/.style={->,>=latex,line width=.65pt,draw=black!85},
  rateequal/.style={double=white,double distance=1.5pt,line width=.42pt,draw=black!85},
  rateprovededge/.style={rateequal,draw=rateproved},
  ratecite/.style={font=\scriptsize,inner sep=.8pt,text=black},
  strictq/.style={font=\small\bfseries,inner sep=.5pt,text=black}}
\begin{tikzpicture}[x=1cm,y=1cm,font=\footnotesize]
  \path[use as bounding box] (0,0) rectangle (8.22,5.04);
  \node[anchor=north west,font=\small] at (0,5.04) {(a)};
  \node[rateclass] (locc) at (.60,2.80) {$\LOCC$};
  \node[rateclass] (sep)  at (2.43,2.80) {$\SEP$};
  \node[rateclass] (dne)  at (5.00,4.42) {$\DNE$};
  \node[rateclass] (ppt)  at (3.15,1.64) {$\PPT$};
  \node[rateclass] (dppt) at (5.00,2.80) {$\mathrm{DPPT}$};
  \node[rateclass] (rp)   at (5.00,.48) {$\mathcal R_{k,\mathrm p}$};
  \node[rateclass] (pptp) at (6.85,1.64) {$\PPTp$};
  \node[rateclass] (ne)   at (7.57,2.80) {$\NE$};

  \draw[rateequal] (locc) -- node[ratecite,above=2.6pt]
    {\cite{YamasakiKuroiwaHaydenLami2025Cost}} (sep);
  \draw[rateedge] (dne) -- node[ratecite,above left=2pt]
    {\cite{SenLami2026Flowers}} (sep);
  \draw[rateequal] (dne) -- node[ratecite,above right=2pt]
    {\cite{LamiRegula2024DNE}} (ne);
  \draw[rateedge] (ppt) -- node[ratecite,left=4.2pt]
    {\cite{PianiFaithfulREE2009}} (sep);
  \draw[rateprovededge] (ppt) -- (dppt);
  \draw[rateequal,draw=black] (dppt) -- node[ratecite,above right=2pt]
    {\cite{LamiRegula2024DNE}} (pptp);
  \draw[rateprovededge] (ppt) -- (rp);
  \draw[rateprovededge] (rp) -- (pptp);
  \node[font=\scriptsize,inner sep=0pt,text=rateproved] at (5.00,1.64)
    {{\hypersetup{linkcolor=rateproved}%
      \hyperref[ppt_positive_cost_equality_thm]{[Thm.~\ref*{ppt_positive_cost_equality_thm}]}}};
  \draw[rateedge] (pptp) -- node[ratecite,right=4.2pt]
    {\cite{LamiRegula2023,PianiFaithfulREE2009}} (ne);
\end{tikzpicture}\hfill%
\begin{tikzpicture}[x=1cm,y=1cm,font=\footnotesize]
  \path[use as bounding box] (0,0) rectangle (8.22,5.04);
  \node[anchor=north west,font=\small] at (0,5.04) {(b)};
  \node[rateclass] (locc) at (.60,2.80) {$\LOCC$};
  \node[rateclass] (sep)  at (2.43,2.80) {$\SEP$};
  \node[rateclass] (dne)  at (5.00,4.42) {$\DNE$};
  \node[rateclass] (ppt)  at (3.15,1.64) {$\PPT$};
  \node[rateclass] (dppt) at (5.00,2.80) {$\mathrm{DPPT}$};
  \node[rateclass] (rp)   at (5.00,.48) {$\mathcal R_{\mathrm p}$};
  \node[rateclass] (pptp) at (6.85,1.64) {$\PPTp$};
  \node[rateclass] (ne)   at (7.57,2.80) {$\NE$};

  \draw[rateedge] (locc) -- node[strictq,above=1pt] {?} (sep);
  \draw[rateedge] (sep) -- node[ratecite,above left=2pt]
    {\cite{LamiRegula2024DNE}} (dne);
  \draw[rateedge] (dne) -- node[ratecite,above right=2pt]
    {\cite{LamiRegula2024DNE}} (ne);
  \draw[rateedge] (sep) -- node[ratecite,left=4.2pt]
    {\cite{Faisal2026,Eggeling2001}} (ppt);
  \draw[rateedge] (ppt) -- node[strictq,above left=1pt] {?} (dppt);
  \draw[rateedge] (dppt) -- node[strictq,above right=1pt] {?} (pptp);
  \draw[rateedge] (ppt) -- node[ratecite,below left=2pt]
    {\cite{lami2026,Regula2019}} (rp);
  \draw[rateedge] (rp) -- node[ratecite,below right=2pt]
    {\cite{WangDuan2017Irreversibility,Regula2019}} (pptp);
  \draw[rateedge] (pptp) -- node[ratecite,right=4.2pt]
    {\cite{LamiRegula2024DNE}} (ne);
\end{tikzpicture}
\caption{(a)~Dilution~\eqref{eq:cost-rate-comparison} and (b)~Distillation~\eqref{eq:distillation-rate-comparison} at vanishing error. For every state, rates are nondecreasing along arrows. Double lines denote equality. The red equalities follow from the indicated theorem. Citations on arrows refer to results implying strict inequality for some state. Question marks indicate where strictness remains open in the literature.}
\label{fig:rates}
\end{figure*}
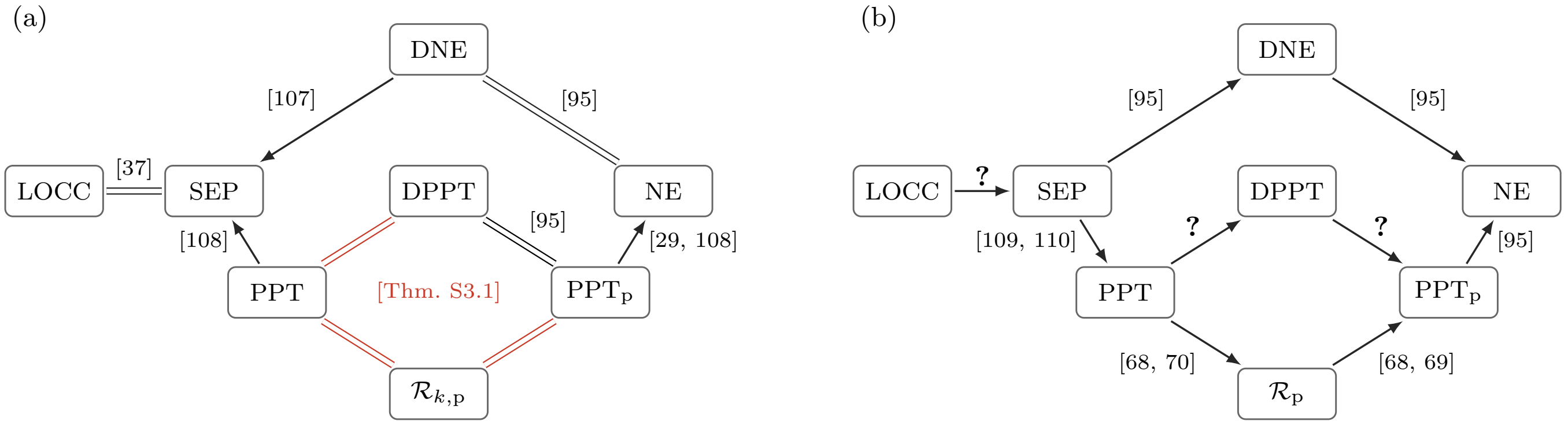

\begin{remark}\label{rem:distillation-classes}

This equivalence of dilution power for $\PPT$ and $\PPTp$ is very different from what happens between $\SEP$ and SEPp (i.e. $\NE$) operations, where it is known that the asymptotic costs can differ. For example, the flower states of Ref.~\cite{SenLami2026Flowers} satisfy, for all $k\geq2$,
\bb
\EC{\LOCC}(\Omega_{F_k})=\EC{\SEP}(\Omega_{F_k})=\log(2\sqrt{k}) >\log(1+\sqrt{k})=\EC{\NE}(\Omega_{F_k})=\EC{\PPT}^{\exact}(\Omega_{F_k})\, ,
\label{flower_states}
\ee

It is also known that allowing $\PPTp$ operations instead of $\NE$ can strictly improve on rates, namely \cite{LamiRegula2023}:\bb
\EC{\NE}(\rho)\ge \EC{\PPTp}(\rho),
\ee and the inequality can be strict (e.g., for all PPT entangled states \cite{PianiFaithfulREE2009}, where the latter is zero).

In summary, for every bipartite state and every $k\geq1$, our results complements the picture of what is known in the literature (\ref{fig:rates}):
\bb\EC{\LOCC}=\EC{\SEP} \geq \EC{\DNE}=\EC{\NE}\geq \EC{\PPT}=\EC{\mathrm{DPPT}}=\EC{\mathcal R_{k,\mathrm p}}\, ,
 \label{eq:cost-rate-comparison}
\ee and both inequalities can be strict.
Moreover, the equivalence in Theorem \ref{ppt_positive_cost_equality_thm} is peculiar to dilution. Specifically, writing $E_{D,\Ocal}$ for the distillable entanglement under $\Ocal$, we have~\cite{BrandaoPlenio2010Reversible,Regula2019,Lami2025Stein,FangFawziFawziEfficient}
\bb
 E_{D,\NE} (\rho) =\reg{D}(\rho\Vert\SEP),\qquad
 E_{D,\PPTp} (\rho) =\reg{D}(\rho\Vert\PPT),\qquad
 E_{D,\mathcal R_{\mathrm p}} (\rho) =\reg{R} (\rho)\, .
 \label{eq:distill-hierarchy-rates}
\ee
Moreover, $E_{D,\DNE}$ and $E_{D,\mathrm{DPPT}}$ are given by the regularized separably measured relative entropy of entanglement and the regularized PPT-measured relative entropy with respect to PPT states, respectively~\cite[Theorem~1 and Remark~S12]{LamiRegula2024DNE}. A regularized formula for $E_{D,\PPT}$ was recently obtained in Ref.~\cite[Theorem~1]{lami2026}. Combining the inclusions~\eqref{channel_cost_sandwich}
and~\eqref{dual_class_inclusions} with~\eqref{eq:distill-hierarchy-rates}, the following separations are known (see Fig.~\ref{fig:rates}(b)) \cite{LamiRegula2024DNE, Faisal2026, Eggeling2001, lami2026, WangDuan2017Irreversibility}
\bb
 E_{D,\LOCC}\overset{?}{\leq} E_{D,\SEP}
 \leq
 \left\{
 \begin{gathered}
   E_{D,\DNE}\\[3pt]
   E_{D,\PPT}
   \left\{
   \begin{array}{@{}c@{\;}c@{\;}c@{}}
     \overset{?}{\leq} & E_{D,\mathrm{DPPT}} & \overset{?}{\leq}\\[2pt]
     \leq & E_{D,\mathcal R_{\mathrm p}} & \leq
   \end{array}
   \right\}
   E_{D,\PPTp}
 \end{gathered}
 \right\}
 \leq E_{D,\NE}\, .
 \label{eq:distillation-rate-comparison}
\ee
The question marks indicate the inequalities for which, to our knowledge, the literature leaves open whether they can be strict.  In the big picture, Figure \ref{fig:rates} demonstrates how our result simplifies picture for the cost as compared to distillation.
\end{remark}

\subsection{The cost under preserving subchannels}\label{sec_subchannel_costs}

We now allow Alice and Bob to implement a subchannel and keep the output upon success.
Probabilistic protocols for entanglement manipulation have been studied extensively in Ref.~\cite{RegulaLami2024Probabilistic}, who considered transformations with asymptotically non-vanishing probability of success.
Here we require the dilution protocol to succeed with probability one on the input $\Phi_M$, leaving the probability of success on all other inputs unrestricted, and hence considering only bipartite subchannels. We show that this setting gives a precise operational interpretation of each measure in the two hierarchies of Ref.~\cite{LamiMeleRegula2024}.
In particular, the logarithmic negativity is the exact entanglement cost under Rains-preserving subchannels.

\begin{theorem}\label{hierarchy_subchannel_costs_thm}
For every bipartite state $\rho$, every $k\geq1$ and every $0\leq\varepsilon<1$, we have
\bb
\EC{\mathcal R_k^{\leq}}^\varepsilon(\rho) &= \log\left\lceil\chi_{k-1}^\varepsilon(\rho)\right\rceil\, ,\\
\EC{\widetilde{\mathcal R}_k^{\leq}}^\varepsilon(\rho) &= \log\left\lceil\kappa_k^\varepsilon(\rho)\right\rceil\, .
\label{chi_subchannel_one_shot}
\ee
In particular, at zero error,
\bb
\EC{\mathcal R_k^{\leq}}^{\exact}(\rho) &= E_{\chi,k-1}(\rho)\, ,\\
\EC{\widetilde{\mathcal R}_k^{\leq}}^{\exact}(\rho) &= \EC{\PPT}^{\exact}(\rho)\, ,
\label{eq:subchannel-exact-costs}
\ee
while at vanishing error and for the strong converse costs, respectively,
\bb
\EC{\mathcal R_k^{\leq}}(\rho) &= \usreg{E_{\chi,k-1}}(\rho)\, ,\qquad
\ECsc{\mathcal R_k^{\leq}}(\rho) = \lsreg{E_{\chi,k-1}}(\rho)\, ,
\label{eq:subchannel-chi-smooth}
\ee
\bb
\EC{\widetilde{\mathcal R}_k^{\leq}}(\rho) &= \usreg{E_{\kappa,k}}(\rho)\, ,\qquad
\ECsc{\widetilde{\mathcal R}_k^{\leq}}(\rho) = \lsreg{E_{\kappa,k}}(\rho)\, .
\label{eq:subchannel-kappa-smooth}
\ee
All equalities hold also for the larger families of $\mathcal R_k$-preserving and $\widetilde{\mathcal R}_k$-preserving subchannels, respectively.
\end{theorem}
\begin{proof}
Let us first consider the case $\varepsilon=0$. We prove the converse for $\mathcal R_k$/$\widetilde{\mathcal R}_k$-preserving subchannels and achievability for completely $\mathcal R_k$/$\widetilde{\mathcal R}_k$-preserving subchannels.

\textit{Converse.} We have
\bb
\frac{\Phi_M}{M}\in\mathcal R_k\cap\widetilde{\mathcal R}_k\, .
\ee
Indeed, since $\Phi_M^{\Gamma}=\mathbb F/M$, where $\mathbb F$ is the swap operator, we can take $G_1=\cdots=G_k=\Id/M^2$ in either hierarchy. If $\Lambda(\Phi_M)=\rho$, by linearity $\Lambda(\Phi_M/M)=\rho/M$. Hence, for the two families of preserving subchannels, respectively,
\bb
\frac{\rho}{M}\in\mathcal R_k &\iff M\geq\chi_{k-1}(\rho)\, ,\\
\frac{\rho}{M}\in\widetilde{\mathcal R}_k &\iff M\geq\kappa_k(\rho)\, .
\label{eq:subchannel-rank}
\ee
Minimizing over $M\in\mathbb N$ proves $\geq$ in~\eqref{chi_subchannel_one_shot}.

\textit{Achievability.} Suppose that $\rho/M\in\mathcal R_k$ or $\rho/M\in\widetilde{\mathcal R}_k$ and consider the measure-and-prepare subchannel
\bb
\Lambda(X)\coloneqq\Tr[\Phi_M X]\,\rho\, .
\label{eq:subchannel-preparation}
\ee
Clearly $\Lambda(\Phi_M)=\rho$. To see that $\Lambda$ completely preserves the corresponding set, let $R=R_AR_B$ be an arbitrary bipartite reference system and let $X$ belong to the same set on $AR_A:BR_B$. Put
\bb
Y\coloneqq\Tr_{AB}[(\Phi_M\otimes\Id_R)X]\, .
\label{eq:subchannel-auxiliary-output}
\ee
Let $G_0=X,G_1,\ldots,G_k$ satisfy~\eqref{R_p_hierarchy}, including the final PPT constraint in the case of $\widetilde{\mathcal R}_k$. Since $-\Id\leq\mathbb F\leq\Id$ and $-G_1\leq X^{\Gamma_{BR_B}}\leq G_1$, we have
\bb
\pm MY^{\Gamma_{R_B}}
=\pm\Tr_{AB}\!\left[(\mathbb F\otimes\Id_R)X^{\Gamma_{BR_B}}\right]
\leq\Tr_{AB}G_1\, .
\label{eq:spectator-contraction}
\ee
Indeed, this follows by taking the expectation on any vector on $R$ and using trace norm duality. Hence $MY,\Tr_{AB}G_1,\ldots,\Tr_{AB}G_k$ satisfy~\eqref{R_p_hierarchy}, including the final PPT constraint whenever imposed. By closure under tensor products~\cite[Eq.~(22)]{Brinster2026},
\bbb
(\Lambda\otimes\mathrm{id}_R)(X)=\frac{\rho}{M}\otimes MY
\eee
belongs to the corresponding output set. This proves $\leq$ in~\eqref{chi_subchannel_one_shot}.

For arbitrary $\varepsilon\in[0,1)$ it suffices to minimize the zero error expressions over $\Beps(\rho)$, and the effect of rounding vanishes after regularization. Thus the first equality in~\eqref{eq:subchannel-exact-costs} follows from the additivity of $E_{\chi,k-1}$~\cite[Proposition~S20]{LamiMeleRegula2024}. For the second, by~\eqref{all_channel_exact_costs}, \eqref{reference_set_inclusions} and weak additivity of $\EC{\PPT}^{\exact}$,
\bb
\EC{\PPT}^{\exact}(\rho)
\leq\frac1n E_{\kappa,k}(\rho^{\otimes n})
\leq\frac1n E_\kappa(\rho^{\otimes n})
\xrightarrow[n\to\infty]{}\EC{\PPT}^{\exact}(\rho)\, ,
\label{eq:subchannel-kappa-limit}
\ee
where we used~\eqref{all_channel_exact_costs} in the last step. Finally,~\eqref{eq:subchannel-chi-smooth} and~\eqref{eq:subchannel-kappa-smooth} follow directly from~\eqref{chi_subchannel_one_shot} and the definitions in~\eqref{smooth_regularization} and~\eqref{strong_converse_regularization}.
\end{proof}

\begin{remark}\label{rem:no-uniform-level}
For fixed $d_A,d_B$, the lower hierarchy of asymptotic zero error costs in~\eqref{eq:subchannel-exact-costs} converges at a finite depth~\cite{song2026secondlevelterminationpptentanglementcost,MeleSenLami2026SingleLetter}. However, there is no dimension-independent bound on the number of levels. Indeed, for every $r\geq3$, Brinster \textit{et al.}~\cite[Theorem~8 and Eq.~(C49)]{Brinster2026} construct a state $\rho_r$ such that $\chi_{r-2}(\rho_r)<\chi_{r-1}(\rho_r)$. Equality at two consecutive levels would imply equality at all subsequent ones~\cite[Eq.~(S142)]{LamiMeleRegula2024}. Thus
\bb
\EC{\mathcal R_1^{\leq}}^{\exact}(\rho_r)<\EC{\mathcal R_2^{\leq}}^{\exact}(\rho_r)<\cdots<\EC{\mathcal R_r^{\leq}}^{\exact}(\rho_r)\, .
\ee
\end{remark}

\subsection{Broadcast extensions and catalytic cost}\label{sec_catalysis}
For stating the following results, we collect the pairs $(\Ocal,E)$ used in the next sections into two families. Including all levels $k\geq1$, we write
\begin{align}
\Fcomp&\coloneqq\big\{(\LOCC,\ESN),\ (\SEP,\ESN),\ (\PPT,E_\kappa),\ (\mathcal R_k^{\leq},E_{\chi,k-1}),\ (\widetilde{\mathcal R}_k^{\leq},E_{\kappa,k})\big\}\, ,
  \label{eq:catalytic-classes}\\
\Fpres&\coloneqq\big\{(\NE,E_s^{\SEP}),\ (\DNE,E_s^{\SEP}),\ (\PPTp,E_s^{\PPT})\big\}\, .
  \label{eq:preserving-classes}
\end{align}
The physical distinction between these two classes is whether they preserve the set of free states when acting on subsystems; $\Fcomp$ does, while $\Fpres$ may not.
Crucially, for $(\Ocal,E)\in\Fcomp$,
\bb
 \Lambda\in\Ocal\quad\Longrightarrow\quad
 \Lambda\otimes\mathrm{id}_{A_0B_0}\in\Ocal
 \quad\text{for all }A_0,B_0\, .
 \label{identity_extension_property}
\ee
This can fail for every class in $\Fpres$. For instance, for $d_A=d_B\geq2$, the swap of $A$ and $B$ belongs to all three classes, but acting on two local Bell pairs $\Phi_{AA_0}\otimes\Phi_{BB_0}$ it creates two Bell pairs across $AA_0:BB_0$~\cite{ChitambarBeyondLOCC}.

In this Section, we will use this property of $\Fcomp$ to reuse a catalyst while retaining the outputs of previous runs, as done in \cite{AoPhilipStreltsov2026Equivalence}, thus the converses based on catalyst reuse will be proved for $(\Ocal,E)\in\Fcomp$. The results on standard and marginal dilution of Sections \ref{standard_ppt_cost_catalysis} apply to \textit{all} operations, i.e.
\bb
 (\Ocal,E)\in\Fcomp\cup\Fpres\, .
 \label{eq:ordinary-classes}
\ee
For every pair $(\Ocal,E)\in\Fcomp\cup\Fpres$, defined in~\eqref{eq:catalytic-classes} and~\eqref{eq:preserving-classes}, and every $0\leq\varepsilon<1$, we have
\bb
\big|\EC{\Ocal}^\varepsilon(\rho)-E^\varepsilon(\rho)\big|\leq2\, .
\label{eq:cost-gauge-gap}
\ee
For $(\Ocal,E)\in\Fcomp$, this follows from~\eqref{eq:sn-one-shot}, \eqref{one_shot_kappa_gap} and Theorem~\ref{hierarchy_subchannel_costs_thm}. For $\NE$ and $\PPTp$, we can use~\eqref{robust_integer} and $\big|\log\lceil1+x\rceil-\log(1+2x)\big|\leq1$ for $x\geq0$. For $\DNE$, also use~\eqref{cost_NE_vs_DNE}. In particular,
\bb
 \EC{\Ocal}^{\exact}=\reg{E},\qquad
 \EC{\Ocal}=\usreg{E},\qquad
 \ECsc{\Ocal}=\lsreg{E}\, .
\label{eq:cost-gauges}
\ee

We now allow Alice and Bob to borrow a state $\tau$, which they must return exactly, possibly correlated with the output. For $(\Ocal,E)\in\Fcomp$, we shall see that the ordinary regularization in the first equality of~\eqref{eq:cost-gauges} is then replaced by the broadcast regularization.

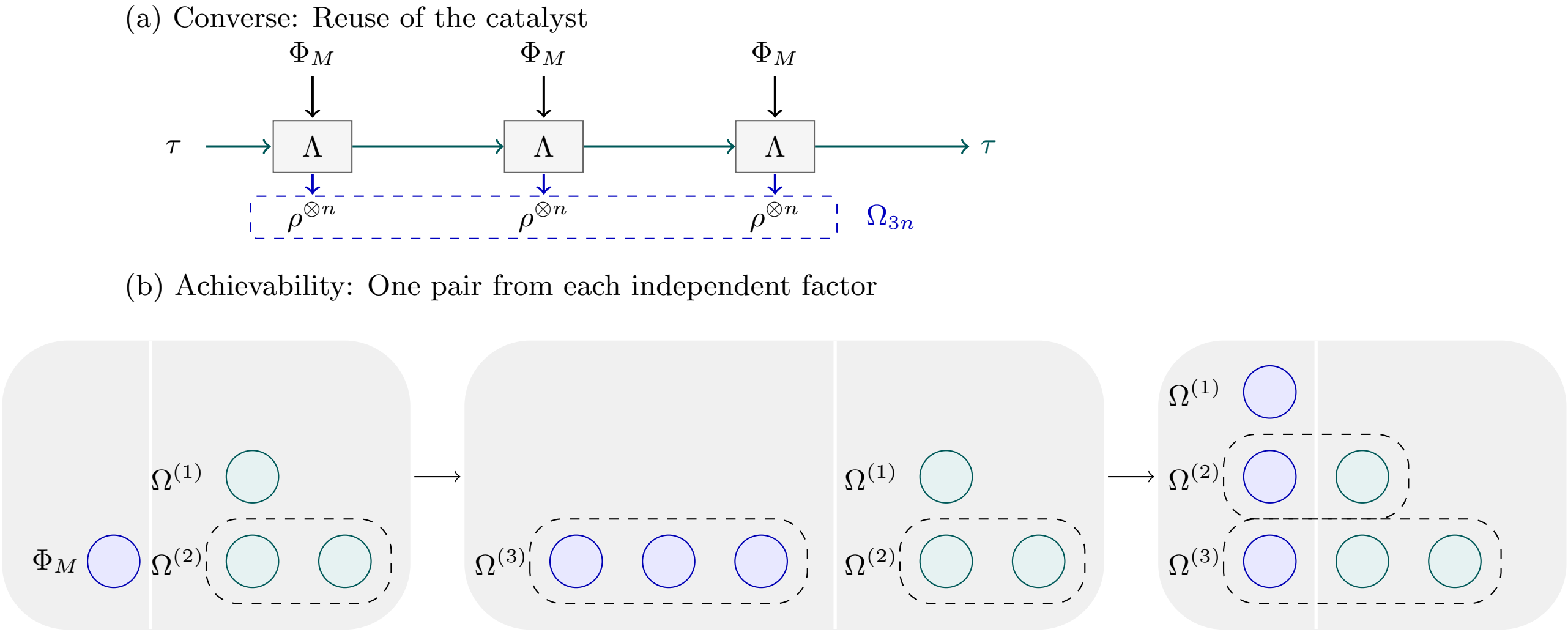
\begin{figure}[tb]
\centering
\begin{tikzpicture}[x=1cm,y=.61cm,font=\small,
 wire/.style={->,line width=.75pt}, cat/.style={wire,teal!70!black},
 emitted/.style={wire,blue!75!black}, block/.style={draw=black!60,fill=black!4,minimum width=.85cm,minimum height=.56cm},
 group/.style={draw=blue!75!black,dashed,rounded corners=2pt},
 system/.style={circle,draw=blue!70!black,fill=blue!9,inner sep=.2cm},
 catalyst/.style={circle,draw=teal!70!black,fill=teal!10,inner sep=.2cm}
 ]
\node[anchor=west] at (0,6.65) {(a) Converse: Reuse of the catalyst};
\node at (.65,4.4) {$\tau$};
\draw[cat] (1,4.4) -- (1.7,4.4);
\node[block] (a) at (2.15,4.4) {$\Lambda$};
\node[block] (b) at (4.65,4.4) {$\Lambda$};
\node[block] (c) at (7.15,4.4) {$\Lambda$};
\draw[cat] (a.east)--(b.west); \draw[cat] (b.east)--(c.west);
\draw[cat] (c.east)--(9.25,4.4) node[right] {$\tau$};
\foreach \x in {2.15,4.65,7.15}{
 \draw[wire] (\x,5.65) node[above] {$\Phi_M$} -- (\x,4.91);
 \draw[emitted] (\x,3.91) -- (\x,3.55);
 \node at (\x,3.15) {$\rho^{\otimes n}$};
}
\draw[group] (1.48,2.77) rectangle (7.82,3.52);
\node[blue!75!black,anchor=west] at (8.02,3.15) {$\Omega_{3n}$};
\node[anchor=west] at (0,1.9) {(b) Achievability: One pair from each independent factor};

  \definecolor{bg}{HTML}{f0f0f0}
  \definecolor{mild}{HTML}{ffffff}

  \begin{scope}[xscale=1,yscale=1.5,yshift=-1.2cm]
  \begin{scope}[]
    \draw[bg, fill, rounded corners=20] (-1.2, -0.8) rectangle +(4.4, 3.4);
    \draw[mild, line width=1] (0.4, -0.8) -- +(0, 3.4);

    \node[system] at (0, 0) {};

    \foreach \x/\y in {1.5/1, 1.5/0, 2.5/0}
    \node[catalyst] at (\x, \y) {};

    \draw (-0.25, 0) node[anchor=east] {$\Phi_M$};
    \draw (1.5-0.4, 0) node[anchor=east] {$\Omega^{(2)}$};
    \draw (1.5-0.4, 1) node[anchor=east] {$\Omega^{(1)}$};

    \draw[dashed, rounded corners=10] (1, -0.5) rectangle +(2, 1);
  \end{scope}

  \begin{scope}[xshift=5cm]

    \draw[bg, fill, rounded corners=20] (-1.2, -0.8) rectangle +(6.9, 3.4);
    \draw[mild, line width=1] (2.8, -0.8) -- +(0, 3.4);

    \foreach \x in {0,1,2}
    \node[system] at (\x, 0) {};

    \foreach \x/\y in {4/1, 4/0, 5/0}
    \node[catalyst] at (\x, \y) {};

    \draw (-0.4, 0) node[anchor=east] {$\Omega^{(3)}$};
    \draw (4-0.4, 0) node[anchor=east] {$\Omega^{(2)}$};
    \draw (4-0.4, 1) node[anchor=east] {$\Omega^{(1)}$};

    \draw[dashed, rounded corners=10] (4-0.5, -0.5) rectangle +(2, 1);
    \draw[dashed, rounded corners=10] (-0.5, -0.5) rectangle +(3, 1);
  \end{scope}

  \begin{scope}[xshift=12.5cm]

    \draw[bg, fill, rounded corners=20] (-1.2, -0.8) rectangle +(4.4, 3.4);
    \draw[mild, line width=1] (0.5, -0.8) -- +(0, 3.4);

    \foreach \y in {0,1,2}
    \node[system] at (0, \y) {};

    \foreach \x/\y in {1/0, 1/1, 2/0}
    \node[catalyst] at (\x, \y) {};

    \draw (-0.4, 0) node[anchor=east] {$\Omega^{(3)}$};
    \draw (-0.4, 1) node[anchor=east] {$\Omega^{(2)}$};
    \draw (-0.4, 2) node[anchor=east] {$\Omega^{(1)}$};

    \draw[dashed, rounded corners=10] (-0.5, -0.5) rectangle +(3, 1);
    \draw[dashed, rounded corners=10] (-0.5, 0.5) rectangle +(2, 1);
  \end{scope}

  \draw[->] (3.25, 1) -- +(0.5, 0);
  \draw[->] (10.75, 1) -- +(0.5, 0);
  \end{scope}
\end{tikzpicture}
\caption{Exact catalytic dilution. In (a), three successive uses return the same catalyst marginal (green line). Each emitted block has marginal $\rho^{\otimes n}$. The dashed outline groups them into a single, possibly correlated, $3n$-pair broadcast extension $\Omega_{3n}$. In (b), we show the catalytic protocol for exact dilution of $\rho^{\otimes m}$ at cost $\EC{\Ocal}^{\exact}(\Omega)$ for $m=3$, where $\Omega^{(3)}=\Omega$. The system is on the left (blue) and the catalyst on the right (green).}
\label{fig:exact-catalytic-protocol}
\end{figure}

\begin{theorem}\label{exact_cc_thm}
For every pair $(\Ocal,E)\in\Fcomp$,
\bb
\ECc{\Ocal}^{\exact}(\rho)=(\EC{\Ocal}^{\exact})^{\infty,b}(\rho)=\breg{E}(\rho).
\label{exact_cc}
\ee
In particular, $\ECc{\PPT}^{\exact}=\breg{E_\kappa}=\breg{E_{\kappa,q}}$ for every $q\geq1$.
\end{theorem}
\begin{proof}
\textit{Converse.} Following the recycling argument of Refs.~\cite{Ganardi2026Exact,GanardiKondraStreltsov2024}, reuse an exact catalytic protocol $s$ times, supplying a fresh $\Phi_M$ each time, as in Fig.~\ref{fig:exact-catalytic-protocol}(a). On each use, the system $S$ comprises $n$ pairs and
\bb
\Phi_M\otimes\tau \xrightarrow{\ \Lambda\ }\omega_{SC},\qquad \omega_S=\rho^{\otimes n},\qquad \omega_C=\tau.\label{eq:sm-127}
\ee
We can keep all the earlier outputs while applying $\Lambda$ to the fresh input and the catalyst. Indeed, the marginal on the latter two systems is always $\Phi_M\otimes\tau$. Hence even a subchannel succeeds with probability one and leaves the joint marginal of the earlier outputs unchanged. To see the latter assertion, complete the subchannel to an instrument. The failure branch is positive and has trace zero, so it vanishes. Complete preservation ensures that each use of the subchannel with the earlier outputs present is still allowed.

Discard the catalyst and uniformly permute the $sn$ pairs by LOCC, obtaining $\Omega_{sn}\in\Bc_{sn}(\rho)$. By monotonicity and subadditivity,
\bb
sn \breg{E}(\rho)\leq E(\Omega_{sn})\leq E(\Phi_M^{\otimes s}\otimes\tau)\leq s\log M+E(\tau).
\label{eq:sm-128}
\ee
For a preserving subchannel, monotonicity here follows by applying it to the input divided by its $\chi_{k-1}$ or $\kappa_k$ value. Dividing by $sn$ and letting $s\to\infty$ for this fixed protocol, we have $\breg{E}(\rho)\leq (\log M)/n$. Minimizing over protocols proves the converse.

\textit{Achievability.} We extend the two-output protocol of Ref.~\cite{Ganardi2026Exact}. Choose an $m$-pair broadcast extension $\Omega\in\Bc_m(\rho)$ and write its marginals as
\bb
\Omega^{(m)}=\Omega,\qquad \Omega^{(j)}=\Tr_{j+1,\ldots,m}\Omega,\qquad \Omega^{(1)}=\rho,\qquad \Omega^{(0)}=1\, .\label{eq:sm-129}
\ee
Using the zero error dilution protocol, prepare a fresh copy of $\Omega$, and borrow the catalyst
\bbb
\tau=\bigotimes_{j=1}^{m-1}\Omega^{(j)}\, .
\eee
From each independent factor emit one pair, which is $\rho$ by definition, and retain the rest. After this local relabeling, which we denote by $\simeq$ below, one obtains:
\bb
\bigotimes_{j=1}^{m}\Omega^{(j)} \simeq \omega_{SC},\qquad \omega_S=\rho^{\otimes m},\qquad \omega_C=\bigotimes_{j=1}^{m}\Omega^{(j-1)}=\tau\, .\label{eq:sm-130}
\ee
Figure~\ref{fig:exact-catalytic-protocol}(b) illustrates the full protocol for $m=3$. In the $s$-shot setting, we can exactly prepare $\Omega^{\otimes s}$, and by definition of the exact cost this gives
\bb
\ECc{\Ocal}^{\exact}(\rho)\le\lim_{s\to\infty}\frac{\EC{\Ocal}^0(\Omega^{\otimes s})}{ms} =\frac{\EC{\Ocal}^{\exact}(\Omega)}{m}.\label{eq:sm-131}
\ee
For an arbitrary output length $n$, use $\lceil n/m\rceil$ repetitions and discard the excess pairs. Minimizing over $\Omega$ and $m$ and applying Lemma~\ref{basic_prop}\,\ref{it_commute} to~\eqref{eq:cost-gauges} gives~\eqref{exact_cc}. Finally, $\EC{\PPT}^{\exact}\leq E_{\kappa,q}\leq E_\kappa$ and Lemma~\ref{basic_prop}\,\ref{it_lower} give the last claim.
\end{proof}
For instance, the only $m$-pair broadcast extension of a pure state $\psi$ is $\psi^{\otimes m}$. Hence, if the Schmidt probabilities $\boldsymbol\lambda$ of $\psi$ have rank $r$,~\eqref{pure_schmidt_entropy} and~\eqref{exact_cc} give
\bb
 \ECc{\LOCC}^{\exact}(\psi)=\ECc{\SEP}^{\exact}(\psi)=\log r\, ,\qquad
 \ECc{\PPT}^{\exact}(\psi)=H_{1/2}(\boldsymbol\lambda)\, .
\label{eq:pure-exact-catalysis}
\ee
Both quantities exceed the ordinary cost $H(\boldsymbol\lambda)$~\cite{BennettPure1996,Rains2001SDP} whenever the nonzero Schmidt probabilities are not all equal.

Moreover, by Theorem~\ref{convexity_thm}, the zero error catalytic cost is \textit{convex} for each of the classes in~\eqref{eq:catalytic-classes}. This answers the question posed in Ref.~\cite[Sec.~IV]{Ganardi2026Exact} for these operations. The ordinary zero error cost need not be convex, as in the case of states with nonnegative binegativity \cite{AudenaertPlenioEisert2003, Plenio_2005}.

The converse uses~\eqref{identity_extension_property} to retain the earlier outputs, so it need not apply to the classes in $\Fpres$.

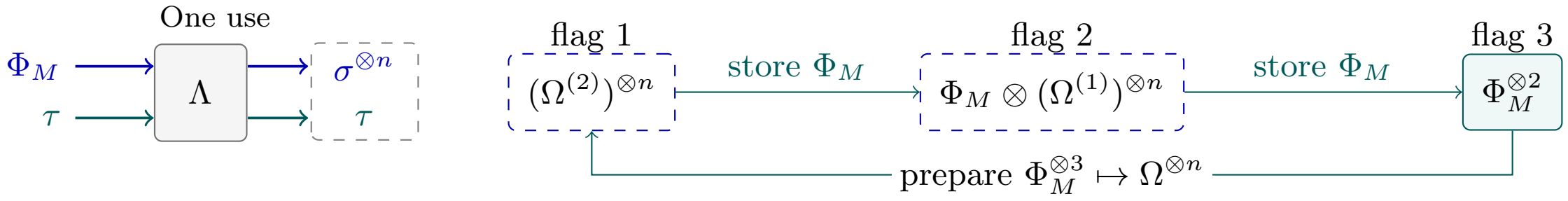
\begin{figure}[tb]
\centering
\begin{tikzpicture}[x=1cm,y=.61cm,font=\small]
\begin{scope}[xshift=-5.68cm]
  \node[font=\footnotesize] at (2.12,1.17) {One use};
  \draw[draw=black!55,fill=black!4,rounded corners=2pt] (1.55,-.76) rectangle (2.42,.74);
  \node at (1.98,0) {$\Lambda$};
  \foreach \y/\ink/\instate/\outstate in {
    .40/{blue!70!black}/{\Phi_M}/{\sigma^{\otimes n}},
    -.40/{teal!70!black}/{\tau}/{\tau}}{
    \node[anchor=east,text=\ink] at (.78,\y) {$\instate$};
    \draw[->,draw=\ink,line width=.7pt] (.80,\y)--(1.54,\y);
    \draw[->,draw=\ink,line width=.7pt] (2.43,\y)--(3.00,\y);
    \node[text=\ink] at (3.53,\y) {$\outstate$};
  }
  \draw[dashed,draw=black!50,rounded corners=2pt] (3.03,-.74) rectangle (4.04,.76);
\end{scope}
\foreach \x/\flag in {0/1,4.35/2,8.7/3}{
 \node at (\x,.85) {flag $\flag$};
}
\node[draw=blue!70!black,dashed,rounded corners=2pt,inner sep=5pt] (a) at (0,0) {$(\Omega^{(2)})^{\otimes n}$};
\node[draw=blue!70!black,dashed,rounded corners=2pt,inner sep=5pt] (b) at (4.35,0) {$\Phi_M\otimes(\Omega^{(1)})^{\otimes n}$};
\node[draw=teal!70!black,fill=teal!6,rounded corners=2pt,inner sep=5pt] (c) at (8.7,0) {$\Phi_M^{\otimes2}$};
\draw[->,teal!70!black] (a.east)--(b.west) node[midway,above] {store $\Phi_M$};
\draw[->,teal!70!black] (b.east)--(c.west) node[midway,above] {store $\Phi_M$};
\draw[->,teal!70!black] (c.south)--(8.7,-1.28)--(0,-1.28)--(a.south);
\node[fill=white,inner sep=2pt] at (4.35,-1.28) {prepare $\Phi_M^{\otimes3}\mapsto\Omega^{\otimes n}$};
\end{tikzpicture}
\caption{Marginal-to-catalytic dilution with three equally likely flag values. The small circuit on the left shows the two marginals of one use. The nodes on the right show the catalyst in each branch. Every transition consumes one fresh $\Phi_M$ and emits one block with marginal $\sigma^{\otimes n}$. In the first two branches, the emitted block comes from a stored broadcast extension (dashed outline). In the third branch, we use the fresh and stored inputs to prepare three blocks, emit one, and return the other two to the first node. A cyclic shift preserves the uniform flag.}
\label{fig:cyclic-catalyst-protocol}
\end{figure}

We recall the marginal-to-catalytic construction of Refs.~\cite{GanardiKondraStreltsov2024,AoPhilipStreltsov2026Equivalence} in the notation of~\eqref{eq:catalytic-classes}.
\begin{lemma}\label{ppt_catalytic_marginal_prop}\label{approx_cc_smoothing_thm}
For every pair $(\Ocal,E)\in\Fcomp$,
\bb
\ECc{\Ocal}(\rho)=\ECm{\Ocal}(\rho)=(\cl\breg{E})(\rho)\, .
\label{approx_cc_smoothing}
\ee
\end{lemma}
\begin{proof}
First, observe that for every $\varepsilon\in[0,1)$,
\bb
\lim_{m\to\infty}\frac1m \ECm{\Ocal}^{\varepsilon,(m)}(\rho) =\inf_{\sigma\in\Beps(\rho)}\breg{E}(\sigma).
\label{eq:fixed-radius-marginal}
\ee
Indeed, symmetrizing the output of any $\varepsilon$-error marginal protocol gives $\Omega\in\Bc_m(\sigma)$, where $\sigma\in\Beps(\rho)$ by concavity of the fidelity. Thus
\bb
\frac{\log M}{m} \geq \frac{E(\Omega)}{m} \geq \breg{E}(\sigma),
\ee
proving $\geq$. Conversely, fix $\sigma\in\Beps(\rho)$ and $\Omega\in\Bc_m(\sigma)$. Preparing $\Omega^{\otimes\ell}$ exactly gives marginal error at most $\varepsilon$ on $m\ell$ pairs. Hence, by~\eqref{marginal_subadditivity},
\bb
\lim_{n\to\infty}\frac1n \ECm{\Ocal}^{\varepsilon,(n)}(\rho)\leq\lim_{\ell\to\infty}\frac{\EC{\Ocal}^0(\Omega^{\otimes\ell})}{m\ell}=\frac{\EC{\Ocal}^{\exact}(\Omega)}m\, .
\ee Taking the infimum over $\Omega$, $m$ and $\sigma$ and using~\eqref{exact_cc} proves $\leq$. Taking $\varepsilon\to0$ in~\eqref{eq:fixed-radius-marginal} and using~\eqref{eq:lsc-definition} proves the second equality in \eqref{approx_cc_smoothing}. For the first, we follow the converse proof of Theorem~\ref{exact_cc_thm}: recycling a catalyst from an $\varepsilon$-accurate protocol gives each individual pair at error at most $\varepsilon$. Since preparing the catalyst once costs finitely many ebits, which vanish per pair as the number of repetitions grows, we get
\bb
\ECm{\Ocal}(\rho)\leq \ECc{\Ocal}(\rho).
\ee Conversely, fix $n\geq1$ and $\varepsilon\in(0,1)$, and choose $M$ such that
\bb
\frac{\log M}{n}>\ECm{\Ocal}(\rho)\, .
\label{eq:sm-136}
\ee
Choose $\delta\in(0,1)$ small enough that $(1-\delta^2)^n\geq1-\varepsilon^2$. By~\eqref{marginal_cost_def} and~\eqref{marginal_subadditivity},
\bb
\inf_{m\geq1}\frac1m \ECm{\Ocal}^{\delta,(m)}(\rho)
\leq \ECm{\Ocal}(\rho)<\frac{\log M}{n}\, .
\ee
Hence, for some $m$, after symmetrizing the output we have
\bb
\Phi_{M_m}\xrightarrow{\ \Ocal\ }\Omega\in\Bc_m(\sigma),\qquad \sigma\in\Ball{\delta}(\rho),\qquad
\frac{\log M_m}{m}<\frac{\log M}{n}\, .
\label{eq:sm-137}
\ee
Since $M_m^n\leq M^m$, Alice and Bob can convert $\Phi_M^{\otimes m}$ into $\Phi_{M_m}^{\otimes n}$ by LOCC and hence prepare $\Omega^{\otimes n}$. For each $j=1,\ldots,m$, group the $j$th pair from each of the $n$ independent copies of $\Omega$ into one block; each block then has marginal $\sigma^{\otimes n}$. To obtain one such block from a single $\Phi_M$, write $\Omega^{(j)}$ as in~\eqref{eq:sm-129} and take the catalyst
\bb
\tau=\frac1m\sum_{j=1}^m\Phi_M^{\otimes(j-1)}\otimes(\Omega^{(m-j)})^{\otimes n}\otimes\proj{j}_K\, .
\label{ppt_cyclic_catalyst}
\ee
We pad unused registers with local pure states. The protocol starts with Alice reading the flag $K$ and communicating its value to Bob:\begin{itemize}
    \item If $j<m$, they store the fresh $\Phi_M$ and output the last block of $(\Omega^{(m-j)})^{\otimes n}$.
    \item If $j=m$, they use the $m$ copies of $\Phi_M$ to prepare $\Omega^{\otimes n}$ and again output the last block.
\end{itemize}
For completely preserving subchannels, taking diagonal blocks in Alice's flag basis in~\eqref{R_p_hierarchy} gives a chain for each branch, with terminal traces summing to at most one. By homogeneity, applying the corresponding subchannels and summing the output chains preserves all constraints, also in the presence of auxiliary systems.

In either case, the remaining systems are in precisely the state corresponding to the next flag value (modulo $m$). Since the flag is uniform, the cyclic shift returns $\tau$ exactly (see Fig.~\ref{fig:cyclic-catalyst-protocol}). In every branch, the output has error
\bb
\PD(\sigma^{\otimes n},\rho^{\otimes n})=\sqrt{1-F(\sigma,\rho)^{2n}}
\leq\sqrt{1-(1-\delta^2)^n}\leq\varepsilon\, .
\label{ppt_cyclic_joint_error}
\ee Thus $\ECc{\Ocal}^\varepsilon(\rho^{\otimes n})\leq\log M$ for every $M$ satisfying~\eqref{eq:sm-136}. In particular, taking $M=\lfloor 2^{n\ECm{\Ocal}(\rho)}\rfloor+1$ gives
\bb
\ECc{\Ocal}^\varepsilon(\rho^{\otimes n})\leq\log M\leq n\ECm{\Ocal}(\rho)+1\, .
\ee
Dividing by $n$ and letting first $n\to\infty$ and then $\varepsilon\to0$ proves the reverse inequality.
\end{proof}

\subsection{From broadcast extensions to ordinary dilution}\label{standard_ppt_cost_catalysis}

Given an $m$-pair broadcast extension $\Omega \in \Bc_m(\rho)$, we want to prepare independent copies of $\rho$ at rate $E(\Omega)/m$. Preparing many copies of $\Omega$ gives the correct one-pair marginals, but each group of $m$ pairs can remain correlated. To estimate the effect of those correlations, let Alice and Bob append $k$ copies of $\Omega$ to $s$ independent copies of $\rho$ and uniformly permute the pairs. The resulting state is
\bb
r = km,\qquad n = s + r,\qquad \rho_n^{(k)} = \mathcal{S}_n\big(\rho^{\otimes s} \otimes \Omega^{\otimes k}\big) .
\label{broadcast_almost_iid}
\ee
We choose the number $k$ of extensions proportional to the number $s$ of independent copies of $\rho$,
\bb
k = \lfloor\delta s\rfloor\, ,
\label{broadcast_defect_fraction}
\ee
where $\delta > 0$ is a free parameter.
This is the symmetrized version of an $\binom{n}{r}$-almost-i.i.d.\ state of Mazzola, Sutter and Renner~\cite[Example~2.2]{MSRalmostIID} (see also Ref.~\cite[Example~14]{GirardiDePalmaLami2026}), where the $r$ defect positions contain $k$ independent $m$-pair broadcast extensions of $\rho$. It is known that $\rho_n^{(k)}$ and $\rho^{\otimes n}$ are close in Wasserstein distance~\cite{GirardiDePalmaLami2026}, but here we can even bound their purified distance, because $\Omega$ is supported on $P_m$ and its one-pair marginals coincide with those of $\rho^{\otimes m}$. This is not true for almost-i.i.d.\ states in general, as they can even be orthogonal.

To this end we use the relation between fidelity and collision relative entropy. Recall that for states $\omega,\tau$ with $\supp\omega \subseteq \supp\tau$, the sandwiched R\'enyi divergence of order $\alpha \in [1/2,1) \cup (1,\infty)$ is defined as~\cite{MuellerLennert2013,WildeWinterYang2014}
\bbb
\widetilde{D}_\alpha(\omega\|\tau) \coloneqq \frac{1}{\alpha - 1}\log\Tr\left[\left(\tau^{\frac{1 - \alpha}{2\alpha}}\omega\,\tau^{\frac{1 - \alpha}{2\alpha}}\right)^\alpha\right] .
\eee
Here, all inverses and negative powers are taken on the support of $\tau$. The divergence is nondecreasing in its order $\alpha$~\cite[Theorem~7]{MuellerLennert2013}. In particular, taking orders $1/2$ and $2$ gives
\bbb
-\log F(\omega,\tau)^2 = \widetilde{D}_{1/2}(\omega\|\tau) \leq \widetilde{D}_2(\omega\|\tau) = \log\Tr\left[\left(\tau^{-1/4}\omega\tau^{-1/4}\right)^2\right] .
\eee
The quantity on the right is the \textit{collision relative entropy}~\cite{BeigiGohari2014}, and it bounds the purified distance as
\bb
\PD(\omega,\tau)^2 \leq 1 - 2^{-\widetilde{D}_2(\omega\|\tau)} \leq 2^{\widetilde{D}_2(\omega\|\tau)} - 1\, .
\label{purified_distance_collision_bound}
\ee
To state the next lemma, let $\Omega^{(j)}$ denote the marginal of $\Omega \in \Bc_m(\rho)$ on any $j$ pairs. Put $q_0 = 1$ and define, for $1 \leq j \leq m$,
\bb
q_j &\coloneqq 2^{\widetilde{D}_2(\Omega^{(j)}\|\rho^{\otimes j})}
\label{broadcast_marginal_collision}
\ee
In particular, $q_1=1$ by the broadcast condition. As we shall see, this means that in computing the collision relative entropy, only overlaps of at least two positions contribute to the error.

\begin{lemma}\label{almost_iid_distance_lemma}
Let $\Omega \in \Bc_m(\rho)$ and set
\bb
c_\Omega \coloneqq 2\binom{m}{2}\sqrt{q_m - 1}\, .
\label{broadcast_distance_constant}
\ee
For every $s \geq 1$ and $k \geq 1$, with $n = s + km$ and $k\leq \delta s$, the state in~\eqref{broadcast_almost_iid} satisfies
\bb
\PD(\rho_n^{(k)},\rho^{\otimes n}) \leq \frac{c_\Omega k}{s + m} \leq \delta c_\Omega\, .
\label{broadcast_blurring_distance}
\ee
\end{lemma}
\begin{proof}
We first prove the result for a single extension, i.e., $k = 1$ and $n = s + m$. After symmetrization, inside the state $\rho_n^{(1)}$ the $m$ defect positions form a uniformly random subset $S \subset [n]$ with $|S| = m$. Explicitly,
\bb
\rho_n^{(1)} = \binom{n}{m}^{-1}\sum_{S \subseteq [n],|S| = m}\Omega_S \otimes \bigotimes_{j \notin S}\rho_j\, ,
\label{one_broadcast_placement}
\ee
where $\Omega_S$ denotes a copy of $\Omega$ on the $m$ pairs indexed by $S$. For independent uniform subsets $S,T$ of this size, put $I=S\cap T$ and $i=|I|$. In evaluating the collision relative entropy we may restrict all operators to the support of $\rho^{\otimes n}$. Then
{\small\allowdisplaybreaks[1]
\begin{align}
2^{\widetilde{D}_2(\rho_n^{(1)}\|\rho^{\otimes n})} &= \Tr\big[\rho_n^{(1)}\big(\rho^{-1/2}\big)^{\otimes n}\rho_n^{(1)}\big(\rho^{-1/2}\big)^{\otimes n}\big] \nonumber\\
&= \binom{n}{m}^{-2}\sum_{S \subseteq [n],|S| = m}\sum_{T \subseteq [n],|T| = m}\Tr\left[\left(\Omega_S \otimes \bigotimes_{j \notin S}\rho_j\right)\big(\rho^{-1/2}\big)^{\otimes n}\left(\Omega_T \otimes \bigotimes_{j \notin T}\rho_j\right)\big(\rho^{-1/2}\big)^{\otimes n}\right] \nonumber\\
&= \binom{n}{m}^{-2}\sum_{S \subseteq [n],|S| = m}\sum_{T \subseteq [n],|T| = m}\Tr\left[\left(\Omega_S \otimes \bigotimes_{j \notin S}\rho_j\right)\left[\left(\pqty{\bigotimes_{j \in T}\rho_j^{-1/2}}\Omega_T\pqty{\bigotimes_{j \in T}\rho_j^{-1/2}}\right) \otimes \bigotimes_{j \notin T}\Id_j\right]\right] \nonumber\\
&= \binom{n}{m}^{-2}\sum_{S \subseteq [n],|S| = m}\sum_{T \subseteq [n],|T| = m}\Tr\left[\left(\Tr_{S \setminus T}\Omega_S \otimes \bigotimes_{j \in T \setminus S}\rho_j\right)\left(\bigotimes_{j \in T}\rho_j^{-1/2}\Omega_T\bigotimes_{j \in T}\rho_j^{-1/2}\right)\right] \label{broadcast_collision_expansion}\\
&= \binom{n}{m}^{-2}\sum_{S \subseteq [n],|S| = m}\sum_{T \subseteq [n],|T| = m}\Tr\left[\left(\bigotimes_{j \in I}\rho_j^{-1/2}\Tr_{S \setminus T}\Omega_S\bigotimes_{j \in I}\rho_j^{-1/2} \otimes \bigotimes_{j \in T \setminus S}\Id_j\right)\Omega_T\right] \nonumber\\
&= \binom{n}{m}^{-2}\sum_{S \subseteq [n],|S| = m}\sum_{T \subseteq [n],|T| = m}\Tr\left[\left(\bigotimes_{j \in I}\rho_j^{-1/2}\Tr_{S \setminus T}\Omega_S\bigotimes_{j \in I}\rho_j^{-1/2}\right)\Tr_{T \setminus S}\Omega_T\right] \nonumber\\
&= \mathbb{E}_{S,T}\Tr\left[\big(\Tr_{S \setminus T}\Omega_S\big)\big(\rho^{-1/2}\big)^{\otimes i}\big(\Tr_{T \setminus S}\Omega_T\big)\big(\rho^{-1/2}\big)^{\otimes i}\right] \nonumber\\
&= \mathbb{E}_{S,T}\Tr\left[\left((\rho^{-1/4})^{\otimes i}\Omega^{(i)}(\rho^{-1/4})^{\otimes i}\right)^2\right] . \nonumber
\end{align}}
Here we traced out the pairs outside $I$ and used permutation invariance of $\Omega$ in the last equality. Recalling~\eqref{broadcast_marginal_collision}, we have obtained
\bb
2^{\widetilde{D}_2(\rho_n^{(1)}\|\rho^{\otimes n})} &= \mathbb{E}_{S,T}[q_i]\\
&= \sum_{i = \max\{0,2m - n\}}^m \frac{\binom{m}{i}\binom{n - m}{m - i}}{\binom{n}{m}}\,q_i\\
&= 1 + \sum_{i = \max\{2,2m - n\}}^m \frac{\binom{m}{i}\binom{n - m}{m - i}}{\binom{n}{m}}\,(q_i - 1)\\
&\leq 1 + (q_m - 1)\frac{\binom{m}{2}^2}{\binom{n}{2}}\, ,
\label{broadcast_collision_bound}
\ee
where we used data processing of $\widetilde D_2$ under partial trace, which gives $q_i\leq q_m$, and
\bbb
 \mathbb P[|S\cap T|\geq 2]\leq\mathbb E\binom{|S\cap T|}{2}
 =\binom m2\frac{\binom m2}{\binom n2}.
\eee
Indeed, each of the $\binom m2$ pairs of positions in $S$ is also contained in $T$ with probability $\binom m2/\binom n2$. By~\eqref{purified_distance_collision_bound} we obtain
\bb
\PD(\rho_n^{(1)},\rho^{\otimes n}) \leq \frac{c_\Omega}{n}\, ,
\label{single_broadcast_distance}
\ee
with $c_\Omega$ as in~\eqref{broadcast_distance_constant}. Consider the quantum channel $\Acal_m^{(1)}$ that appends one copy of $\Omega$ and symmetrizes. Then
\bb
\Acal_m^{(1)}(\rho_{n - m}^{(k - 1)}) = \rho_n^{(k)},\qquad \Acal_m^{(1)}(\rho^{\otimes(n - m)}) = \rho_n^{(1)}\, .
\label{broadcast_append_channel}
\ee
For $k \geq 2$ we therefore obtain
\bbb
\PD(\rho_n^{(k)},\rho^{\otimes n}) &\leq \PD(\rho_n^{(k)},\rho_n^{(1)}) + \PD(\rho_n^{(1)},\rho^{\otimes n})\\
&\leq \PD(\rho_{n - m}^{(k - 1)},\rho^{\otimes(n - m)}) + \frac{c_\Omega}{n}\, .
\eee
Iterating at lengths $s + km,s + (k - 1)m,\ldots,s + m$ gives
\bb
\PD(\rho_n^{(k)},\rho^{\otimes n}) \leq c_\Omega\sum_{j = 1}^k\frac{1}{s + jm} \leq \frac{c_\Omega k}{s + m}\, ,
\label{broadcast_iterated_distance}
\ee
concluding the proof.
\end{proof}

The next two lemmas give the finite-block estimate needed to pass from the almost-i.i.d.\ state in~\eqref{broadcast_almost_iid} to ordinary dilution. In the following, we let
\bb
E\in\{E_{\chi,p},E_{\kappa,q},E_s^{\SEP},E_s^{\PPT}, \ESN\}\, ,\qquad E=\log g\, ,
\label{eq:block-measures}
\ee
where $p\geq0$ and $q\geq1$. Fix $s\geq1$, $\eta\in(0,1/\sqrt2)$ and let
\bb
\xi_s\in\Ball{\eta}(\rho^{\otimes s})\, ,\qquad E(\xi_s)=E^\eta(\rho^{\otimes s})\, .
\label{finite_block_minimizer}
\ee
Unless $\xi_s=\rho^{\otimes s}$, the purified distance between $\xi_s^{\otimes\ell}$ and $\rho^{\otimes s\ell}$ tends exponentially to one. We shall instead construct a state $\widehat\rho_\ell$ whose distance from $\rho^{\otimes s\ell}$ tends exponentially to zero. Let $p_s\coloneqq\PD(\xi_s,\rho^{\otimes s})^2\leq\eta^2$, and consider a purification $\ket{0}$ of $\xi_s$ on a sufficiently large reference system $R^s$. By Uhlmann's theorem~\cite{Uhlmann1976} we can choose a purification $\ket{\psi}$ of $\rho^{\otimes s}$ such that
\bb
\ket{\psi}=\sqrt{1-p_s}\ket{0}+\sqrt{p_s}\ket{1}\, ,
\label{finite_block_purification}
\ee
where $\ket{1}$ is a normalized vector orthogonal to $\ket{0}$. Fixing $t \in (\eta^2, 1/2)$, in the expansion of $\ket{\psi}^{\otimes\ell}$ we keep only the binary words $\mathbf x=x_1\cdots x_\ell$ with at most $\ell t$ ones. Normalizing and tracing out the reference system gives
\bb
\ket{\widehat\psi_\ell}=\sum_{|\mathbf x|\leq\ell t}a_{\mathbf x}\ket{\mathbf x}\, ,\qquad
\widehat\rho_\ell=\Tr_{R^{s\ell}}\proj{\widehat\psi_\ell}\, ,
\label{retained_word_vector}
\ee
where $\ket{\mathbf x}=\ket{x_1}\otimes\cdots\otimes\ket{x_\ell}$ and $a_{\mathbf x}$ is given in~\eqref{eq:binary-amplitude} with $n=\ell$ and $q=p_s$. Since $|\langle\psi^{\otimes\ell}|\widehat\psi_\ell\rangle|^2=w_\ell$ as in~\eqref{eq:retained-weight}, by monotonicity of the purified distance under partial trace and~\eqref{eq:binary-occupation-tail},
\bb
\PD(\widehat\rho_\ell,\rho^{\otimes s\ell})\leq\sqrt{1-w_\ell}\leq 2^{-\ell d_2(t\Vert\eta^2)/2}\, ,
\label{retained_word_error}
\ee
where we used $p_s\leq\eta^2<t$. If $p_s=0$ we simply have $\widehat\rho_\ell=\rho^{\otimes s\ell}$.

\begin{lemma}\label{finite_block_ppt_lemma}
With the notation of~\eqref{finite_block_minimizer}--\eqref{retained_word_vector}, let $E = \log g$, where $g$ extends to a nonnegative positive homogeneous function on Hermitian operators satisfying the following properties:\begin{enumerate}
    \item \textbf{Permutation-Invariance}: for all Hermitian $X\in \mathcal{L}(A^nB^n)$:\begin{equation}
    \label{eq:g-perm-inv}
        g(X) = g (U_\pi X U_\pi^\dagger), \qquad \forall \pi \in \mathfrak{S}_n.
    \end{equation}
    \item \textbf{Triangle Inequality}: for all Hermitian $X, Y \in \mathcal{L}(AB)$\bb
g(X+Y)\leq g(X)+g(Y)\, ,\label{eq:g-triangle}
    \ee
    \item \textbf{Submultiplicativity}: for all Hermitian $X, Y \in \mathcal{L}(AB)$\bb
g(X\otimes Y)\leq g(X)g(Y)\, ,\label{eq:g-product}
    \ee
    \item \textbf{Bound}: for all Hermitian $X \in \mathcal{L}(A^nB^n)$\bb
g(X)\leq c\,d_*^n\|X\|_1\, ,\label{eq:g-dimension}
    \ee where $c\geq 1$ is independent of $n$.
\end{enumerate} Then for every $\ell\geq1$ the state in~\eqref{retained_word_vector} satisfies
\bb
\frac{E(\widehat\rho_\ell)}{s\ell}
\leq (1-2t)\frac{E^\eta(\rho^{\otimes s})}{s}+2t\log d_*+\frac{\hb(t)}s+\frac{\log c}{s\ell}\, .
\label{finite_block_cutoff_rate}
\ee
\end{lemma}
\begin{proof}
Expanding~\eqref{retained_word_vector}, we have
\bb
\widehat\rho_\ell=\sum_{|\mathbf x|,|\mathbf y|\leq\ell t}a_{\mathbf x}a_{\mathbf y}\Tr_{R^{s\ell}}\!\left[\operatorname{Re}\ketbra{\mathbf x}{\mathbf y}\right]\, ,
\label{retained_word_state}
\ee where $\operatorname{Re}Z=(Z+Z^\dagger)/2$. For any two retained words there are at least $\ell-2\lfloor\ell t\rfloor$ positions where both read $0$, so putting $j=2\lfloor\ell t\rfloor$, up to a permutation of the blocks (free from \eqref{eq:g-perm-inv}) we can write
\bb
\Tr_{R^{s\ell}}\!\left[\operatorname{Re}\ketbra{\mathbf x}{\mathbf y}\right]
=\xi_s^{\otimes(\ell-j)}\otimes X_{\mathbf x,\mathbf y}\, ,\qquad \|X_{\mathbf x,\mathbf y}\|_1\leq1\, ,
\label{retained_word_submultiplicativity}
\ee
The norm bound follows since $\|\operatorname{Re}\ketbra{u}{v}\|_1\leq1$ for unit vectors $u,v$ and the partial trace contracts the trace norm. By~\eqref{eq:g-triangle} and homogeneity, followed by~\eqref{retained_word_submultiplicativity}, \eqref{eq:g-product} and~\eqref{eq:g-dimension}, we obtain
\bb
g(\widehat\rho_\ell)
&\leq\sum_{|\mathbf x|,|\mathbf y|\leq\ell t}a_{\mathbf x}a_{\mathbf y}\,
g\Big(\Tr_{R^{s\ell}}\!\big[\operatorname{Re}\ketbra{\mathbf x}{\mathbf y}\big]\Big)\\
&\leq c\,g(\xi_s)^{\ell-j}d_*^{sj}\left(\sum_{|\mathbf x|\leq\ell t}a_{\mathbf x}\right)^2\\
&\leq c\,g(\xi_s)^{\ell-j}d_*^{sj}\sum_{k\leq\ell t}\binom{\ell}{k}\\
&\leq c\,g(\xi_s)^{\ell-j}d_*^{sj}\,2^{\ell\hb(t)}\, ,
\label{retained_word_entropy}
\ee
where we used Cauchy--Schwarz, $\sum_{\mathbf x}a_{\mathbf x}^2=1$ and~\eqref{eq:binary-occupation-count}. Taking logarithms in~\eqref{retained_word_entropy}, dividing by $s\ell$ and recalling that $\log g(\xi_s)=E^\eta(\rho^{\otimes s})$, we obtain
\bb
\frac{E(\widehat\rho_\ell)}{s\ell}
&\leq\frac{E^\eta(\rho^{\otimes s})}{s}
+\frac{j}{\ell}\left(\log d_*-\frac{E^\eta(\rho^{\otimes s})}{s}\right)
+\frac{\hb(t)}{s}+\frac{\log c}{s\ell}\, .
\ee
If $E^\eta(\rho^{\otimes s})\leq s\log d_*$, the term in parentheses is nonnegative, so that using $j/\ell=2\lfloor\ell t\rfloor/\ell\leq2t$ gives~\eqref{finite_block_cutoff_rate}. Otherwise, applying~\eqref{eq:g-dimension} directly to $\widehat\rho_\ell$ and recalling that $t\leq1/2$, we obtain
\bbb
\frac{E(\widehat\rho_\ell)}{s\ell}
&\leq\log d_*+\frac{\log c}{s\ell}\\
&=(1-2t)\log d_*+2t\log d_*+\frac{\log c}{s\ell}\\
&\leq(1-2t)\frac{E^\eta(\rho^{\otimes s})}{s}
+2t\log d_*+\frac{\log c}{s\ell}\, ,
\eee
which also implies~\eqref{finite_block_cutoff_rate} since $\hb(t)\geq0$.

\end{proof}
This Lemma in particular holds for all $E \in \{E_{\chi, p}, E_{\kappa, q},E_s^{\PPT}, E_s^{\SEP}\}$:\begin{enumerate}
    \item For $g = \chi_p,\kappa_q$, we can take $c=1$, and conditions~\eqref{eq:g-triangle}--\eqref{eq:g-dimension} follow from Ref.~\cite[Eqs.~(S78)--(S79) and Lemma~S22]{LamiMeleRegula2024}.
    \item For $g =g_s^{\SEP},g_s^{\PPT}$, we can take $c = 2$, and triangle inequality and submultiplicativity follow from~\eqref{eq:base-norm}. To see~\eqref{eq:g-dimension}, Alice and Bob can prepare any state on $n$ pairs from $\Phi_{d_*^n}$ by teleportation. Using~\eqref{eq:base-mes} and applying~\eqref{eq:base-contraction} to the normalized positive and negative parts of $X$ gives
\bb
g_s^{\PPT}(X)\leq g_s^{\SEP}(X)\leq(2d_*^n-1)\|X\|_1\, .
\label{eq:robustness-dimension}
\ee
\end{enumerate} 

The Schmidt number cannot satisfy the hypotheses of Lemma~\ref{finite_block_ppt_lemma}. Indeed, positive homogeneity and~\eqref{eq:g-triangle} would imply convexity on states, whereas $\SN(\rho_t)=2>1+t$ for the NPT states in~\eqref{nonconvex_qubit_example}. Nevertheless, we can show that it still satisfy the same inequality.
\begin{lemma}\label{finite_block_sn_lemma}
For $E=\ESN$, we can choose the purification $\ket{0}$ in~\eqref{finite_block_purification} such that, for every $\ell\geq1$,
\bb
\frac{E(\widehat\rho_\ell)}{s\ell}\leq(1-t)\frac{E^\eta(\rho^{\otimes s})}{s}+t\log d_*+\frac{\hb(t)}s\, ,
\label{finite_block_cutoff_rate_stronger}
\ee
which implies~\eqref{finite_block_cutoff_rate}.
\end{lemma}
\begin{proof}
Let $r=\SN(\xi_s)$ and consider a pure-state decomposition
\bb
\xi_s=\sum_i u_i\proj{\phi_i}\, ,\qquad \operatorname{SR}(\phi_i)\leq r.
\ee Then, up to enlarging the reference system by adding terms of weight zero, choose the purification
\bb
\ket{0}=\sum_i\sqrt{u_i}\ket{\phi_i}\ket{i}_{R^s}\, .
\label{eq:sn-zero-word}
\ee
For $x\in\{0,1\}$, put
\bb
\ket{\phi_{i,x}}\coloneqq(\Id\otimes\bra{i}_{R^s})\ket{x}\, ,\qquad\text{so that}\qquad \ket{\phi_{i,0}}=\sqrt{u_i}\ket{\phi_i}\, .
\ee
We have the obvious upper bounds
\bb
\operatorname{SR}(\phi_{i,0})\leq r\, ,\qquad
\operatorname{SR}(\phi_{i,1})\leq d_*^s\, .
\label{eq:sn-factor-rank}
\ee
Tracing out the reference system in the product basis of~\eqref{eq:sn-zero-word} gives the following pure-state decomposition of $\widehat\rho_\ell$,
\bb
\ket{v_{\mathbf i}}&\coloneqq\sum_{|\mathbf x|\leq\ell t}a_{\mathbf x}\bigotimes_{j=1}^\ell\ket{\phi_{i_j,x_j}}\, ,\\
\widehat\rho_\ell&=\sum_{\mathbf i}\proj{v_{\mathbf i}}\, .
\label{eq:sn-retained-ensemble}
\ee
Hence
\begin{align}
\SN(\widehat\rho_\ell)
&\leq\max_{\mathbf i}\sum_{|\mathbf x|\leq\ell t}
\operatorname{SR}\left(\bigotimes_{j=1}^\ell\ket{\phi_{i_j,x_j}}\right)
\label{eq:sn-retained-subadditivity}=\max_{\mathbf i}\sum_{|\mathbf x|\leq\ell t}
\prod_{j=1}^\ell\operatorname{SR}(\phi_{i_j,x_j})\\
\label{eq:sn-retained-factors}
&\leq\sum_{|\mathbf x|\leq\ell t}r^{\ell-|\mathbf x|}d_*^{s|\mathbf x|}=\sum_{k\leq\ell t}\binom{\ell}{k}r^{\ell-k}d_*^{sk}\\
&\leq r^{\ell(1-t)}d_*^{s\ell t}\sum_{k\leq\ell t}\binom{\ell}{k}\\
&\leq 2^{\ell\hb(t)}r^{\ell(1-t)}d_*^{s\ell t}\, ,
\label{eq:sn-retained-rank}
\end{align}
where \eqref{eq:sn-retained-subadditivity} follows from subadditivity under sums and multiplicativity under tensor products of the Schmidt rank, and~\eqref{eq:sn-retained-factors} from~\eqref{eq:sn-factor-rank}. In the last two inequalities we used $r\leq d_*^s$ and~\eqref{eq:binary-occupation-count}. This gives~\eqref{finite_block_cutoff_rate_stronger}, which is stronger than~\eqref{finite_block_cutoff_rate} since $r\leq d_*^s$.
\end{proof}
In what follows we use~\eqref{finite_block_cutoff_rate} for every $E$ in~\eqref{eq:block-measures}, taking $c=1$ also for $\ESN$.
\begin{theorem}\label{finite_block_smoothing_lemma}
Let $c_n>0$ be any sequence such that $c_n\to0$ and $nc_n\to\infty$. For every $n$, choose
\bb
\zeta_n\in\Ball{2^{-nc_n}}(\rho^{\otimes n})\, ,\qquad E(\zeta_n)=E^{2^{-nc_n}}(\rho^{\otimes n})\, .
\label{finite_block_sequence}
\ee
Then for every $s\geq1$ and $\eta\in(0,1/\sqrt2)$,
\bb
\lim_{n\to\infty}\frac{E(\zeta_n)}n=\usreg{E}(\rho)
\leq(1-2\eta^2)\frac{E^\eta(\rho^{\otimes s})}{s}+2\eta^2\log d_*+\frac{\hb(\eta^2)}s\, .
\label{finite_block_smoothing}
\ee
The same holds with support-restricted smoothing throughout.
\end{theorem}
\begin{proof}
Fix $s,\eta$ and $\eta^2<t<1/2$. Take $\ell=\lfloor n/s\rfloor$ and let $\widehat\rho_\ell$ be as in Lemma~\ref{finite_block_ppt_lemma} or Lemma~\ref{finite_block_sn_lemma}, as appropriate. Since $\ell/n\to1/s$ and $c_n\to0$, by~\eqref{retained_word_error} we have
\bbb
\widehat\rho_\ell\otimes\rho^{\otimes(n-s\ell)}\in\Ball{2^{-nc_n}}(\rho^{\otimes n})
\eee
for all sufficiently large $n$. Thus, by subadditivity and~\eqref{eq:g-dimension} (or $\SN(\rho^{\otimes r})\leq d_*^r$),
\bb
E(\zeta_n)\leq E(\widehat\rho_\ell)+(n-s\ell)\log d_*+\log c\, .
\label{finite_block_padding}
\ee
Dividing by $n$, taking the $\limsup$ and letting $t\downarrow\eta^2$ in~\eqref{finite_block_cutoff_rate} gives, since the terms containing $\log c$ vanish,
\bb
\limsup_{n\to\infty}\frac{E(\zeta_n)}n
\leq(1-2\eta^2)\frac{E^\eta(\rho^{\otimes s})}{s}+2\eta^2\log d_*+\frac{\hb(\eta^2)}s\, .
\label{finite_block_limsup}
\ee
Taking the $\limsup$ as $s\to\infty$ at fixed $\eta$ and then letting $\eta\to0$ gives
\bbb
\limsup_{n\to\infty}\frac{E(\zeta_n)}n\leq \usreg{E}(\rho)\, .
\eee
The reverse inequality follows immediately from the definition of $\usreg{E}$ since $2^{-nc_n}\to0$. To see that the limit exists, take $\eta=2^{-sc_s}$ in~\eqref{finite_block_limsup} for sufficiently large $s$. Recalling that $E^\eta(\rho^{\otimes s})=E(\zeta_s)$, we obtain
\bbb
\limsup_{n\to\infty}\frac{E(\zeta_n)}n\leq\liminf_{s\to\infty}\frac{E(\zeta_s)}s\, .
\eee

Finally, if $\xi_s\in\BallP{\eta}{P_s}(\rho^{\otimes s})$, then $(P_s\otimes\Id)\ket{0}=\ket{0}$ and $(P_s\otimes\Id)\ket{\psi}=\ket{\psi}$. By~\eqref{finite_block_purification} the same holds for $\ket{1}$ whenever $p_s>0$. Hence $\widehat\rho_\ell=P_{s\ell}\widehat\rho_\ell P_{s\ell}$ and the proof applies verbatim to support-restricted smoothing.
\end{proof}
\begin{corollary}\label{standard_ppt_exponential_cor}
For every pair $(\Ocal,E)\in\Fcomp\cup\Fpres$, all $s\geq1$ and $\eta\in(0,1/\sqrt2)$,
\bb
\EC{\Ocal}(\rho) \leq (1 - 2\eta^2)\frac{E^\eta(\rho^{\otimes s})}{s} + 2\eta^2\log d_* + \frac{\hb(\eta^2)}{s}\, .
\label{standard_ppt_exponential_rate}
\ee
Every rate $R > \EC{\Ocal}(\rho)$ is achievable with exponentially vanishing error.
\end{corollary}
\begin{proof}
The first claim follows from~\eqref{finite_block_smoothing} and~\eqref{eq:cost-gauges}. For the second, fix $R>\EC{\Ocal}(\rho)=\usreg{E}(\rho)$. Choose $\eta$ small enough, then $s$ large enough and finally $t>\eta^2$ close enough to $\eta^2$ that the limit as $\ell\to\infty$ of the right-hand side of~\eqref{finite_block_cutoff_rate} is strictly below $R$. Keeping this block and cutoff fixed, the padded state has exponentially vanishing error by~\eqref{retained_word_error}. By~\eqref{eq:cost-gauge-gap} and~\eqref{finite_block_padding}, preparing it costs at most $nR$ ebits for all sufficiently large $n$.
\end{proof}

We are now ready to prove the bound on the cost in terms of a broadcast extension. The idea is to start from an almost optimal preparation of $\rho^{\otimes s}$ and append $\lfloor\delta s\rfloor$ copies of an $m$-pair broadcast extension $\Omega$. By Lemma~\ref{almost_iid_distance_lemma}, the additional error is of order $\delta$. In turn, Theorem~\ref{finite_block_smoothing_lemma} implies that the cost in rate is of order $\delta^2$.

\begin{theorem}\label{broadcast_block_cost_thm}
For every $E$ in~\eqref{eq:block-measures}, every $m \geq 1$ and every $\Omega \in \Bc_m(\rho)$,
\bb
\eval{\usreg{E}}_P(\rho) \leq \frac{E(\Omega)}{m}\, .
\label{broadcast_block_cost}
\ee
In particular, for $\Ccal\in\{\SEP,\PPT\}$, by~\eqref{eq:robust-costs} and~\eqref{eq:log-standard-robustness},
\bb
m \EC{\Ccal_{\mathrm p}}(\rho)\leq m\eval{\usreg{(E_s^{\Ccal})}}_P(\rho)\leq\log\big(1+2R_s^{\Ccal}(\Omega)\big)\, .
\label{eq:ne-broadcast}
\ee
\end{theorem}
\begin{proof}
By Theorem~\ref{finite_block_smoothing_lemma}, there exists a sequence $\zeta_s \in \BallP{2^{-sc_s}}{P_s}(\rho^{\otimes s})$ such that $\lim_{s \to \infty}\frac{1}{s}E(\zeta_s)$ coincides with the left-hand side of~\eqref{broadcast_block_cost}. Following the notation of Lemma~\ref{almost_iid_distance_lemma}, let $n = s + km$, $k = \lfloor\delta s\rfloor$ for some $\delta > 0$ and consider the state
\bb
\widetilde\rho_n \coloneqq \mathcal{S}_n(\zeta_s \otimes \Omega^{\otimes k})\, .
\label{smoothed_broadcast_state}
\ee
This state is supported on $P_n$, and it is close to the almost-i.i.d.\ state in~\eqref{broadcast_almost_iid}. More precisely,
\bb
\PD(\widetilde\rho_n,\rho^{\otimes n}) &\leq \PD(\widetilde\rho_n,\rho_n^{(k)}) + \PD(\rho_n^{(k)},\rho^{\otimes n})\\
&\leq \PD(\zeta_s,\rho^{\otimes s}) + \PD(\rho_n^{(k)},\rho^{\otimes n})\\
&\leq \eta\, ,\qquad \eta \coloneqq 2^{-sc_s} + c_\Omega\delta\, ,
\label{smoothed_broadcast_error}
\ee
where the first inequality is the triangle inequality for $\PD$, the second follows from data processing, and in the last we used Lemma~\ref{almost_iid_distance_lemma} and the definition of $\zeta_s$. Choosing $\delta$ small enough and $s$ large enough, we have $\eta < 1/\sqrt{2}$ and we can then apply~\eqref{finite_block_smoothing} on the support at length $n$,
\bb
\eval{\usreg{E}}_P(\rho) &\leq \frac{\eval{E^\eta}_{P_n}(\rho^{\otimes n})}{n} + 2\eta^2\log d_* + \frac{\hb(\eta^2)}{n}\\
&\leq \frac{E(\widetilde\rho_n)}{n} + 2\eta^2\log d_* + \frac{1}{n}\\
&\leq \frac{E(\zeta_s)}{n} + \frac{kE(\Omega)}{n} + 2\eta^2\log d_* + \frac{1}{n}\, ,
\label{smoothed_broadcast_estimate}
\ee
where the second line follows from~\eqref{smoothed_broadcast_error} and the last from LOCC monotonicity and subadditivity of $E$. Multiplying both sides by $n/s$ gives
\bb
\left(1 + \frac{k}{s}m\right)\eval{\usreg{E}}_P(\rho) \leq \frac{E(\zeta_s)}{s} + \frac{k}{s}E(\Omega) + \left(1 + \frac{k}{s}m\right)2\eta^2\log d_* + \frac{1}{s}\, .
\label{smoothed_broadcast_scaled}
\ee
Now let $s \to \infty$ at fixed $\delta$, so $k/s \to \delta$. Using Theorem~\ref{finite_block_smoothing_lemma} and~\eqref{smoothed_broadcast_error}, we obtain
\bb
(1 + m\delta)\eval{\usreg{E}}_P(\rho) \leq \eval{\usreg{E}}_P(\rho) + \delta E(\Omega) + 2(1 + m\delta)c_\Omega^2\delta^2\log d_*\, .
\label{smoothed_broadcast_limit}
\ee
Subtracting $\eval{\usreg{E}}_P(\rho)$ from both sides and dividing by $m\delta$ gives
\bb
\eval{\usreg{E}}_P(\rho) \leq \frac{E(\Omega)}{m} + \frac{2(1 + m\delta)c_\Omega^2\delta}{m}\log d_*\, .
\label{smoothed_broadcast_remainder}
\ee
Letting $\delta \to 0$ proves~\eqref{broadcast_block_cost}.
\end{proof}

\begin{corollary}\label{standard_ppt_exact_catalytic_cor}
For every $(\Ocal,E)\in\Fcomp\cup\Fpres$, every $m\geq1$ and every $\Omega\in\Bc_m(\rho)$,
\bb
\EC{\Ocal}(\rho)=\usreg{E}(\rho)\leq \eval{\usreg{E}}_P(\rho)\leq\frac{E(\Omega)}m\, .
\label{standard_ppt_broadcast_upper}
\ee
For $(\Ocal,E)\in\Fcomp$, we have in particular
\bb
\EC{\Ocal}(\rho)\leq \ECc{\Ocal}^{\exact}(\rho)\, .
\label{standard_ppt_exact_catalytic}
\ee
\end{corollary}
\begin{proof}
The first claim follows from~\eqref{eq:cost-gauges} and Theorem~\ref{broadcast_block_cost_thm}. Taking the infimum over $\Omega$ and $m$ and using Theorem~\ref{exact_cc_thm} gives the second.
\end{proof}

We will need the continuity of the ordinary cost also at states of deficient rank. For LOCC, Ref.~\cite[Corollary~4]{Winter2016continuity} proved this using the regularized entanglement of formation. Here, we use the operational proof of Ref.~\cite[Corollary~2.3]{SchmittSutter2026continuity} so that it applies to all other free operations.

\begin{lemma}\label{standard_ppt_continuity_lemma}
Let $\Ocal$ be any of the classes in~\eqref{eq:ordinary-classes}. For bipartite states $\rho,\sigma$ on the same finite-dimensional system with $\delta=T(\rho,\sigma)<1/16$, one has
\bb
\big|\EC{\Ocal}(\rho)-\EC{\Ocal}(\sigma)\big|\leq 4\sqrt{\delta}\log d_*+4\hb(\sqrt{\delta})\, .
\label{standard_ppt_continuity}
\ee
\end{lemma}
\begin{proof}
We follow Ref.~\cite[Corollary~2.3]{SchmittSutter2026continuity}, replacing the initial LOCC dilution of $\sigma$ by a dilution under $\Ocal$. For the classes in~\eqref{eq:catalytic-classes}, Alice and Bob can set aside the additional Bell pairs needed for the LOCC conversion of Ref.~\cite[Lemma~2.1]{SchmittSutter2026continuity} by tensoring the dilution map with the identity. For subchannels this is allowed by complete preservation, and postcomposition with the LOCC conversion leaves the probability of success unchanged.

For $\NE$ we cannot argue in this way. Instead, suppose that $\xi$ can be prepared from $\Phi_M$ by an $\NE$ channel and that the conversion requires an additional $\Phi_K$. By~\eqref{robust_integer}, \eqref{eq:base-robustness}, \eqref{eq:base-mes} and submultiplicativity,
\bb
1+R_s^{\SEP}(\xi\otimes\Phi_K)
=\frac{1+g_s^{\SEP}(\xi\otimes\Phi_K)}2
\leq\frac{1+(2M-1)(2K-1)}2\leq 2MK\, .
\ee
Thus by~\eqref{robust_integer} Alice and Bob can prepare the joint input to the conversion directly, at an overhead of at most one ebit. In either case, the error still vanishes by contractivity and the triangle inequality, and the additional rate is the same as in Ref.~\cite[Corollary~2.3]{SchmittSutter2026continuity}. The claims for $\DNE$ and $\PPTp$ follow from~\eqref{cost_NE_vs_DNE} and~\eqref{ppt_positive_one_ebit}, respectively.
\end{proof}

\begin{corollary}\label{catalytic_standard_marginal_cor}
For every bipartite state $\rho$ and every $(\Ocal,E)\in\Fcomp\cup\Fpres$,
\bb
\EC{\Ocal}(\rho)=\ECm{\Ocal}(\rho)=(\cl\breg{E})(\rho)\, .
\label{catalytic_standard_marginal}
\ee
For $(\Ocal,E)\in\Fcomp$ this is also equal to $\ECc{\Ocal}(\rho)=(\cl \ECc{\Ocal}^{\exact})(\rho)$. In particular, in terms of the standard robustness with respect to separable and PPT states, respectively,
\bb
\EC{\NE}(\rho)&=\big(\cl\breg{(E_s^{\SEP})}\big)(\rho)\, ,\\
\EC{\PPTp}(\rho)=\EC{\PPT}(\rho)&=\big(\cl\breg{(E_s^{\PPT})}\big)(\rho)\, .
\label{eq:robust-cost-envelopes}
\ee
\end{corollary}
\begin{proof}
Symmetrize the output of a marginal dilution protocol on $m$ pairs with input $\Phi_M$ and error at most $\varepsilon$. The resulting state $\Omega$ has a common marginal $\sigma\in\Beps(\rho)$. By~\eqref{eq:cost-gauge-gap} at zero error and~\eqref{broadcast_regularization},
\bb
\frac{\log M+2}{m}\geq\frac{E(\Omega)}m\geq\breg{E}(\sigma)
\geq\inf_{\omega\in\Beps(\rho)}\breg{E}(\omega)\, .
\ee
Taking the limits in the definition of the marginal cost, then using~\eqref{standard_ppt_broadcast_upper} and Lemma~\ref{standard_ppt_continuity_lemma}, gives
\bb
\ECm{\Ocal}(\rho)\geq(\cl\breg{E})(\rho)\geq(\cl \EC{\Ocal})(\rho)=\EC{\Ocal}(\rho)\, .
\label{catalytic_standard_continuity}
\ee
Conversely, any ordinary protocol achieves the same marginal error or better by data processing. This proves~\eqref{catalytic_standard_marginal}. The catalytic statement follows from Lemma~\ref{ppt_catalytic_marginal_prop} and~\eqref{exact_cc}. Finally, the second line of~\eqref{eq:robust-cost-envelopes} follows from Theorem~\ref{ppt_positive_cost_equality_thm}.
\end{proof}

It is worth stressing that in~\eqref{catalytic_standard_marginal}, even the marginal cost coincides with the ordinary cost. For instance, if $\rho=(\rho_0+\rho_1)/2$ with $\rho_0$ and $\rho_1$ orthogonal, then $(\rho_0^{\otimes n}+\rho_1^{\otimes n})/2$ has all its marginals equal to $\rho$, yet its squared fidelity with $\rho^{\otimes n}$ is only $2^{1-n}$. Thus even a state with the correct marginals can be almost perfectly distinguishable from the desired tensor product.

\begin{remark}\label{weak_ppt_superadditivity_rem}
For the classes in~\eqref{eq:ordinary-classes}, the entanglement cost satisfies the following weak form of strong superadditivity,
\bb
\EC{\Ocal}(\Omega) \geq m\EC{\Ocal}(\rho)\qquad \forall\Omega \in \Bc_m(\rho)\, ,
\label{weak_ppt_superadditivity}
\ee
with equality for the tensor product $\Omega = \rho^{\otimes m}$. Indeed, consider a dilution of $\Omega^{\otimes \ell}$ with vanishing error at rate $\EC{\Ocal}(\Omega) + \delta$. Denote by $\xi_{m\ell}$ the state obtained by symmetrizing the output over all $m\ell$ pairs \textit{after} the dilution. Since every one-pair marginal of $\Omega^{\otimes \ell}$ equals $\rho$, the common one-pair marginal $\sigma_\ell$ of $\xi_{m\ell}$ converges to $\rho$ as $\ell\to\infty$. By Theorem~\ref{broadcast_block_cost_thm} and~\eqref{eq:cost-gauge-gap},
\bb
\EC{\Ocal}(\sigma_\ell) \leq \frac{1}{m\ell}E(\xi_{m\ell}) \leq \frac{\EC{\Ocal}(\Omega) + \delta}{m}+\frac{2}{m\ell}\, .
\label{weak_ppt_superadditivity_bound}
\ee
Letting $\ell \to \infty$ and then $\delta \to 0$ gives~\eqref{weak_ppt_superadditivity} by Lemma~\ref{standard_ppt_continuity_lemma}, as $\EC{\Ocal}(\sigma_\ell) \xrightarrow{\ell \to \infty} \EC{\Ocal}(\rho)$. The tensor product attains this bound by weak additivity of the operational entanglement cost,
\bbb
\EC{\Ocal}(\rho^{\otimes m}) = m\EC{\Ocal}(\rho)\, .
\eee
\end{remark}

For $(\Ocal,E)\in\Fcomp$, it follows from~\eqref{exact_cc} and~\eqref{catalytic_standard_marginal} that $\EC{\Ocal}=\ECc{\Ocal}^{\exact}$ precisely at points of lower semicontinuity of the zero error catalytic cost. In particular, by Corollary~\ref{face_continuity_prop}, full rank on the local supports suffices, since restriction to those local spaces and the inverse embedding are free. The equality can fail at the boundary, as in the pure-state case.

\begin{corollary}\label{cor:product-marginals}
Let $\Ocal$ be any class in~\eqref{eq:ordinary-classes}. Given an arbitrary state $\Omega$ on $A_1\cdots A_m:B_1\cdots B_m$, write $\rho_i=\Omega_{A_iB_i}$. Then
\bb
 \EC{\Ocal}(\Omega)\geq \EC{\Ocal}\left(\bigotimes_{i=1}^m\rho_i\right).
 \label{eq:product-marginals}
\ee
In particular, $\EC{\Ocal}$ is strongly superadditive if and only if it is additive on arbitrary tensor products.
\end{corollary}
\begin{proof}
For $m=2$, take two independent copies of $\Omega$. Group the first pair of copy one with the second pair of copy two, and conversely. Both groups have marginal $\rho_1\otimes\rho_2$, irrespective of the correlations in $\Omega$. More generally, number the $m$ copies cyclically and take pair $i$ of copy $j+i$ for group $j$, with addition modulo $m$. Each group receives one pair from each copy, and every pair is used exactly once. After a local relabeling and symmetrization of the groups, we obtain an $m$-pair broadcast extension of $\bigotimes_i\rho_i$, in which each group plays the role of a pair. Thus, by~\eqref{weak_ppt_superadditivity} and weak additivity,
\bb
 m \EC{\Ocal}(\Omega)=\EC{\Ocal}(\Omega^{\otimes m})
 \geq m \EC{\Ocal}\left(\bigotimes_i\rho_i\right).
 \label{eq:cyclic-marginals}
\ee
This proves~\eqref{eq:product-marginals}. If the cost is additive, the right-hand side of~\eqref{eq:product-marginals} is the sum of the individual costs. Conversely, strong superadditivity applied to a product state gives additivity by tensor subadditivity. Here tensor subadditivity follows directly from~\eqref{eq:cost-gauges}, by tensoring approximating states and using subadditivity of $E$. This argument also applies to $\NE$, for which we cannot in general tensor the protocols themselves.
\end{proof}
A recent preprint~\cite[Theorem~1]{Wang2026Extensive} reports a violation of additivity of the LOCC cost, hence also of the SEP cost by \eqref{eq:cost-gauges}. This would rule out strong superadditivity for arbitrary marginals, while~\eqref{weak_ppt_superadditivity} holds whenever the marginals are identical. Whether the PPT cost is additive remains open.

\section{Broadcast regularization, smoothing and the strong converse}\label{sec:broadcast-smoothing}

\subsection{Strong converse setting and a tomographic lemma}
Let $\rho\in\Dens(AB)$, and let $\xi_n\in\Dens(A^nB^n)$ be a permutation-invariant state, not necessarily i.i.d., such that for some $\varepsilon\in(0,1)$
\bb
 \PD(\xi_n,\rho^{\otimes n})\le\varepsilon.
 \label{eq:sample-input}
\ee
Here $\varepsilon$ should be thought of as a large parameter, arbitrarily close to $1$, i.e., the two states may have a very small but nonzero overlap. The goal is to obtain from $\xi_n$ a state $\Sigma$ of $m=n-\ell$ pairs by measuring the other $\ell$ pairs with a local informationally complete POVM~\eqref{informationally_complete_povm}, such that $\Sigma\in\Bc_m(\sigma_n)$ and $\PD(\sigma_n,\rho)$ can be made arbitrarily small. A similar technique was used by Ref.~\cite[Corollary~II.2]{BrandaoPlenio2010} to prove the faithfulness of the regularized relative entropy of entanglement; in the present setting, however, the state $\xi_n$ may be entangled.

For simplicity, we choose all local POVM elements to have full rank, by adding a small probability of reporting a uniformly random outcome. Thus the target probabilities $p_x\coloneqq\Tr[M_x\rho]$ are strictly positive. Suppose that we measure $\ell$ pairs of $\xi_n$ and that outcome $x$ occurs $\mu_x$ times. Then the type of the corresponding sample is a probability distribution with entries
\bb
 t_x\coloneqq\frac{\mu_x}{\ell}.
 \label{eq:sample-type}
\ee
Given $\delta>0$, we denote the set of strongly $\delta$-typical types of the probability distribution $p$ by
\bb
 S_p^\delta\coloneqq\{t\in\mathcal Q_\ell^J:\|t-p\|_\infty\le\delta\}\, ,
 \label{eq:sample-typical}
\ee
where $\mathcal Q_\ell^J$ denotes the set of types of length $\ell$ on the alphabet of the $J$ outcomes of the POVM. Note that the type $t$ of the sample may be very far from $p$, but by~\eqref{eq:sample-input} the probability that $t$ lies in $S_p^\delta$ is bounded away from zero for sufficiently large $\ell$ at fixed $\delta$. A similar situation is also considered in the classical proof of the generalized quantum Stein's lemma (GQSL) in Ref.~\cite{Lami2025Stein}. Formally, we define the probability
\bb
 s_n\coloneqq\mathbb P_{\xi_n}[t\in S_p^\delta],
 \label{eq:sample-success}
\ee
and we call the event $t\in S_p^\delta$ a \textit{success}. Since under the product target each $\mu_x$ is binomial with parameters $\ell$ and $p_x$, Hoeffding's inequality~\eqref{eq:hoeffding} and the union bound give
\bb
 \mathbb P_{\rho^{\otimes n}}[t\notin S_p^\delta]
 \le\sum_{x=1}^J\mathbb P_{\rho^{\otimes n}}[|t_x-p_x|>\delta]\le2J e^{-2\ell\delta^2}.
 \label{eq:target-typical}
\ee
Thus the target passes with probability tending to one as $\ell\to\infty$, for every fixed $\delta>0$, as expected from the law of large numbers. For $\xi_n$, data processing of the fidelity under the binary test gives
\bbb
 \sqrt{1-\varepsilon^2}\le F(\xi_n,\rho^{\otimes n})
 &\le\sqrt{s_n\,\mathbb P_{\rho^{\otimes n}}[t\in S_p^\delta]}+
 \sqrt{(1-s_n)\mathbb P_{\rho^{\otimes n}}[t\notin S_p^\delta]}\\
 &\le\sqrt{s_n}+\sqrt{2J}\,e^{-\ell\delta^2}.
\eee
Rearranging gives
\bb
 s_n\ge\left(\max\left\{0,\sqrt{1-\varepsilon^2}-\sqrt{2J}\,e^{-\ell\delta^2}\right\}\right)^2,
 \label{eq:sample-pass-bound}
\ee
whose right-hand side is strictly positive for sufficiently large $\ell$ at fixed $\delta$. In particular, choosing $\ell\delta^2\to\infty$ as $n\to\infty$, one gets
\bb
 \liminf_{n\to\infty}s_n\ge1-\varepsilon^2>0,
 \label{eq:sample-pass-asymptotic}
\ee
i.e., the success probability stays bounded away from zero in the same limit. The next lemma shows that, conditioned on passing, all unmeasured pairs have the same marginal $\sigma_n$, which can be estimated from the sample and made close to $\rho$.

\begin{lemma}\label{lem:tomographic-branch}
Let $\varepsilon\in(0,1)$, let $\xi_n\in\Beps(\rho^{\otimes n})$ be permutation invariant, and let $1\le \ell\le n/2$ and $\delta>0$. If $s_n>0$, then, conditioned on the event $t\in S_p^\delta$, the state $\Sigma$ of the $m=n-\ell$ unmeasured pairs is an $m$-pair broadcast extension of their common marginal $\sigma_n$, with
\bb
 \PD(\sigma_n,\rho)^2\le2c_{\mathrm T}\left(3\delta+\frac{2Je^{-2\ell\delta^2}}{s_n}\right),
 \label{eq:sample-marginal-bound}
\ee
where $c_{\mathrm T}$ depends only on the POVM and is given in~\eqref{tomographic_reconstruction_constant}. In particular, for fixed $\varepsilon\in(0,1)$, if $\delta\to0$ and $\ell\delta^2\to\infty$ as $n\to\infty$, then
\bb
 \lim_{n\to\infty}\PD(\sigma_n,\rho)=0\, .
 \label{eq:sample-marginal-close}
\ee
\end{lemma}

\begin{proof}
Suppose that the sample passes. Denote by $t(\mathbf i)$ the type of the outcome string $\mathbf i=(i_1,\ldots,i_\ell)$. The normalized state of the remaining pairs is obtained by summing over the accepted outcome strings,
\bbb
 \Sigma\coloneqq\frac1{s_n}\sum_{\mathbf i:\,t(\mathbf i)\in S_p^\delta}
 \Tr_{(AB)^\ell}\left[(M_{i_1}\otimes\cdots\otimes M_{i_\ell}\otimes\Id)\xi_n\right].
\eee
Any permutation of the last $m$ pairs leaves every summand invariant. Thus these pairs have a common marginal $\sigma_n$ and $\Sigma\in\Bc_m(\sigma_n)$. To estimate $\sigma_n$, imagine measuring these pairs as well. If $\nu_x$ counts the occurrences of $x$ among them, the expected fraction of outcomes equal to $x$ is
\bbb
 \mathbb E_{\xi_n}\left[\frac{\nu_x}{m}\,\middle|\,t\in S_p^\delta\right]
 =\frac1m\sum_{i=\ell+1}^n\Tr[M_x\Sigma_{A_iB_i}]=\Tr[M_x\sigma_n]\, .
\eee
Since measurements act on disjoint pairs and $\xi_n$ is permutation invariant, we can equivalently measure all pairs first and choose the sample afterwards. Conditional on the full outcome string, with type $u$ given by $u_x=(\mu_x+\nu_x)/n$, the sample is drawn uniformly without replacement. Thus Hoeffding's inequality for sampling without replacement~\cite[Theorem~4]{Hoeffding1963} and the union bound give
\bb
 \mathbb P_{\xi_n}[\|t-u\|_\infty>\delta]\le2Je^{-2\ell\delta^2}.
 \label{eq:sample-without-replacement}
\ee
Assume that $t\in S_p^\delta$. Outside the exceptional event in~\eqref{eq:sample-without-replacement}, whose conditional probability is at most its unconditional probability divided by $s_n$, for every $x$ we have
\bbb
 \left|\frac{\nu_x}{m}-p_x\right|
 &=\left|\frac nm(u_x-t_x)+t_x-p_x\right|\\
 &\le\frac nm|u_x-t_x|+|t_x-p_x|\le3\delta,
\eee
where we used $m\ge n/2$. Bounding the deviation by $1$ on the exceptional event and taking the conditional expectation gives
\bbb
 \max_x|\Tr[M_x(\sigma_n-\rho)]|\le3\delta+\frac{2J}{s_n}e^{-2\ell\delta^2}.
\eee
Let $\{D_x\}_{x=1}^J$ be the canonical dual frame of the POVM $\{M_x\}_{x=1}^J$. Using the reconstruction formula of Ref.~\cite[Appendix~A, Eqs.~(A1)--(A2)]{BrandaoPlenio2010}, we write
\bb
 X=\sum_{x=1}^J\Tr[M_xX]D_x\quad\forall X\in\Herm(AB)\, ,\qquad
 c_{\mathrm T}\coloneqq\frac12\sum_{x=1}^J\|D_x\|_1\, .
 \label{tomographic_reconstruction_constant}
\ee
Applying the Fuchs--van de Graaf inequalities~\cite{Fuchs1999} and the triangle inequality gives
\bbb
 \PD(\sigma_n,\rho)^2\leq 2T(\sigma_n,\rho)
 &=\|\sigma_n-\rho\|_1
 \leq\sum_x|\Tr[M_x(\sigma_n-\rho)]|\,\|D_x\|_1\\
 &\leq 2c_{\mathrm T}\max_x|\Tr[M_x(\sigma_n-\rho)]|\, .
\eee
We have thus obtained
\bb
 \PD(\sigma_n,\rho)^2\le2c_{\mathrm T}\left(3\delta+\frac{2J}{s_n}e^{-2\ell\delta^2}\right),
 \label{eq:sample-marginal-final}
\ee
whose right-hand side tends to zero by~\eqref{eq:sample-pass-asymptotic}, proving~\eqref{eq:sample-marginal-close}.
\end{proof}

We now record the effect of conditioning on the outcome of the test in Lemma~\ref{lem:tomographic-branch}.

\begin{lemma}\label{lem:conditioned-broadcast}
Under the assumptions and with the notation of Lemma~\ref{lem:tomographic-branch}, suppose $s_n>0$. For every $E$ in~\eqref{eq:block-measures} we have
\bb
E(\xi_n)\geq E(\Sigma)+\log s_n\geq m\breg{E}(\sigma_n)+\log s_n\, .
\label{eq:conditioned-broadcast}
\ee
For $E=\ESN$ both inequalities hold even without the term $\log s_n$.
\end{lemma}
\begin{proof}
The successful branch of the test is an LOCC subchannel. For $g_s^{\SEP}$ and $g_s^{\PPT}$, applying this branch to a minimizing decomposition in~\eqref{eq:base-norm} cannot increase the sum of the two traces. Together with the strong (selective) monotonicity of $\chi_p$ and $\kappa_q$~\cite[Proposition~S13]{LamiMeleRegula2024}, this gives
\bbb
s_n g(\Sigma)\leq g(\xi_n)\, ,\qquad g\in\{\chi_p,\kappa_q,g_s^{\SEP},g_s^{\PPT}\}\, .
\eee
Taking logarithms gives the first inequality.  For $\ESN$, each product Kraus operator can only decrease the Schmidt rank of each vector in a decomposition of $\xi_n$. The second inequality follows from $\Sigma\in\Bc_m(\sigma_n)$ and~\eqref{broadcast_regularization}.
\end{proof}

\subsection{Broadcast regularization and smoothing}\label{sec:fixed-radius}

Theorem~\ref{restricted_qaep_cor} relates broadcast regularization and smoothing for the max-relative entropy. We now prove the corresponding result for the logarithmic Schmidt number, the two standard robustness measures and the hierarchies of measures from Ref.~\cite{LamiMeleRegula2024}. 
\begin{theorem}\label{thm:broadcast-smoothing}
Let $E$ be any of the measures in~\eqref{eq:block-measures}. For every bipartite state $\rho$ and every $\varepsilon\in(0,1)$ we have
\bb
\lim_{n\to\infty}\frac1n \eval{E^\varepsilon}_{P_n}(\rho^{\otimes n}) = \eval{\lsreg{E}}_P(\rho) = \eval{\usreg{E}}_P(\rho) = \breg{E}(\rho)\, ,
\label{eq:broadcast-smoothing-support}
\ee
\bb
\lim_{n\to\infty}\frac1n E^\varepsilon(\rho^{\otimes n})=\lsreg{E}(\rho)=\usreg{E}(\rho)=(\cl\breg{E})(\rho)\, .
\label{eq:broadcast-smoothing-unrestricted}
\ee
In particular, at every point of lower semicontinuity of $\breg{E}$, including every full-rank state,
\bbb
\lsreg{E}(\rho) = \usreg{E}(\rho) = \breg{E}(\rho)\, .
\eee
\end{theorem}
\begin{proof}
\textit{From smoothing to broadcast.} For fixed $0<\varepsilon<1$, let $\xi_n$ be a permutation-invariant optimizer in~\eqref{support_restricted_smoothing}, with or without the support restriction, as appropriate. Such an optimizer exists by lower semicontinuity and the fact that $\mathcal S_n$ is LOCC. Set $m=n-\ell$ and choose
\bbb
\ell=\lfloor\sqrt n\rfloor,\qquad \delta=\ell^{-1/4}\, ,
\eee
so that $\ell\delta^2\to\infty$ and $\delta\to0$. By Lemmas~\ref{lem:tomographic-branch} and~\ref{lem:conditioned-broadcast}, we have~\eqref{eq:conditioned-broadcast} with
\bbb
\lim_{n\to\infty}\frac mn=1,\qquad \lim_{n\to\infty}\PD(\sigma_n,\rho)=0,\qquad \lim_{n\to\infty}\frac1n\log s_n=0\, .
\eee
Figure~\ref{fig:strong-converse-sampling} illustrates the sampling step. Suppose first that $\xi_n = P_n\xi_n P_n$. Then $\Sigma = P_m\Sigma P_m$ and $\sigma_n = P\sigma_n P$. For sufficiently large $n$, one also has $\supp\sigma_n = \supp\rho$, as
\bb
\sigma_n = \rho + P(\sigma_n - \rho)P \ \geq\ \big(\lmin(\rho) - \|\sigma_n - \rho\|_\infty\big)P \ \geq\ \frac{\lmin(\rho)}{2}P\, ,
\label{eq:conditioned-marginal-support}
\ee
since $\|\sigma_n - \rho\|_\infty \to 0$. Therefore, Corollary~\ref{face_continuity_prop} applies, and taking first the $\liminf$ as $n\to\infty$ and then the infimum over $\varepsilon\in(0,1)$ gives
\bb
\eval{\usreg{E}}_P(\rho) \geq \eval{\lsreg{E}}_P(\rho) \geq \breg{E}(\rho)\, .
\label{eq:smoothing-to-broadcast-support}
\ee
Without the support restriction, divide~\eqref{eq:conditioned-broadcast} by $n$ and take the $\liminf$ as $n \to \infty$. For every $\eta > 0$, the common marginal $\sigma_n$ belongs to $\Ball{\eta}(\rho)$ for all sufficiently large $n$. Taking the infimum over the ball and then $\eta \to 0$ gives
\bb
\usreg{E}(\rho)\geq\lsreg{E}(\rho)\geq(\cl\breg{E})(\rho)\, .
\label{eq:smoothing-to-broadcast-unrestricted}
\ee

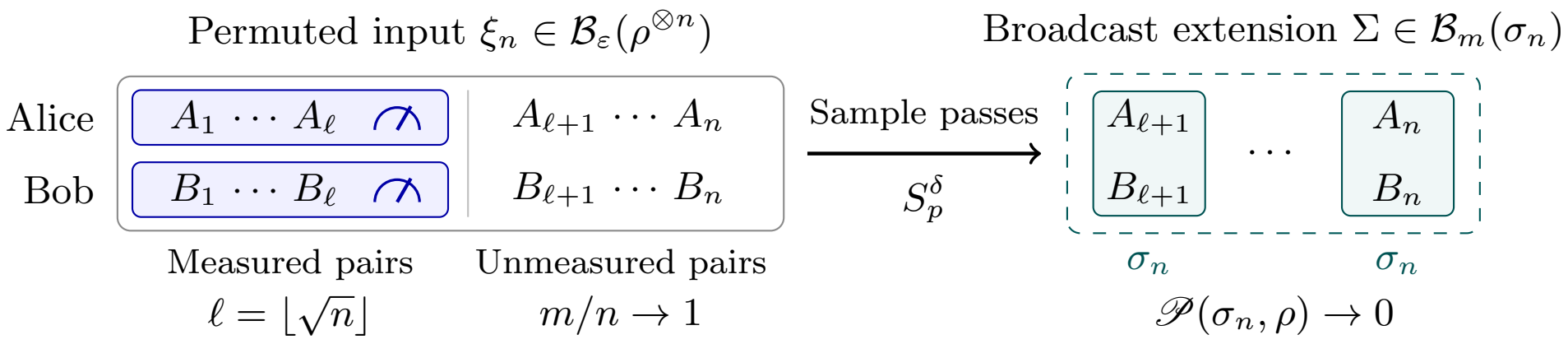
\begin{figure}[htb]
\centering
\begin{tikzpicture}[x=1cm,y=1cm,font=\small,
 sample/.style={draw=blue!65!black,fill=blue!6,rounded corners=2pt},
 retained/.style={draw=teal!65!black,fill=teal!6,rounded corners=2pt}]
\node at (2.68,.98) {Permuted input $\xi_n\in\Beps(\rho^{\otimes n})$};
\node at (9.30,.98) {Broadcast extension $\Sigma\in\Bc_m(\sigma_n)$};
\draw[black!45,rounded corners=3pt] (0,-.62) rectangle (5.36,.62);
\foreach \row/\party/\sys in {.29/Alice/A,-.29/Bob/B}{
  \node[anchor=east] at (-.07,\row) {\party};
  \begin{scope}[yshift=\row cm]
    \draw[sample] (.12,-.22) rectangle (2.66,.22);
    \node at (1.10,0) {$\sys_1\,\cdots\,\sys_\ell$};
    \draw[blue!65!black,line width=.6pt] (2.07,-.10) arc[start angle=180,end angle=0,radius=.18];
    \draw[blue!65!black,line width=.8pt] (2.25,-.10)--(2.36,.09);
    \node at (4.03,0) {$\sys_{\ell+1}\,\cdots\,\sys_n$};
  \end{scope}
}
\draw[black!25] (2.82,-.51)--(2.82,.51);
\node[font=\footnotesize] at (1.39,-.89) {Measured pairs};
\node at (1.39,-1.30) {$\ell=\lfloor\sqrt n\rfloor$};
\node[font=\footnotesize] at (4.05,-.89) {Unmeasured pairs};
\node at (4.05,-1.30) {$m/n\to1$};
\draw[->,line width=.85pt] (5.55,0)--(7.43,0);
\node[above,font=\footnotesize] at (6.49,.07) {Sample passes};
\node[below] at (6.49,-.06) {$S_p^\delta$};
\draw[teal!70!black,dashed,rounded corners=3pt] (7.64,-.64) rectangle (10.96,.64);
\foreach \pos/\idx in {8.30/{\ell+1},10.30/n}{
  \draw[retained] (\pos-.45,-.50) rectangle (\pos+.45,.50);
  \node at (\pos,.29) {$A_{\idx}$};
  \node at (\pos,-.29) {$B_{\idx}$};
  \node[teal!65!black] at (\pos,-.88) {$\sigma_n$};
}
\node at (9.30,0) {$\cdots$};
\node at (9.30,-1.30) {$\PD(\sigma_n,\rho)\to0$};
\end{tikzpicture}
\caption{Tomographic sampling in the strong converse. Alice and Bob measure a random sample locally and compare their outcomes. Conditioned on success, they retain $m = n - \ell$ pairs. Each has marginal $\sigma_n$, but correlations among the $m$ pairs are possible. For $\delta = \ell^{-1/4}$, the marginal approaches $\rho$ even at a fixed input error arbitrarily close to one. The measured fraction vanishes and, by Lemma~\ref{lem:tomographic-branch}, so does the conditioning penalty per pair.}
\label{fig:strong-converse-sampling}
\end{figure}

\textit{From broadcast to smoothing.} For $E$ in~\eqref{eq:block-measures}, the first inequality below follows from Theorem~\ref{broadcast_block_cost_thm},
\bb
\breg{E}(\rho) \geq \eval{\usreg{E}}_P(\rho) \geq \eval{\lsreg{E}}_P(\rho)\, .
\label{eq:broadcast-to-smoothing-support}
\ee
For unrestricted smoothing, by~\eqref{eq:cost-gauges} and Corollary~\ref{catalytic_standard_marginal_cor}, for all $E$ in~\eqref{eq:block-measures},
\bb
\usreg{E}(\rho)=(\cl\breg{E})(\rho)\, .
\label{eq:broadcast-to-smoothing-unrestricted}
\ee
Finally, for every fixed $\varepsilon\in(0,1)$,
\bbb
\lsreg{E}(\rho)
\leq\liminf_{n\to\infty}\frac1n E^\varepsilon(\rho^{\otimes n})
\leq\limsup_{n\to\infty}\frac1n E^\varepsilon(\rho^{\otimes n})
\leq \usreg{E}(\rho)
\eee
by monotonicity in $\varepsilon$, and similarly with the support restriction. This proves the existence of both limits.
\end{proof}
A direct application of this Theorem is that we can approximate from above $\EC{\PPT}$ using the SDP $E_{\kappa}^{(m)}$, which can be efficiently computed exploiting the permutation-invariance of the broadcast extensions \cite{BerghParentin2026}.

\subsection{The strong converse for entanglement dilution}\label{sec:ordinary-strong-converse}
\label{sec:cost-exponent}
Combining Theorem~\ref{thm:broadcast-smoothing} with~\eqref{eq:cost-gauges}, we obtain, for every $(\Ocal,E)\in\Fcomp\cup\Fpres$ and every fixed $\varepsilon\in(0,1)$,
\bb
\lim_{n\to\infty}\frac1n \EC{\Ocal}^\varepsilon(\rho^{\otimes n})
=\lim_{n\to\infty}\frac1n E^\varepsilon(\rho^{\otimes n})
=\ECsc{\Ocal}(\rho)=\EC{\Ocal}(\rho)=(\cl\breg{E})(\rho)\, .
\label{eq:ppt-fixed-error-limit}
\ee
In particular, the limit equals $\reg{E_F}(\rho)$ for $E=\ESN$ and $\EC{\PPT}(\rho)$ for every $E=E_{\kappa,k}$, by~\eqref{eq:sn-asymptotic} and Theorem~\ref{exact_cc_thm}, respectively. We can actually show that the fidelity vanishes exponentially below the entanglement cost.

\begin{corollary}\label{cor:strong-converse-cost}
Let $\Ocal$ be any class in~\eqref{eq:ordinary-classes}. For every $R<\EC{\Ocal}(\rho)$ there exists $c_R>0$ such that, for all sufficiently large $n$ and every $\xi_n$ obtainable from $\Phi_{M_n}$ under $\Ocal$,
\bb
\log M_n\leq nR\quad\Longrightarrow\quad
F(\xi_n,\rho^{\otimes n})^2\leq 2^{-nc_R}\, .
\label{eq:exponential-strong-converse}
\ee
\end{corollary}
\begin{proof}
Suppose otherwise. Then along a subsequence we have $\log M_n\leq nR$ and $F(\xi_n,\rho^{\otimes n})^2=2^{-o(n)}$. Without loss of generality, $\xi_n$ is permutation invariant, and we proceed as in the proof of Theorem~\ref{thm:broadcast-smoothing}, taking now $\ell=\lfloor un\rfloor$ with $0<u<1/2$. For every fixed $\delta>0$,~\eqref{eq:sample-pass-bound} and~\eqref{eq:sample-marginal-bound} give
\bbb
s_n=2^{-o(n)},\qquad
\PD(\sigma_n,\rho)^2\leq 6c_{\mathrm T}\delta+o(1)\, .
\eee
Hence, by~\eqref{standard_ppt_broadcast_upper} and~\eqref{eq:conditioned-broadcast},
\bbb
(n-\ell)\EC{\Ocal}(\sigma_n)
\leq E(\Sigma)
\leq E(\xi_n)-\log s_n
\leq nR+o(n)\, ,
\eee
where we used \eqref{eq:cost-gauge-gap} at zero error. Dividing by $n$ and letting first $n\to\infty$, then $\delta\to0$ and $u\to0$, we obtain $\EC{\Ocal}(\rho)\leq R$ by~\eqref{standard_ppt_continuity}, a contradiction.
\end{proof}
In particular, for $\Ocal\in\{\NE,\PPTp\}$ this establishes for every state the equality conjectured for $\omega_3$ in Ref.~\cite[Conjecture~S19]{LamiRegula2023} and proved for $\omega_3$ in Ref.~\cite{Kondra2026VeryStrong}.

\subsection{Catalysis removes the strong converse}\label{sec:cat-strong-converse}

Ref.~\cite{MasajadaPhilipStreltsov2026} showed how a correlated catalyst removes the strong converse for LOCC distillation. Their construction also gives a dilution protocol with nonvanishing fidelity at every positive rate. We now show that the resulting tradeoff between rate and fidelity is optimal for the classes in~\eqref{eq:catalytic-classes} (see Fig.~\ref{fig:catalytic-fidelity}). Moreover, as in their work, we can require the correlations between the output $S$ and the catalyst $C$ to satisfy
\bb
 I(S:C)_\omega\le\gamma_n,\qquad \gamma_n>0,\qquad \gamma_n\xrightarrow{n\to\infty}0,
 \label{eq:cat-mutual-information}
\ee
for any such sequence, provided that the dimension of the catalyst is sufficiently large.

\begin{theorem}\label{thm:cat-fixed-fidelity}
Let $(\Ocal,E)\in\Fcomp$ and fix $0<f<1$. Then
\bb
 \lim_{n\to\infty}\frac1n \ECc{\Ocal}^{\sqrt{1-f}}(\rho^{\otimes n})=f \EC{\Ocal}(\rho).
 \label{eq:catalytic-dilution-fidelity}
\ee
If $\EC{\Ocal}(\rho)>0$ and $(\log M_n)/n\to R$, the optimal squared fidelity tends to $\min\{1,R/\EC{\Ocal}(\rho)\}$. In particular,
\bb
 \ECcsc{\Ocal}(\rho)=0.
 \label{eq:cat-sc-zero}
\ee
The same tradeoff is achievable under the restriction in~\eqref{eq:cat-mutual-information}.
\end{theorem}

\par\medskip
\noindent\begin{minipage}{\linewidth}
\centering
\begin{tikzpicture}[x=4.05cm,y=2.28cm,font=\small]
 \draw[->] (-.04,0)--(1.65,0) node[below left=3pt] {$R/\EC{\Ocal}(\rho)$};
 \draw[->] (0,-.045)--(0,1.25) node[above right=-1pt] {Squared fidelity};
 \draw[black!48,densely dotted] (0,1)--(1,1)--(1,0);
 \node[below left] at (0,0) {$0$};
 \node[left] at (0,1) {$1$};
 \node[below] at (1,0) {$1$};
 \draw[teal!75!black,line width=1.6pt] (0,0)--(1,1)--(1.52,1);
 \draw[blue!60!black,line width=1.35pt] (0,0)--(1,0);
 \draw[blue!60!black,line width=1.35pt,dashed] (1,1)--(1.52,1);
 \filldraw[fill=white,draw=blue!60!black] (1,0) circle[radius=2pt];
 \fill[teal!75!black] (1,1) circle[radius=2pt];
 \node[teal!75!black,rotate=29.4,above=1pt] at (.51,.51) {With catalyst};
 \node[blue!60!black,above=1pt] at (.63,.018) {Without catalyst};
\end{tikzpicture}

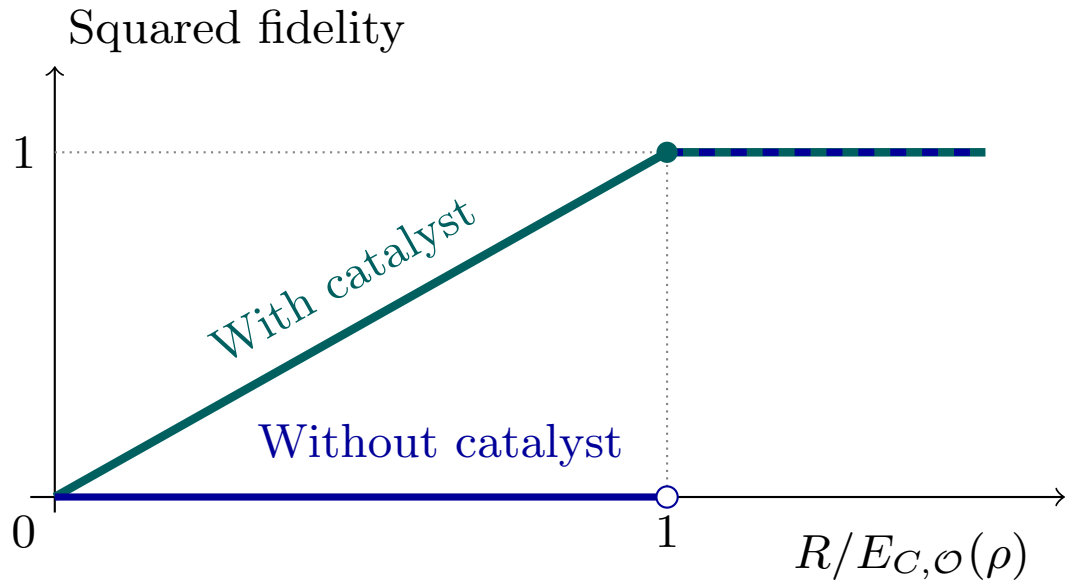
\captionof{figure}{Optimal asymptotic squared fidelity for a state of positive cost. Both curves equal one above the cost. At the critical rate we specify only the catalytic fidelity.}
\label{fig:catalytic-fidelity}
\end{minipage}\par\medskip

\begin{proof}
\textit{Converse.} Let $E$ be the measure corresponding to $\Ocal$ in~\eqref{eq:catalytic-classes} and fix a protocol with input $\Phi_M$, catalyst $\tau$ and joint output $\omega_{SC}$ such that
\bb
 \omega_C=\tau,\qquad \omega_S=\xi_n,\qquad F(\xi_n,\rho^{\otimes n})^2\ge f.
 \label{eq:cat-output}
\ee
Reuse it $s$ times with fresh inputs $\Phi_M$. Since the catalyst is returned exactly, the input marginal at each use is $\Phi_M\otimes\tau$, even when the catalyst is correlated with the previously emitted blocks, so each block has marginal $\xi_n$. Thus, by monotonicity and subadditivity of $E$, the joint state $\Omega \equiv \Omega_{sn}$ of the $s$ blocks satisfies
\bb
 E(\Omega)\le s\log M+E(\tau).
 \label{eq:cat-reuse}
\ee

We can now apply the test of Lemma~\ref{lem:tomographic-branch} separately to every block, with $\ell=\lfloor\sqrt n\rfloor$ and $\delta=\ell^{-1/4}$. After symmetrization, write $s_n$ for the probability of passing in any one block, and $\sigma_n$ for the common marginal of its $m=n-\ell$ unmeasured pairs conditioned on that block passing. Since $\xi_n\in\Ball{\sqrt{1-f}}(\rho^{\otimes n})$, \eqref{eq:sample-pass-bound} and~\eqref{eq:sample-marginal-bound} give, for all protocols in~\eqref{eq:cat-output},
\bb
 s_n\ge\left(\max\left\{0,\sqrt f-\sqrt{2J}\,e^{-\ell\delta^2}\right\}\right)^2,\qquad
 \lim_{n\to\infty}\PD(\sigma_n,\rho)=0\, .
 \label{eq:cat-test}
\ee

Let $\mathbf z\in\{0,1\}^s$ record which blocks pass the test and let $t \in \{0, ..., s\}$ denote the possible number of passed blocks, with corresponding probability $p_t=\mathbb P[|\mathbf z|=t]$. Conditioned on $|\mathbf z|=t>0$, Alice and Bob keep the $tm$ unmeasured pairs from the passing blocks and symmetrize them, so the resulting state by $\Sigma_t\in\Bc_{tm}(\sigma_{n,t})$, for some state $\sigma_{n,t}$ and satisfies:
\bb
 \sum_{t=0}^s p_t\frac ts=s_n,\qquad
 \sum_{t=1}^s p_t\frac ts\,\sigma_{n,t}=s_n\,\sigma_n.
 \label{eq:cat-count}
\ee
By~\eqref{catalytic_standard_marginal} and Theorem~\ref{convexity_thm}, $\EC{\Ocal}$ is the l.s.c.
envelope of a convex function, hence convex. By selective monotonicity of $E$ under LOCC, applying Theorem~\ref{broadcast_block_cost_thm} to each $\Sigma_t$ and using convexity with the weights $p_t t/(s\,s_n)$ from~\eqref{eq:cat-count}, we obtain
\bb
 s\log M+E(\tau)
 &\ge\sum_{t=1}^s p_t E(\Sigma_t)
 \ge m \sum_{t=1}^s p_t t\, \EC{\Ocal}(\sigma_{n,t})\\
 &\ge m s\, s_n \EC{\Ocal}(\sigma_n).
 \label{eq:cat-average}
\ee
We now divide by $s$ and let $s\to\infty$ at fixed $n$ and $\tau$, so that $E(\tau)/s\to0$, which gives
\bb
 \log M\ge m s_n \EC{\Ocal}(\sigma_n).
 \label{eq:cat-finite}
\ee
Since $m/n\to1$, $\liminf_n s_n\ge f$ and $\PD(\sigma_n,\rho)\to0$, continuity of the cost (Lemma~\ref{standard_ppt_continuity_lemma}) implies that every sequence of protocols satisfying~\eqref{eq:cat-output} obeys
\bb
 \liminf_{n\to\infty}\frac{\log M_n}{n}\ge f \EC{\Ocal}(\rho).
 \label{eq:cat-liminf-rank}
\ee
Taking protocols within one ebit of the infimum in~\eqref{cc_approx}, we obtain
\bb
 \liminf_{n\to\infty}\frac1n \ECc{\Ocal}^{\sqrt{1-f}}(\rho^{\otimes n})\ge f \EC{\Ocal}(\rho).
 \label{eq:cat-liminf}
\ee

\textit{Achievability.} We use the catalytic construction of Ref.~\cite[Eq.~(14)]{MasajadaPhilipStreltsov2026}, incorporating the dilution step in the last branch and then give the details to bound the correlations with the catalyst. Consider a standard dilution protocol $\Lambda_n(\Phi_{M_n})=\xi_n$ under $\Ocal$ such that
\bb
 f_n\coloneqq F(\xi_n,\rho^{\otimes n})^2\longrightarrow1,\qquad
 \frac{\log M_n}{n}\longrightarrow \EC{\Ocal}(\rho).
 \label{eq:cat-ordinary}
\ee
Thus, for $n$ sufficiently large, $f_n>f$. Let $K$ denote the number of slots, each consisting of $n$ pairs, and put $N=\lceil K f/f_n\rceil$. To achieve the required fidelity, Alice and Bob place $\xi_n$ in $N$ slots, fill the other $K-N$ slots with a fixed product state $\pi_n$ and permute the slots uniformly. The resulting state is denoted by $\Omega_K$ and its marginal on $j$ slots is $\Omega_K^{(j)}$, where
\bb
 \Omega_K&=\mathcal S_K\big(\xi_n^{\otimes N}\otimes\pi_n^{\otimes(K-N)}\big),\qquad
 \Phi_{M_n}^{\otimes N}\ \xrightarrow{\ \Ocal\ }\ \Omega_K .\\
 \Omega_K^{(j)} &= \mathrm{Tr}_{j+1, ..., N} \Omega_K,
 \label{eq:cat-slots}
\ee
and note that the map $\xi_n^{\otimes N}\mapsto \Omega_K^{(j)}$ is a variant of the quantum blurring map of Ref.~\cite[Eq.~(88)]{Lami2025Stein}. In particular, if $j = 1$, we get\bb
\label{one_slot_omega}
\Omega_K^{(1)}=\frac{N}{K}\xi_n+\frac{K-N}{K}\pi_n,
\ee
and by joint concavity of the squared fidelity,
\bb
 F(\Omega_K^{(1)},\rho^{\otimes n})^2\ge\frac NK F(\xi_n,\rho^{\otimes n})^2
 =\frac NK f_n\ge f.
 \label{eq:cat-one-slot}
\ee
To emit one slot, we use the cyclic protocol of Lemma~\ref{ppt_catalytic_marginal_prop}. Specifically, let $L=\lceil \frac{N}{K}\log M_n\rceil$ and take the catalyst in \eqref{ppt_cyclic_catalyst} with a classical flag $J$ taking $K$ values,
\bbb
 \tau=\frac1K\sum_{j=1}^K
 \Phi_{2^L}^{\otimes(j-1)}\otimes\Omega_K^{(K-j)}\otimes\proj{j}_J.
\eee
As in \eqref{ppt_cyclic_catalyst}, $\Omega_K^{(0)}$ is the trivial state and we pad the unused registers with local pure states. For $j<K$, we store the fresh input $\Phi_{2^L}$ and emit one of the $K-j$ stored slots. For $j=K$, we have $K$ inputs, which suffice to prepare $\Omega_K$ by~\eqref{eq:cat-slots} since $2^{KL}\ge M_n^N$. We emit one slot and keep the remaining $K-1$. Increasing the flag $j\mapsto j + 1$ modulo $K$ therefore returns $\tau$ exactly, and in every branch the emitted slot has marginal $\Omega_K^{(1)}$. By definition of $N$ and $L$, we have
\bb
0 &\leq \frac{N}{K} - \frac{f}{f_n} < \frac{1}{K},\\
0 &\leq L - \frac{N}{K} \log M_n < 1,
\ee whence
\bbb
\frac f{f_n}\frac{\log M_n}{n}\leq\frac Ln\leq\left(\frac f{f_n}+\frac1K\right)\frac{\log M_n}{n}+\frac1n.
\eee
Since the cyclic protocol uses only $\Phi_{2^L}$ and achieves~\eqref{eq:cat-one-slot}, we have $\ECc{\Ocal}^{\sqrt{1-f}}(\rho^{\otimes n})\leq L$ for each such $n$ and $K$. Thus, choosing any sequence $K=K_n\to\infty$ and recalling~\eqref{eq:cat-ordinary},
\bb
 \limsup_{n\to\infty}\frac1n \ECc{\Ocal}^{\sqrt{1-f}}(\rho^{\otimes n})
 \le \lim_{n\to\infty}\frac{L}{n}=f \EC{\Ocal}(\rho).
 \label{eq:cat-limsup}
\ee
Finally, if $\EC{\Ocal}(\rho)>0$, every fixed $f$ with $f \EC{\Ocal}(\rho)<R$ is achievable for all sufficiently large $n$, since Alice and Bob can convert the available maximally entangled state to one of any smaller rank by LOCC. If $f \EC{\Ocal}(\rho)>R$, the converse excludes squared fidelity at least $f$ even along a subsequence. Letting $f$ approach the threshold proves the stated tradeoff, including $R=0$ and $R=\EC{\Ocal}(\rho)$. Taking $f\to0^+$ in~\eqref{eq:catalytic-dilution-fidelity} gives~\eqref{eq:cat-sc-zero}, also when $\EC{\Ocal}(\rho)=0$.

It remains to check~\eqref{eq:cat-mutual-information}. The emitted slot has the same state in each branch, so $I(S:J)_\omega=0$. Let $C=C'J$, so conditioned on the flag, only the other stored slots in $C'$ can be correlated with $S$. As the flag ranges over its $K$ values, the joint states of these slots and $S$ run once through $\Omega_K^{(1)},\ldots,\Omega_K^{(K)}$. Thus $I(S:C)_\omega=I(S:C'\mid J)_\omega$ is the average of the corresponding mutual information, as in Ref.~\cite{MasajadaPhilipStreltsov2026}. We take $H(\Omega_K^{(0)})=0$.
\begin{subequations}\label{eq:cat-information}
Expanding the tensor product of \eqref{one_slot_omega} and retaining the term with $\ell=N$ gives the bound:
\bb
(\Omega_K^{(1)})^{\otimes K}
&=\sum_{\ell=0}^K\binom K\ell
\left(\frac{N}{K}\right)^\ell
\left(\frac{K-N}{K}\right)^{K-\ell}
\mathcal S_K\left(\xi_n^{\otimes\ell}\otimes\pi_n^{\otimes(K-\ell)}\right)\\
&\geq\binom KN
\left(\frac{N}{K}\right)^N
\left(\frac{K-N}{K}\right)^{K-N}\Omega_K.
\label{eq:cat-product-bound}
\ee
We also recall the classical bound for a binary alphabet~\cite[Eq.~(11.40)]{coverELEMENTSINFORMATIONTHEORY},
\bb
\frac{1}{K+1}2^{K\hb(N/K)}\leq\binom KN\leq 2^{K\hb(N/K)}.
\label{eq:cat-type-bound}
\ee
Indeed, the term at $N$ is maximal among the $K+1$ binomial weights in~\eqref{eq:cat-product-bound}, as one sees by taking the ratio of successive weights. It therefore lies between $1/(K+1)$ and one, with the same conclusion for $N=K$ by continuity. Using~\eqref{eq:cat-product-bound} in the definition of $\Dmax$ and the lower bound in~\eqref{eq:cat-type-bound}, we obtain
\bb
K I(S:C)_\omega
&=\sum_{j=1}^K I(S_1:S_2\cdots S_j)_{\Omega_K^{(j)}}\\
&=\sum_{j=1}^K\big[H(\Omega_K^{(1)})+H(\Omega_K^{(j-1)})-H(\Omega_K^{(j)})\big]\\
&=K H(\Omega_K^{(1)})-H(\Omega_K)\\
&=D(\Omega_K\Vert(\Omega_K^{(1)})^{\otimes K})\\
&\leq \Dmax(\Omega_K\Vert(\Omega_K^{(1)})^{\otimes K})\\
&\leq-\log\left[\binom KN\left(\frac{N}{K}\right)^N
\left(\frac{K-N}{K}\right)^{K-N}\right]\\
&=-\log\left[\binom KN 2^{-K\hb(N/K)}\right]\\
&\leq\log(K+1).
\label{eq:cat-information-bound}
\ee
\end{subequations}
Hence, for sufficiently large $n$, we can take $K\ge n$ large enough that $\log(K+1)/K\le\gamma_n$, without changing the rate in~\eqref{eq:cat-limsup}.
\end{proof}
The LOCC construction alone gives~\eqref{eq:cat-sc-zero} for every operation class considered here, including those in $\Fpres$, since all of them include LOCC as a subset.

\providecommand{\EC}[1]{E_{C,#1}}
\providecommand{\ECc}[1]{E_{C,#1,c}}
\providecommand{\exact}{\mathrm{exact}}

\section{Numerical results: Werner and isotropic states}\label{main_sec}
In this last section, we provide some numerical results improving the known upper bounds on the standard PPT cost of Werner and isotropic states, exploiting our quantity $E_\kappa^{(m)}$. Specifically, we know that for every $k,m\geq1$, by~\eqref{broadcast_smoothing_main}, \eqref{lmr_chain} and~\eqref{standard_ppt_broadcast_upper},
\bb
\reg{D}(\rho\Vert\mathcal R_k)\leq \EC{\PPT}(\rho)\leq\min\{E_F(\rho),E_\kappa^{(m)}(\rho)\}\, .
\label{eq:examples-sandwich}
\ee
For $k=1$, the lower bound is the regularized Rains bound. For the two families considered below, it is unchanged at higher levels. We compare it with the upper bounds obtained by allowing correlations among the $m$ pairs.

\subsection{Werner and isotropic states and their broadcast extensions}\label{sec:werner-isotropic}

Let $\sigma_d$ and $\alpha_d$ be the normalized projectors onto the symmetric and antisymmetric subspaces of $\mathbb C^d\otimes\mathbb C^d$, respectively, and put $\Phi_d^\perp\coloneqq(\Id-\Phi_d)/(d^2-1)$. The Werner and isotropic states~\cite{Werner1989,VollbrechtWerner2001,TerhalVollbrecht2000Isotropic} are given by
\bb
w_d(a)&\coloneqq(1-a)\sigma_d+a\alpha_d\, ,\\
\iota_d(f)&\coloneqq(1-f)\Phi_d^\perp+f\Phi_d\, .
\label{eq:symmetric-families}
\ee
We restrict ourselves to $a\geq1/2$ and $f\geq1/d$, since otherwise the states are separable. Partial transposition maps the span of one family onto that of the other. Indeed,
\bb
\sigma_d^\Gamma&=\frac{d-1}{d}\Phi_d^\perp+\frac1d\Phi_d\, ,\qquad
\alpha_d^\Gamma=\frac{d+1}{d}\Phi_d^\perp-\frac1d\Phi_d\, ,\\
(\Phi_d^\perp)^\Gamma&=\frac12(\sigma_d+\alpha_d)\, ,\qquad
\Phi_d^\Gamma=\frac{d+1}{2}\sigma_d-\frac{d-1}{2}\alpha_d\, .
\label{eq:symmetric-partial-transpose}
\ee
Both families have positive binegativity, so their ordinary zero-error PPT cost coincides with their logarithmic negativity~\cite{AudenaertPlenioEisert2003},
\bb
\EC{\PPT}^{\exact}(w_d(a))&=E_\kappa(w_d(a))=E_N(w_d(a))=\log\left(1+\frac{2(2a-1)}d\right)\, ,\\
\EC{\PPT}^{\exact}(\iota_d(f))&=E_\kappa(\iota_d(f))=E_N(\iota_d(f))=\log(df)\, .
\label{eq:symmetric-exact-costs}
\ee The regularized Rains bound is known explicitly~\cite{Rains2001SDP,AudenaertWerner2002},
\bb
\reg{R}(w_d(a))&=\begin{cases}
1-\hb(a)& a\leq1/2+1/d\, ,\\
a\log(1+2/d)+(1-a)\log(1-2/d)& a>1/2+1/d\, ,
\end{cases}\\
\reg{R}(\iota_d(f))&=\log d-\hb(f)-(1-f)\log(d-1)\, .
\label{eq:symmetric-lower}
\ee
In fact, for every Werner or isotropic state $\rho$ and every $k\geq1$, we have\cite{Rains2001SDP,AudenaertWerner2002}
\bb
\reg{D}(\rho\Vert\mathcal R_k)=\reg{R}(\rho)=R(\rho)\, .
\label{eq:symmetric-rains}
\ee
The  broadcast extensions over which we need to optimize in the definitions of $E_N^{(m)}$ and $E_\kappa^{(m)}$ can be restricted by exploiting the high degree of symmetry of these states. Consider first an arbitrary $\Omega\in\Bc_m(w_d(a))$, and twirl each pair independently by $U\otimes U$; this preserves its marginal and is an LOCC operation, so it cannot increase either measure. Since the commutant of the representation $U\otimes U$ is spanned by the projectors onto the symmetric and antisymmetric subspaces, the resulting state is a convex combination of tensor products of $\sigma_d$ and $\alpha_d$, which without loss of generality can be assumed to be permutation invariant. Since two strings of $\sigma_d$ and $\alpha_d$ are related by a permutation if and only if they contain the same number of occurrences of $\alpha_d$, we can restrict ourselves to convex combinations of the $m+1$ type states
\bb
W_{m,j}\coloneqq\mathcal S_m\!\left(\sigma_d^{\otimes(m-j)}\otimes\alpha_d^{\otimes j}\right)\, ,\qquad 0\leq j\leq m\, .
\label{eq:werner-types}
\ee
Here $\mathcal S_m$ denotes the uniform average over permutations of the $m$ pairs. Similarly, for isotropic states, twirling each pair independently by $U\otimes\bar U$ and symmetrizing gives convex combinations of
\bb
I_{m,j}\coloneqq\mathcal S_m\!\left((\Phi_d^\perp)^{\otimes(m-j)}\otimes\Phi_d^{\otimes j}\right)\, ,\qquad 0\leq j\leq m\, .
\label{eq:isotropic-types}
\ee For every $\boldsymbol x\in\mathbb R^{m+1}$, we write
\bb
W_{\boldsymbol x}\coloneqq\sum_{j=0}^m x_jW_{m,j}\, ,\qquad
I_{\boldsymbol x}\coloneqq\sum_{j=0}^m x_jI_{m,j}\, .
\label{eq:symmetric-broadcast-extensions}
\ee
Since the type states of each family have mutually orthogonal supports and unit trace, $W_{\boldsymbol x}$ and $I_{\boldsymbol x}$ are states if and only if $\boldsymbol x$ is a probability distribution. In particular, $x_j$ is the probability of finding exactly $j$ pairs in the antisymmetric subspace for Werner states, or in the maximally entangled state $\Phi_d$ for isotropic states. The one-pair marginals of $W_{m,j}$ and $I_{m,j}$ are $w_d(j/m)$ and $\iota_d(j/m)$, respectively, so putting
\bb
\mathcal X_m(a)\coloneqq\left\{\boldsymbol x\geq0:\sum_{j=0}^m x_j=1,\quad\sum_{j=0}^m jx_j=ma\right\}\, ,
\label{eq:broadcast-type-distributions}
\ee
we have
\bb
W_{\boldsymbol x}\in\Bc_m(w_d(a))
&\quad\Longleftrightarrow\quad\boldsymbol x\in\mathcal X_m(a)\, ,\\
I_{\boldsymbol x}\in\Bc_m(\iota_d(f))
&\quad\Longleftrightarrow\quad\boldsymbol x\in\mathcal X_m(f)\, .
\label{eq:symmetric-marginal-constraints}
\ee
For instance, the product extension $w_d(a)^{\otimes m}$ corresponds to the binomial distribution $x_j=\binom mj a^j(1-a)^{m-j}$. Allowing arbitrary correlations among the pairs amounts, after twirling and symmetrization, to optimizing over all probability distributions with the same mean. It remains to understand how partial transposition acts on the type states~\eqref{eq:werner-types} and~\eqref{eq:isotropic-types}. It is easy to see using~\eqref{eq:symmetric-partial-transpose}, that we can write:
\bb
W_{m,j}^\Gamma&=\sum_{i=0}^m T_{ij}I_{m,i}\, ,\\
I_{m,j}^\Gamma&=\sum_{i=0}^m (T^{-1})_{ij}W_{m,i}\, ,
\label{eq:partial-transpose-types}
\ee
where, denoting by $[z^i]$ the coefficient of $z^i$,
\bb
T_{ij}&=[z^i]\left(\frac{d-1+z}{d}\right)^{m-j}\left(\frac{d+1-z}{d}\right)^j\, ,\\
(T^{-1})_{ij}&=[z^i]\left(\frac{1+z}{2}\right)^{m-j}\left(\frac{d+1-(d-1)z}{2}\right)^j\, .
\label{eq:twirl-matrices}
\ee By linearity, for every $\boldsymbol x\in\mathbb R^{m+1}$,
\bb
W_{\boldsymbol x}^\Gamma=I_{T\boldsymbol x}\, ,\qquad
I_{\boldsymbol x}^\Gamma=W_{T^{-1}\boldsymbol x}\, .
\label{eq:partial-transpose-broadcast}
\ee
In particular, since partial transposition preserves the trace, the columns of both $T$ and $T^{-1}$ sum to one.

\subsection{Reduction to linear programming}\label{sec:symmetric-linear-programs}

We can now reduce the SDPs defining the $m$-pair broadcast regularizations of the logarithmic negativity and the $\kappa$-entanglement to linear programs with $2(m+1)$ variables and a number of constraints linear in $m$.

\begin{lemma}\label{lem:symmetric-lps}
For every $m\geq1$, the following linear programs compute the broadcast regularizations of the logarithmic negativity,
\bb
2^{mE_N^{(m)}(w_d(a))}
&=\min\left\{\sum_i y_i:\boldsymbol x\in\mathcal X_m(a),\ -\boldsymbol y\leq T\boldsymbol x\leq\boldsymbol y\right\}\, ,\\
2^{mE_N^{(m)}(\iota_d(f))}
&=\min\left\{\sum_i y_i:\boldsymbol x\in\mathcal X_m(f),\ -\boldsymbol y\leq T^{-1}\boldsymbol x\leq\boldsymbol y\right\}\, ,
\label{eq:twirl-lp-negativity}
\ee
and of the $\kappa$-entanglement,
\bb
2^{mE_\kappa^{(m)}(w_d(a))}
&=\min\left\{\sum_i y_i:
\begin{aligned}
&\boldsymbol x\in\mathcal X_m(a),\quad\boldsymbol y\geq0\, ,\\
&-T\boldsymbol y\leq T\boldsymbol x\leq T\boldsymbol y
\end{aligned}
\right\}\, ,\\
2^{mE_\kappa^{(m)}(\iota_d(f))}
&=\min\left\{\sum_i y_i:
\begin{aligned}
&\boldsymbol x\in\mathcal X_m(f),\quad\boldsymbol y\geq0\, ,\\
&-T^{-1}\boldsymbol y\leq T^{-1}\boldsymbol x\leq T^{-1}\boldsymbol y
\end{aligned}
\right\}\, .
\label{eq:twirl-lp}
\ee
All vector inequalities are understood componentwise.
\end{lemma}
\begin{proof}
Consider first Werner states and restrict the optimization to broadcast extensions of the form $W_{\boldsymbol x}$ with $\boldsymbol x\in\mathcal X_m(a)$. Using~\eqref{eq:partial-transpose-broadcast} and the orthogonality of the supports of the isotropic type states, we obtain
\bb
\|W_{\boldsymbol x}^\Gamma\|_1
=\left\|\sum_{i=0}^m(T\boldsymbol x)_i I_{m,i}\right\|_1
=\sum_{i=0}^m|(T\boldsymbol x)_i|\, .
\ee
Introducing an auxiliary variable $y_i$ for each absolute value gives the first line of~\eqref{eq:twirl-lp-negativity}. For the $\kappa$-entanglement, we can apply the same twirl to the optimizing variable $S$ without changing its trace or violating the constraints, obtaining $S=W_{\boldsymbol y}$ for some $\boldsymbol y\geq0$. By~\eqref{eq:partial-transpose-broadcast},
\bbb
S^\Gamma=I_{T\boldsymbol y}\, ,\qquad \Tr S=\sum_{i=0}^m y_i\, .
\eee
Again by orthogonality of the supports of the isotropic type states, the operator inequalities are equivalent to
\bbb
-T\boldsymbol y\leq T\boldsymbol x\leq T\boldsymbol y\, ,
\eee
which proves the first line of~\eqref{eq:twirl-lp}.

The proof for isotropic states is identical upon exchanging $W_{\boldsymbol x}$ and $I_{\boldsymbol x}$ and replacing $T$ by $T^{-1}$.
\end{proof}

\subsection{Catalytic advantage and numerical results}\label{sec:symmetric-numerical-results}

Ref.~\cite[Eqs.~(10)--(11)]{Ganardi2026Exact} gave an example of a two-pair broadcast extension of an isotropic state with the same logarithmic negativity as its marginal. For both Werner and isotropic states, we can determine exactly when the analogous statement holds for the $\kappa$-entanglement of an arbitrary number of pairs.

\begin{lemma}\label{lem:symmetric-window}
For every $m\geq1$, we have
\bb
mE_\kappa^{(m)}(w_d(a))=E_N(w_d(a))
&\quad\Longleftrightarrow\quad
a\leq\frac12+\frac{d}{2((d+1)^m-1)}\, ,\\
mE_\kappa^{(m)}(\iota_d(f))=E_N(\iota_d(f))
&\quad\Longleftrightarrow\quad
f\leq\frac1d+\frac{2}{d\left[\left(\frac{d+1}{d-1}\right)^m-1\right]}\, .
\label{eq:symmetric-window}
\ee
In particular, for every $m\geq2$, the full-rank two-qubit Werner state
\bb
\rho_m\coloneqq w_2\left(\frac12+\frac1{3^m-1}\right)
\ee
satisfies
\bb
\ECc{\PPT}^{\exact}(\rho_m)
=\EC{\PPT}(\rho_m)
\leq\frac1m\EC{\PPT}^{\exact}(\rho_m)\, .
\label{eq:unbounded-catalytic-advantage}
\ee
\end{lemma}
\begin{proof}
We prove the statement for Werner states. Put $u\coloneqq(2a-1)/d$, so that by~\eqref{eq:symmetric-partial-transpose},
\bbb
w_d(a)^\Gamma=(1+u)\Phi_d^\perp-u\Phi_d\, .
\eee
Consider an arbitrary broadcast extension $W_{\boldsymbol x}$ with $\boldsymbol x\in\mathcal X_m(a)$ and put $\boldsymbol z\coloneqq T\boldsymbol x$, so that $W_{\boldsymbol x}^\Gamma=I_{\boldsymbol z}$. Since the one-pair marginal of $I_{m,i}$ is $\iota_d(i/m)$, normalization and the marginal constraint give
\bb
\sum_{i=0}^m z_i=1\, ,\qquad \sum_{i=0}^m iz_i=-mu\, .
\label{eq:symmetric-signed-moments}
\ee
Therefore,
\bb
1+2u=\sum_{i=0}^m\left(1-\frac{2i}{m}\right)z_i
\leq\sum_{i=0}^m|z_i|
=\|W_{\boldsymbol x}^\Gamma\|_1
\leq\kappa(W_{\boldsymbol x})\, .
\ee
Since $|1-2i/m|<1$ for every $0<i<m$, equality requires $z_i=0$ for all such $i$. By~\eqref{eq:symmetric-signed-moments}, we must then have $z_0=1+u$ and $z_m=-u$, and the only possible optimal extension attaining the lower bound is
\bb
\Omega^\Gamma=(1+u)(\Phi_d^\perp)^{\otimes m}-u\Phi_d^{\otimes m}\, .
\label{eq:symmetric-extension}
\ee
Using~\eqref{eq:symmetric-partial-transpose}, we obtain
\bb
\Omega=\frac1{2^m}\sum_{j=0}^m\binom mj
\left[1+u-u(d+1)^{m-j}(1-d)^j\right]W_{m,j}\, .
\ee
Since the $W_{m,j}$ have mutually orthogonal supports, positivity of $\Omega$ is equivalent to nonnegativity of all the coefficients. The most stringent constraint is attained at $j=0$, giving
\bb
1+u\geq u(d+1)^m\, .
\label{eq:symmetric-positivity}
\ee
Conversely, whenever~\eqref{eq:symmetric-positivity} holds, $\Omega$ is a valid broadcast extension. Moreover, the same expansion with the minus sign replaced by a plus sign shows that $|\Omega^\Gamma|^\Gamma\geq0$. Hence $\Omega$ has positive binegativity and
\bbb
E_\kappa(\Omega)=E_N(\Omega)=\log(1+2u)=E_N(w_d(a))\, .
\eee
Substituting $u=(2a-1)/d$ in~\eqref{eq:symmetric-positivity} proves the first claim.

The proof for isotropic states is analogous. Putting $u\coloneqq(df-1)/2$, we have $\iota_d(f)^\Gamma=(1+u)\sigma_d-u\alpha_d$, so that the same argument gives
\bbb
\Omega^\Gamma=(1+u)\sigma_d^{\otimes m}-u\alpha_d^{\otimes m}\, .
\eee
Using~\eqref{eq:symmetric-partial-transpose}, the corresponding positivity condition is
\bbb
1+u\geq u\left(\frac{d+1}{d-1}\right)^m\, ,
\eee
which gives the second claim.

Finally, $\rho_m$ attains the first threshold in~\eqref{eq:symmetric-window} for $d=2$. Since $\rho_m$ has full rank, by~\eqref{exact_cc}, \eqref{catalytic_standard_marginal} and Corollary~\ref{face_continuity_prop}, we obtain
\bb
\ECc{\PPT}^{\exact}(\rho_m)
=\EC{\PPT}(\rho_m)
\leq E_\kappa^{(m)}(\rho_m)
=\frac1m E_N(\rho_m)
=\frac1m\EC{\PPT}^{\exact}(\rho_m)\, ,
\ee
where the last equality follows from~\eqref{eq:symmetric-exact-costs}.
\end{proof}

For $m=2$, the second threshold in~\eqref{eq:symmetric-window} reduces to $f=(d^2+1)/(2d^2)$, recovering precisely the isotropic state considered in Ref.~\cite{Ganardi2026Exact}. More generally, the largest possible reduction of the $m$-pair broadcast bound, by a factor $m$, occurs in an interval adjacent to the separable states, whose width decreases exponentially with $m$. In particular, the relative catalytic advantage in zero-error PPT dilution can be arbitrarily large, even for full-rank two-qubit states.

We finally investigate how much the broadcast bound improves on the known upper bounds outside the intervals characterized in Lemma~\ref{lem:symmetric-window}. For an upper bound, Alice and Bob can time-share between ordinary LOCC dilution and exact PPT dilution. Since the two families depend affinely on their respective parameters and the ordinary PPT cost is convex, this gives the lower convex envelope
\bb
U\coloneqq\operatorname{conv}\min\{E_F,E_N\}\, ,
\label{eq:symmetric-time-sharing}
\ee
where the convex envelope is taken with respect to $a$ and $f$, respectively.

For isotropic states we have~\cite{TerhalVollbrecht2000Isotropic,Fang2026Depolarization}
\bb
U(\iota_d(f))=E_F(\iota_d(f))=\EC{\LOCC}(\iota_d(f))\, .
\label{eq:isotropic-comparison-cost}
\ee For two-qutrit Werner states, $U$ follows the entanglement of formation~\cite{VollbrechtWerner2001},
\bb
E_F(w_3(a))=\hb\left(\frac12+\sqrt{a(1-a)}\right)\, ,
\ee
until the tangent to its graph passes through the point $(1,\log(5/3))$ corresponding to exact PPT dilution of the antisymmetric state. From there on, $U$ is affine.

In Fig.~\ref{fig:qutrits}, we compare these bounds with $E_\kappa^{(m)}$ for $d=3$ and $m=128$.

\par\medskip\noindent
\begin{minipage}{\linewidth}
\centering
\includegraphics[width=.94\linewidth]{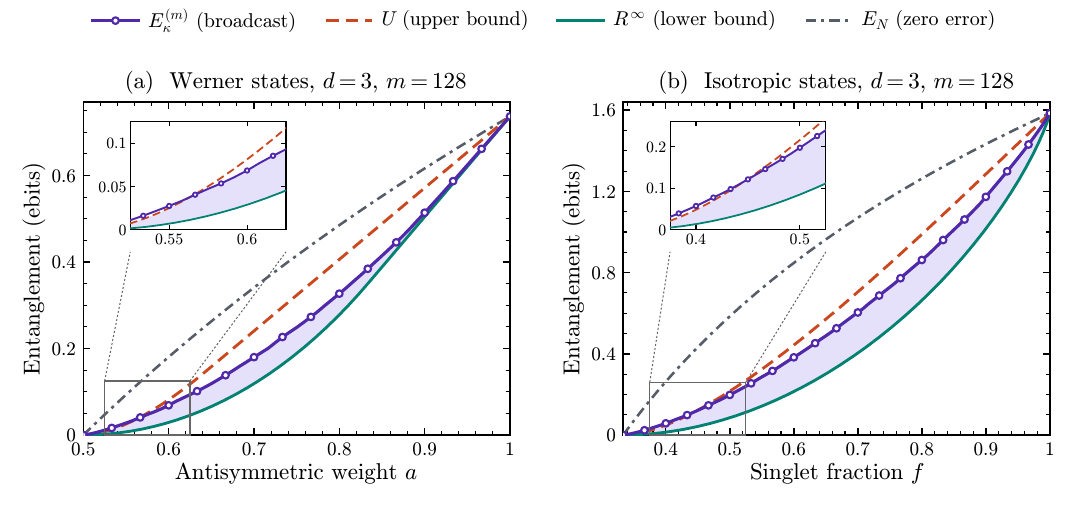}
\captionof{figure}{Bounds on the standard PPT entanglement cost of two-qutrit Werner (a) and isotropic (b) states. The shaded region lies between the regularized Rains bound~\eqref{eq:symmetric-lower} and the smaller of the time-sharing bound~\eqref{eq:symmetric-time-sharing} and the broadcast bound obtained from~\eqref{eq:twirl-lp} with $m=128$. For comparison, we also plot the ordinary zero-error PPT cost $E_N$. The insets show where the two upper bounds cross.}
\label{fig:qutrits}
\end{minipage}
\par\medskip 
\end{document}